\documentclass[aps,prl,reprint,superscriptaddress,longbibliography,floatfix]{revtex4-2}
\usepackage{amsmath,amssymb,graphicx,bm}
\usepackage{microtype}
\usepackage[hidelinks]{hyperref}
\newtheorem{theorem}{Theorem}
\newtheorem{proposition}{Proposition}
\newcommand{\F}{\mathbb F_2}
\newcommand{\ket}[1]{\lvert #1\rangle}
\newcommand{\bra}[1]{\langle #1\rvert}
\newcommand{\tr}{\operatorname{tr}}
\newcommand{\pc}{P_{\mathcal C}}
\newcommand{\ic}{I_{\mathcal C}}
\makeatletter
\let\frontmatter@footnote@produce\frontmatter@footnote@produce@footnote
\makeatother
\begin{document}
\title{Tight Bounds for Magic \texorpdfstring{$T$}{T}-State Preparation}
\author{Jianshuo Gao}
\affiliation{School of Physics, Peking University, Beijing 100871, China}
\author{Xiao Yuan}
\email{xiaoyuan@pku.edu.cn}
\affiliation{Center on Frontiers of Computing Studies, School of Computer Science, Peking University, Beijing 100871, China}
\author{Yuan Yao}
\email{yuan.yao@pku.edu.cn}
\affiliation{Center on Frontiers of Computing Studies, School of Computer Science, Peking University, Beijing 100871, China}

\begin{abstract}
Magic-state preparation is a central resource bottleneck in fault-tolerant quantum computation. For the seven-qubit Steane code, however, the number of $T$ gates required for third-order error suppression was known only to lie between 10 and 15, and the least attainable infidelity was unknown. Here, we establish tight resource and accuracy bounds for logical $T$-state preparation by mapping undetected fault triples onto lines of a finite projective geometry. For fixed-order circuits of noisy controlled-NOT and $T$ gates, we prove that first-, second-, and third-order suppression require exactly 1, 14, and 15 $T$ gates, while fourth order is unreachable, and we determine the sharp minimum infidelity coefficient at every gate budget. Beyond fixed circuits, an exhaustive computer-assisted classification shows that any stabilizer protocol, including adaptive ones, needs exactly 15 noisy magic-state inputs or $T$ gates for third order, and that without idle noise the 15-gate infidelity minimum remains optimal. The $T$ count thus fixes both the attainable suppression order and the least infidelity, providing exact benchmarks for fault-tolerant magic-state preparation.
\end{abstract}
\maketitle
\raggedbottom

\begin{figure*}[t]
 \includegraphics[width=\textwidth]{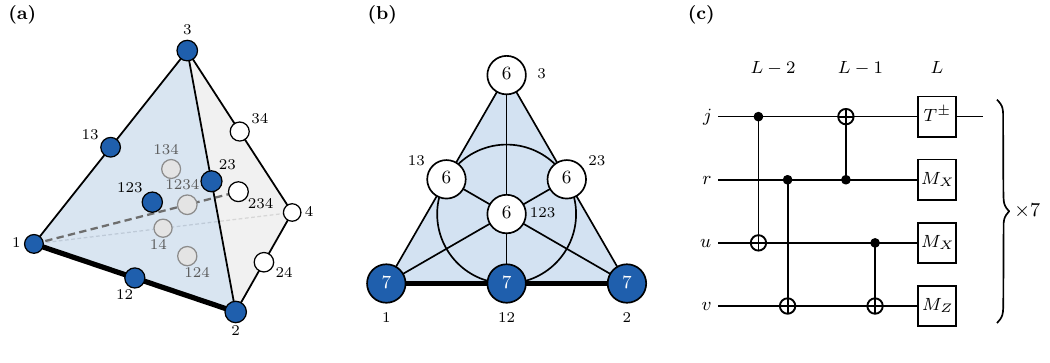}
 \caption{The 15-gate geometry. (a) Points of $\mathrm{PG}(3,2)$ index $f_u$ in Eq.~(\ref{eq:labels}). Each subset marks the centroid of its vertices. A line $\{A,B,A\triangle B\}$ gives a logical $Z$ under three sign faults. The shaded face contains the seven output points of the optimal circuits at $q=0$ and $q=p$ shown in (b) and (c). Seven lines lie in it and 28 meet it once; the bold edge $\{1,2,12\}$ is one of the former and the dashed line $\{1,234,1234\}$ one of the latter. (b) Output sign weights in units of $p/15$ at $q=0$. The bold line costs $7^3=343$, the other six cost $7\cdot6^2=252$ each, and the outside lines cost $8820$ in units of $p^3/3375$. (c) Final layers on output $j$ and helpers $r,u,v$ at $q=p$. In $\mathfrak C$, equality here requires seven disjoint quartets in layer $L-2$ (Proposition~\ref{thm:width}).}
 \label{fig:structure}
\end{figure*}

\begin{figure*}[t]
 \includegraphics[width=\textwidth]{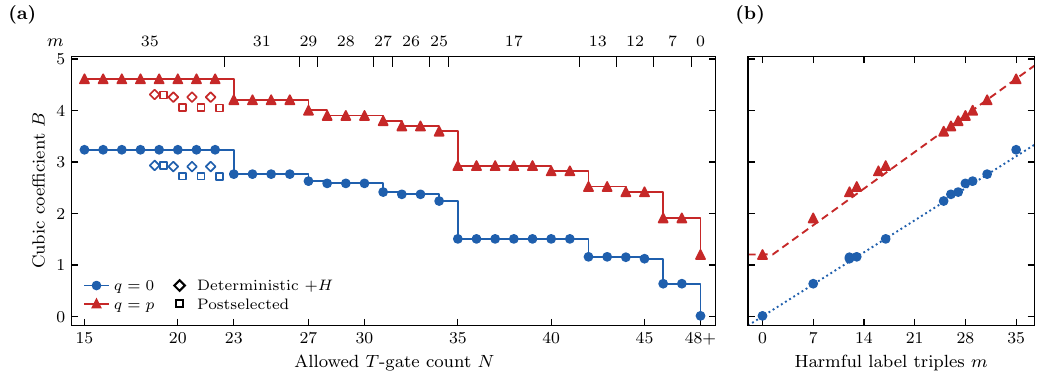}
\caption{Cubic infidelity versus phase-gate budget. (a) Filled circles ($q=0$) and triangles ($q=p$) give the minima in $\mathfrak C$ (Theorem~\ref{thm:budget}). At 15 gates both values remain optimal for the two noisy Clifford gate sets of Theorem~\ref{thm:universal}, under its assumptions. The optimum over all protocols at 16--18 gates is not known. At 19--22, open diamonds (deterministic Hadamard circuits) and squares (postselected circuits with other native Cliffords) are attained upper bounds in the larger classes, offset for visibility. The top axis counts the harmful label triples $m$ in the circuits that attain the $q=0$ minima. (b) Minima in $\mathfrak C$ versus the number $m$ of harmful triples in the circuits that attain them. Dashed, $3375B\geq\max(343m+3577,4060)$ at $q=p$ [Eq.~(\ref{eq:timed})]. Dotted, $3375B=300m$; every $q=0$ minimum with $m>0$ lies in $299m<3375B<324m$.}
 \label{fig:budget}
\end{figure*}

Fault-tolerant quantum computation stores logical qubits in error-correcting codes and must still apply a universal set of logical gates. Transversal gates act qubit by qubit and so do not spread errors, but on a code that detects arbitrary single-qubit errors they cannot form a universal set~\cite{eastin2009restrictions,campbell2017roads}. On many codes, including the one studied here, the transversal gates are Clifford gates, and the non-Clifford $T$ gate must be supplied in another way. The standard route teleports a magic state into the computation~\cite{gottesman1999demonstrating,bravyi2005universal}. Each teleported gate inherits the error of its magic state, and the factories that prepare these states are a major resource cost~\cite{o2017quantum,gao2026resource}. Distillation trades many noisy inputs for fewer, more accurate states~\cite{bravyi2005universal,bravyi2012magic,haah2017magic,hastings2018distillation,campbell2017unified,litinski2019magic,wills2025constant}. Encoded states can also be prepared directly, by injection~\cite{li2015magic}, verification~\cite{chamberland2019fault,chamberland2020very,kanomata2026two}, physical-level distillation~\cite{itogawa2025efficient}, cultivation~\cite{gidney2024magic,vaknin2026high,hirano2025efficient}, or code switching~\cite{paetznick2013universal,anderson2014fault,beverland2021cost,butt2024fault,heussen2025efficient,daguerre2025code,gao2026extremely}. Experiments have demonstrated fault-tolerant and above-threshold preparation~\cite{postler2022demonstration,ryananderson2021realization,ye2023logical,kim2026magic,gupta2024encoding}, logical distillation~\cite{salesrodriguez2025experimental}, cultivation~\cite{rosenfeld2026magic}, code switching~\cite{pogorelov2025experimental,daguerre2025experimental}, and a logical non-Clifford gate beyond physical break-even~\cite{dasu2025breaking}. Alongside these advances, a fundamental question concerns the minimum non-Clifford resources required to achieve a given order of error suppression. We address this question for logical magic-state preparation in the seven-qubit Steane code~\cite{steane1996error,steane1996multiple}.

The Steane code corrects an arbitrary single-qubit error, and all of its logical Clifford gates are transversal~\cite{campbell2017roads}, so an encoded $T$ state is the only additional resource needed for universality. Steane blocks have been prepared and repeatedly corrected on trapped ions, where they have also carried fault-tolerant magic states~\cite{ryananderson2021realization,postler2022demonstration,postler2024demonstration}. The code is also small enough to be analyzed exactly. Concretely, we ask how accurately noisy gates can prepare its magic state $\ket{T_L}$: how many $T$ gates each order of error suppression requires, and how small the leading infidelity coefficient can be at a given gate budget.

Earlier work has reduced the cost of this preparation and bounded what it can achieve. Compact preparation, flags and qubit recycling reduce the cost of verified blocks~\cite{fazio2025low,hirano2025efficient,chao2018quantum,chao2018fault,paetznick2012fault,goto2016minimizing}. The 15-qubit Reed--Muller code has minimum length among distance-three stabilizer codes with a transversal non-Clifford gate~\cite{koutsioumpas2022smallest}, and switching from it to the Steane code gives a cubic destructive-readout diagnostic~\cite{anderson2014fault,gao2026extremely}. For lower bounds, Balada Gaggioli and Mare\v{c}ek related preparation circuits to distillation~\cite{gaggioli2026limits}. If every set of fewer than $d$ faults in a preparation circuit is harmless, the circuit contains at least as many $T$ gates as an order-$d$ distillation protocol has noisy inputs, and this number suffices when the circuit ends in an ideal decoder. Quadratic suppression therefore needs exactly nine $T$ gates~\cite{gaggioli2026limitsa,gaggioli2026limits}, whereas cubic suppression was only known to need between 10 and 15~\cite{gaggioli2026limits}. The ten-input Meier--Eastin--Knill protocol detects single input errors~\cite{meier2012magic}, and a 15-gate cultivation circuit has 35 harmful phase-fault triples~\cite{gidney2024magic,gaggioli2026limits}, and hook errors lower the fault distance of distance-three cultivation to two~\cite{wan2026exact,chan2026diagnosing}. Magic monotones and related arguments bound the efficiency of distillation and the number of magic states or $T$ gates that a task requires~\cite{veitch2014resource,fang2020no,jacinto2026exploring,howard2017application,beverland2020lower,mazumder2026exact}. These results leave the cubic $T$ count open, and none bounds from below the leading coefficient of the infidelity, which sets the error of the prepared state at low noise.

In the fixed-order CNOT class $\mathfrak C$, whose phase gates all commute, we show that the gate budget fixes the best suppression order and the smallest leading coefficient (Theorems~\ref{thm:order} and \ref{thm:budget}). With noiseless idles its second-order count, 14, drops to 10 with all native Cliffords and to nine, as in distillation, with postselection (Supplemental Material, Sec.~XVI). A computer-assisted census closes the cubic interval at 15: cubic suppression in any stabilizer protocol with independent input noise needs 15 inputs, or 15 gates on each successful history (Theorem~\ref{thm:inputs} and corollary). Combined with a finite minimization over local fault weights, this census shows that the sharp 15-gate coefficient also holds for adaptive and postselected protocols; with noisy idles its value depends on the native gate set and on when the outputs are delivered (Theorem~\ref{thm:universal}). Unlike input counts, our bounds include faults on every physical operation and all $T^{\pm1}$ gates, including those in checks~\cite{sm}.

\hypertarget{circuitclass}{}\emph{Circuits and noise.}---A circuit in $\mathfrak C$ is a fixed sequence of $\ket{0}$ and $\ket{+}$ preparations, projective $Z$ and $X$ readouts, CNOT gates and $T^{\pm1}$ gates, and we count either phase sign as one $T$ gate. Every qubit lifetime begins with a preparation, and a qubit read out in the $X$ basis is prepared again before it enters another gate. A run is accepted when designated parities of measurement outcomes (detectors~\cite{gidney2021stim}) equal the deterministic values they take without faults. For the $Z$ and $X$ records $\mathbf z$ and $\boldsymbol\xi$, the Pauli frame~\cite{knill2005quantum} is $X^{a(\mathbf z)}Z^{\beta(\mathbf z)+G\boldsymbol\xi}$ with a fixed binary matrix $G$, and after this correction every fault-free branch of positive probability passes the checks and outputs $\ket{T_L}=(\ket{0_L}+e^{i\pi/4}\ket{1_L})/\sqrt2$. Depth and the number of ancillas are unrestricted.

Faults are hidden and independent. After every physical one- or two-qubit gate, including native Cliffords, routing and conditional gates, each nonidentity Pauli of its arity occurs with probability $p/3$ or $p/15$, respectively. A preparation yields the opposite eigenstate with probability $p$, and a projective readout keeps the true eigenstate but flips the reported outcome with probability $p$. Every operation takes one layer. A qubit is live from its preparation to its release, and a live qubit that is not acted on in a layer suffers depolarizing noise of total probability $q$ in that layer. The seven outputs stay live until they are delivered together, that is, handed over to the computation. We keep $\eta=q/p\ge0$ fixed and finite as $p\to0$, and the width $W$ is the largest number of qubits that are live at the same time.

Let $\sigma$ be the unnormalized output state of the accepted runs after the frame correction, $\pc$ the projector onto the Steane code space, and $P_T=\ket{T_L}\!\bra{T_L}$. The joint acceptance $A$ is the probability of passing both the checks and an ideal code projection, and $\ic$ is the infidelity conditioned on both:
\begin{equation}
 A=\tr(\pc\sigma),\qquad
 \ic=\frac{\tr[(\pc-P_T)\sigma]}{A}.
 \label{eq:metric}
\end{equation}
As in preparation bounds~\cite{gaggioli2026limits} and the original cultivation estimates~\cite{gidney2024magic}, the final projection is ideal; Ref.~\cite{mehta2026practical} removes this assumption for cultivation. For fixed $\eta$ and budget $N$, we maximize the suppression order $\nu$, then minimize its coefficient. Since $A(0)=1$ in $\mathfrak C$, this coefficient equals that of $\tr[(\pc-P_T)\sigma]$. It sums nonnegative losses from $\nu$ distinct faulty locations, counting each Pauli assignment separately~\cite{aliferis2006quantum,paetznick2012fault}.

\begin{theorem}[The $T$ count fixes the order]\label{thm:order}
For the \hyperlink{circuitclass}{circuit class $\mathfrak C$} and joint projection of Eq.~(\ref{eq:metric}), let $n_d$ be the fewest $T^{\pm1}$ gates achieving $\ic=O(p^d)$. For every fixed finite $\eta=q/p\geq0$, $(n_1,n_2,n_3)=(1,14,15)$, and no circuit in $\mathfrak C$ achieves $\ic=O(p^4)$. For $15\leq N\leq22$, every cubic circuit has exactly 15 distinct nonzero labels of odd multiplicity, where the label of a phase gate is defined below. Exactly 35 unordered triples of these labels have sign faults whose product applies a logical $Z$.
\end{theorem}
The thresholds 1, 14 and 15 also hold under product-biased Pauli noise for every bias $1\leq\zeta\leq\infty$, at $q=0$ and $q=p$. At pure dephasing the 35 triples each give unit loss, and 15 gates attain this cubic bound (Supplemental Material, Sec.~X).

\emph{From paths to labels.}---As in phase-polynomial and sum-over-paths descriptions~\cite{amy2014polynomial,dawson2005quantum}, a $T^{\epsilon_t}$ gate contributes $\epsilon_t\ell_t$ to the phase in units of $\pi/4$, where $\ell_t$ is the binary linear form on its wire and $\epsilon_t=\pm1$. A $Z$ fault contributes the sign $(-1)^{\ell_t}$. The output and the deterministic parities select a space $V$ on which $F=\sum_t\epsilon_t\ell_t\equiv\epsilon_0\lambda+4\mu\pmod8$, where $\epsilon_0=\pm1$ is fixed by the constant logical frame. The linear form $\lambda$ distinguishes the logical cosets and $\mu$ gives a Pauli sign. A fault sign restricting to $\lambda$ on $V$ passes the checks and applies a logical $Z$ on every record, with loss one (End Matter and Supplemental Material, Sec.~I).

The label of a $T$ gate is the restriction to $V$ of the form on which it acts. Let $O$ be the set of nonzero labels that occur an odd number of times, and let $S=O\triangle\{\lambda\}$, with the origin added if necessary to make $|S|$ even. Expanding each binary parity as an integer polynomial modulo eight~\cite{amy2019t,campbell2017unified} shows that $S$ is the support of a codeword of the dual of the third-order Reed--Muller code; related divisibility conditions define triorthogonal codes and characterize stabilizer codes with a transversal $T$ gate~\cite{bravyi2012magic,rengaswamy2020optimality}. Such a support, if nonempty, has at least 16 points, and with exactly 16 it is an affine four-flat, that is, a four-dimensional affine subspace~\cite{macwilliams1977theory}. Cubic suppression requires $\lambda\in S$, since otherwise a single sign fault is logical. It also requires that $O$ contain no complementary pair $\{f,f+\lambda\}$, whose two sign faults would apply a logical $Z$. For $N\leq22$ either a 16-point support through the origin or a size-24 support forces such a pair (End Matter). The remaining four-flat $\lambda+U$ avoids the origin, so the nonzero labels of odd multiplicity are exactly
\begin{equation}
 f_u=\lambda+u,\qquad u\in U\setminus\{0\},\qquad U\simeq\F^4 .
 \label{eq:labels}
\end{equation}
For distinct nonzero $u$ and $v$, the labels $f_u$, $f_v$, and $f_{u+v}$ add up to $\lambda$. The $15\cdot14/6=35$ resulting unordered triples are the lines of the binary projective space $\mathrm{PG}(3,2)$ [Fig.~\ref{fig:structure}(a)], and we call the labels points. More generally, let $m$ count the unordered triples of distinct elements of $O$ that add up to $\lambda$. Choosing one gate at each of the three labels gives an undetected logical $Z$ under three sign faults. Repeated odd labels can give several physical triples per line, and gates with even-multiplicity or zero labels can also enter fault sets.

\emph{Cost of a line.}---The weight of a point is the total probability, in units of $p/15$, of the single sign faults with that label. A phase gate gives its point five units, and the operation before it at least one more. A CNOT after the gate adds at least one further unit, and before an $X$ readout the post-$T$ faults $Y$ and $Z$ act in the same way, so a point has weight at least seven unless its phase gate is the last operation on an output (Supplemental Material, Sec.~III). Such a final $T$ gate can give weight six at $q=0$, but then its $X$ and $Y$ faults also contribute: on each of the seven Fano lines of the Steane code, the supports of its weight-three logical operators~\cite{macwilliams1977theory}, three final $X$ or three final $Y$ faults give loss $1/2$. A fault that crosses a phase gate, that is, an $X$ or $Y$ fault just before it, has Pauli components that interfere~\cite{surti2026efficient,chan2026diagnosing}.

The seven output labels meet the 15 points in 0, 1, 3, or 7 points. We add the sign costs of the projective lines and any additional Fano lines to the $X$-type loss on all seven Fano lines. The lowest noiseless-idle sum consists of $10675$ sign units and $509/2$ $X$-type units, each in units of $p^3/3375$. At $q=p$ each of the 28 non-Fano lines costs at least $7^3$ units at the optimum, and each Fano line costs $7^3+511$.

\begin{theorem}[Sharp infidelity bounds]\label{thm:budget}
For circuits in $\mathfrak C$ with at most $N$ phase gates under Eq.~(\ref{eq:metric}), let $\nu_N$ be the highest order allowed by Theorem~\ref{thm:order} and $B_N^*(\eta)$ the minimum coefficient $B$ in $\ic=Bp^{\nu_N}+O(p^{\nu_N+1})$. At $q=0$, $B_N^*=7/15$ for $1\leq N\leq13$ and $B_{14}^*=98/75$. For $15\leq N\leq22$ the cubic minimum has a common value $B^*(\eta)$. The explicit polynomials in Supplemental Table~SIII give a continuous function, strictly increasing on its first eleven cubic pieces and constant on the twelfth [Supplemental Fig.~S1(c)]. Its endpoint values are
\begin{equation}
 B^*(0)=B^*(0^+)=\tfrac{21859}{6750},\quad
 B^*(\eta)=\tfrac{5194}{1125}\quad(\eta\geq\eta^*).
 \label{eq:best}
\end{equation}
Here $\eta^*\simeq0.74419$ is the positive root of $250\eta^3+375\eta^2+210\eta-467$. All pieces are attained with 15 gates. Figure~\ref{fig:budget} and Supplemental Table~SVI give the computer-assisted sharp minima at $q=0,p$ for budgets $N\geq23$. The optima at $N=28$ remain unchanged through $N=30$, and at $N=40$ only the optimum for $q=p$ decreases. At $N=48$ both minima first reach their output floors, the lower bounds that the seven output Fano lines impose at every budget: $B_N^*(0)=23/2250$ and $B_N^*(1)=812/675$ for every $N\geq48$.
\end{theorem}
For each fixed circuit in $\mathfrak C$ the corresponding $\liminf_{p\to0}\ic/p^{\nu_N}$ is at least $B_N^*(\eta)$ at the stated settings. A finite circuit attains equality in each case.

\emph{Beyond fixed circuits.}---We bound adaptive preparations through the number of magic inputs they consume. Let each of $t$ copies of $\ket T=(\ket0+\omega\ket1)/\sqrt2$, $\omega=e^{i\pi/4}$, independently suffer an unreported $Z$ with probability $x$. A protocol fixed independently of $x$ processes them with ideal stabilizer ancillas, Clifford gates, Pauli measurements, feedforward, discards and postselection into one ideally decoded qubit. It has order $d$ if its clean acceptance is positive and its conditional infidelity is $O(x^d)$. Let $n_{\min}(T,d)$ be the least such $t$. Balada Gaggioli and Mare\v{c}ek proved $n_{\min}(T,2)=9$ and $10\leq n_{\min}(T,3)\leq15$~\cite{gaggioli2026limitsa}.

\begin{theorem}[Noisy inputs]\label{thm:inputs}
For one decoded $T$ state, $n_{\min}(T,3)=15$. The lower bound is computer-assisted.
\end{theorem}
To prove the lower bound, we fix all outcomes and random choices of an accepted run, replace each discard by a Pauli measurement with a fixed outcome, and write its Kraus operator as a stabilizer state with one marked output qubit. Cubic protection means zero amplitude on the wrong output for every pattern of at most two input flips, and nonzero amplitude on the correct output without flips. After a projection onto even parity, the state has an even binary support whose intersection with its dual has dimension at least three. Exact tests of the possible supports and of their phases exclude every number of inputs up to 14. With 15 inputs, restoring the support removed by the parity projection shows that every such cubic map that succeeds with nonzero probability without faults is the Reed--Muller map, up to a permutation of the inputs, the Clifford $(X+Y)/\sqrt2$ on individual inputs, which preserves both magic eigenstates, the decoded logical frame and a scalar (Supplemental Material, Sec.~XIV).

\emph{Corollary (adaptive gate count).}---Under the independent circuit noise above, fix a noise-independent stabilizer protocol with $A(0)>0$ and $\ic=O(p^3)$. Each finite history whose joint success has positive probability without faults executes at least 15 $T^{\pm1}$ gates if they supply all the magic. The count includes the gates of failed attempts on that history. To prove this, we replace each $T^{\pm1}$ gate by the injection of a noisy magic input, which turns an input flip into a sign fault after the gate. Isolating at most two such faults and fixing all reported outcomes then gives a protected input protocol, even for a decision tree of unbounded depth, so Theorem~\ref{thm:inputs} applies~\footnote{Here joint success includes the final Steane projection, and for independent random seeds with continuous distributions the statement holds almost surely. The reduction from gates to inputs follows Ref.~\cite{gaggioli2026limits}. For comparison, at $q=0$ the quadratic thresholds are 14 in $\mathfrak C$, 10 for fixed-order circuits with arbitrary Cliffords and unit clean joint acceptance, and 9 with postselection (Supplemental Material, Secs.~IX and XVI).}.

\begin{theorem}[Optimality at fifteen gates]\label{thm:universal}
Under the independent circuit noise above, fix a noise-independent stabilizer protocol with $A(0)>0$ and $\ic=O(p^3)$. Its only source of magic is at most 15 $T^{\pm1}$ gates executed on every history. Assuming the computer-assisted classification of 15-input branches and the finite minimizations over local fault weights (Supplemental Material, Secs.~XIV and XV), $\liminf_{p\to0}\ic/p^3\geq B_G(\eta)$ when the outputs are delivered as described below. Fixed-order circuits attain the bound. With all one-qubit Cliffords, $B_G=B^*$ for native CNOT/CZ, and for all native two-qubit Cliffords $B_G$ is the ten-piece curve of Supplemental Table~SXII. Both give $21859/6750$ at $q=0$ (attained with 17 qubits) and $5194/1125$ at $q=p$.
\end{theorem}

The protocol may use single-qubit Pauli preparations and readouts, independent coins, postselection and arbitrary Pauli frames, and each reported outcome can determine the operations of the next layer. All seven outputs remain live, and so are exposed to idle noise also while the protocol waits for feedback, until they are delivered together after the last physical acceptance check. Classical processing and the final Pauli frame are free of noise. If instead the outputs are delivered together to noiseless storage before the final checks, the optimum keeps its noiseless-idle value at every $\eta$.

\emph{Proof idea.}---We fix the reported outcomes of a run and replace each phase gate by the injection of a magic state. By the classification of 15-input branches, every such run that is protected to third order and succeeds with nonzero probability without faults implements the 15-input Reed--Muller map, so its sign faults carry four-bit labels and three sign faults whose labels sum to zero apply a logical $Z$. Propagating faults through the local Cliffords near each output bounds from below the weights of its sign and bit-flip faults. Summing over disjoint triples then reduces the bound to a finite minimization for each native gate set, and a bound on the remaining terms that does not depend on the history covers protocols with unboundedly many retries (Supplemental Material, Sec.~XV).

\emph{Beyond commuting axes.}---The constant optimum $B^*(\eta)$ for 15--22 gates, which forms the plateau in Fig.~\ref{fig:budget}, and the sharp values from 23 gates onward in Theorem~\ref{thm:budget} concern $\mathfrak C$. With native Hadamards, deterministic fixed-order circuits attain $19801/6750$ at 19 gates and $9827/3375$ at 20--22 for $q=0$. At the same $q=0$, postselected circuits with other native Cliffords reach $26539/6750-64\sqrt2/75$ at 20--21 and $19879/6750-4\sqrt2/25$ at 22. A symmetry check on two magic inputs reduces the weight of faulty triples through the replaced Reed--Muller positions. Both sets of constructions also improve on this plateau at $q=p$ (Fig.~\ref{fig:budget} and Supplemental Material, Sec.~XVI). The optimum at 16--18 gates over general stabilizer protocols remains open.

\emph{Higher orders.}---An argument based on the hull of the support, that is, its intersection with its dual, gives $n_{\min}(T,d)\geq3d-2$ for $d\geq2$ ($3d-1$ for even $d$). Explicit protocols and finite exclusions give $20\leq n_{\min}(T,4)\leq35$, $23\leq n_{\min}(T,5)\leq49$ and $25\leq n_{\min}(T,6)\leq77$, and a family needs fewer than $223d$ inputs at every order $d$ (Supplemental Material, Sec.~XIV). The input cost thus grows linearly with the order, whereas in $\mathfrak C$ the retained Steane output stops at third order.

\emph{Width.}---In $\mathfrak C$, for $15\leq N\leq22$ the least width $W^*(\eta)$ attaining $B^*(\eta)$ lies in $[11,17]$ for noiseless idles (Supplemental Material, Sec.~XIII). Any positive idle strength requires at least 25 qubits, and $W^*$ steps to 26, 27 and 28 just above $\eta_1\simeq0.0417232$, $\eta_6\simeq0.2733117$ and $\eta_8\simeq0.2764200$ (Sec.~VIII and Fig.~S1). At $q=p$ equality forces seven disjoint four-qubit sets in one layer (Proposition~\ref{thm:width} in the End Matter).

\emph{Finite noise.}---The ratio $\ic/(Bp^3)$ reaches 1.10 at $p\simeq9.1\times10^{-4}$ for the 17-qubit circuit that attains the $q=0$ bound and at $1.4\times10^{-5}$ for the 28-qubit circuit that attains the $q=p$ bound. At $q=p=10^{-3}$ a 37-layer, 28-qubit, 15-gate schedule gives $\ic\simeq1.4536\times10^{-8}$ and $A\simeq60.8\%$. Integer bounds place its conditional infidelity at least $2.68\%$ below that of each of the 3\,789 schedules with 15 gates and $W\leq28$ in a numerical search over circuit schedules (Supplemental Material, Sec.~VII).

\emph{Outlook.}---For the computational-equator target on the rotated nine-site surface code~\cite{bombin2007optimal,tomita2014low}, $\mathfrak C$ retains the 15-gate cubic threshold, with sharp unit-bias coefficients at $q=0$ and $q=p$ for budgets 15--22 (Supplemental Table~SVII). Open questions are the exact noiseless-idle width within $[11,17]$ and the input minima at fourth and higher order.

\emph{Data availability.}---The circuits, the programs that evaluate them and the records of the numerical searches that support this Letter are included with its source files and four companion archives. The accompanying README file describes their contents and gives their checksums and checking instructions.

\begin{acknowledgments}
We used Anthropic Claude Opus 5.5 for derivations, editorial review, and revision, and OpenAI Codex and the OpenAI API (model \texttt{gpt-6.2-astra}) for circuit searches, numerical checks, and analysis scripts. AI tools also assisted with literature searches, bibliography preparation, citation checks, and figure-layout scripts. We checked the derivations, references, and numerical results, and take responsibility for the manuscript.
\end{acknowledgments}

\nocite{jain2026symmetry,kasami1976weight,takada2026exact,bravyi2013simulation,garcia1996asymptotic,sanjose2026asymptotically,guo2026explicit}
\bibliography{refs}

\onecolumngrid
\section*{End Matter}
\twocolumngrid
\emph{Proof of Theorem~\ref{thm:order} by phase extraction.}---Let $D$ be the shifts preserving the $Z$ readouts $\zeta$ and the computational-basis output. The $X$ readouts supply its Fourier characters. On $\ker\zeta$ the ideal amplitude ratios fix a linear section $s$ of the output map on the code support $C$. With $\omega=e^{i\pi/4}$ and $\Phi=\omega^F$, Fourier inversion gives $\Phi(s(c)+d)=\omega^{\epsilon_0\lambda(c)}(-1)^{b_0\cdot c}\Phi(d)$ for $d\in D$, where $\epsilon_0=(-1)^{\lambda(a(0))}$ and $b_0=\beta(0)$. The deterministic parities fix translation signs on a subspace $D_{\rm det}$ of $D$. On $V=s(C)\oplus D_{\rm det}$ this leaves $\epsilon_0\lambda$ plus four times a linear form in $F$ modulo eight. The boundary forms for $Z$ readouts, outputs and $X$ readouts separate paths. Every linear sign therefore shifts the ideal $X$ record and applies an output $Z$ up to phase. The two records have the same $X$ frame. Their detector shifts and corrected output sign are the restrictions to $D_{\rm det}$ and $s(C)$, respectively. A restriction equal to $\lambda$ thus applies logical $Z$ on every accepted branch (Supplemental Material, Sec.~I).

\emph{Small budgets.}---Without a phase gate every fault-free pure branch is a stabilizer state, and one gate gives a linear loss. For $1\leq N\leq13$ the support has fewer than 16 points and is therefore empty, which forces a gate labelled $\lambda$. Excluding a single logical sign fault at 14 gates leaves seven complementary pairs, each of joint sign weight at least $6\cdot7$. Explicit circuits with one and 14 phase gates attain the two resulting $q=0$ coefficients. For the 14- and 15-gate circuits at $q=p$, nonnegativity of the losses makes each fault pattern below the threshold order harmless, and each such pattern has positive weight at every fixed $\eta>0$. Obstructions that involve only gate faults persist at $\eta=0$ (Supplemental Material, Sec.~II).

\emph{Supports of size 24.}---The support $S$ is that of a codeword of $\mathrm{RM}(k-4,k)$, $k=\dim V$, so $|S|$ is 0, 16, or at least 24. If $|S|=24$ and $N\leq22$, then $S$ contains both $0$ and $\lambda$, since $|O|\leq N$. Its derivative $\Delta=S\mathbin{\triangle}(S+\lambda)$ has
\begin{equation}
 |\Delta|=48-2|S\cap(S+\lambda)|\leq44 .
\end{equation}
As a derivative, $\Delta$ has twice the size of the support of a codeword of $\mathrm{RM}(k-5,k-1)$, so $|\Delta|$ is 0, 32, or at least 48~\cite{kasami1970weight}. Thus $|\Delta|\leq32$, and the intersection $S\cap(S+\lambda)$ has at least eight points. It contains a pair outside $\{0,\lambda\}$ whose two sign faults apply a logical $Z$. For $|S|=16$, the same argument excludes four-flats through the origin. Removing $\lambda$ from the remaining affine four-flat gives Eq.~(\ref{eq:labels}).

\emph{Proof of Theorem~\ref{thm:budget}.}---For $q=0$ the four intersections of the output and phase labels each allow two local choices per output. Minimizing the sign and coherent line losses over these $4\cdot2^7$ assignments gives $(10675+509/2)/3375$ at the seven-point intersection (Supplemental Material, Sec.~III). For $q=p$ let $m$ count harmful unordered triples of distinct nonzero odd-multiplicity labels and let $h$ be the number of them that coincide with Fano lines. With $q=p$, a coincident line costs at least 854 units, every other Fano line at least 580 including its $Z$ term, and every remaining triple at least 343. Hence
\begin{align}
 3375 B&\geq343(m-h)+854h+580(7-h)\nonumber\\
       &\geq343m+3577 .
 \label{eq:timed}
\end{align}
Since $h\leq m$, the first line also gives $3375B\geq4060$. For fixed $\eta$, Supplemental Material, Sec.~VIII, minimizes the weighted line losses and matches each piece to a timed circuit.

\begin{proposition}[Seven disjoint quartets]\label{thm:width}
In $\mathfrak C$ with $q=p$ and $15\leq N\leq22$, any cubic circuit attaining $B=5194/1125$ has seven disjoint sets of four live qubits in layer $L-2$, where $L$ is the last layer. Each output is the target of a helper CNOT in $L-1$ and receives $T^{\pm1}$ in $L$, where the helper is read in $X$. Output and helper have distinct CNOT partners in $L-2$. Hence $W\geq28$, which a 28-qubit circuit attains [Fig.~\ref{fig:structure}(c)].
\end{proposition}

\emph{Proof of Proposition~\ref{thm:width}.}---At $q=p$ and $m=35$, equality in Eq.~(\ref{eq:best}) forces $h=7$. Each output receives its final $T$ after a helper CNOT, with the helper read in $X$ in the final layer. A preceding idle or shared CNOT within a pair raises its line cost. A CNOT linking two pairs can send undetected $X$ errors through both final phases. A delivery $X$ on their Fano line's third output then gives loss $1/8$ from just two faults. Excluding these events forces seven disjoint quartets. At intermediate ratios, counting the live partners of early outputs and late helpers gives the width steps (Supplemental Material, Secs.~IV and VIII\,C and Tables~SIII and SIV).

\emph{Larger budgets and the output floor.}---Through 47 gates the support has at most 48 points. An exact computer-assisted count of the supports, each projected along a marked nonzero direction, shows that the catalogue of small codewords is complete in this range~\cite{nezami2022classification,wills2026classification,wills2026generalised}. Enumeration of logical points, output spaces and feasible phase signs gives the two sets of lower bounds in Theorem~\ref{thm:budget}. Scheduled circuits attain each step (Supplemental Material, Secs.~V and XI). At 48 gates both coefficients reach their output floors.

At $q=0$ each output's final operations give sign and flip weights $(z,x,y)$ dominating $(1,2,1)$ or $(2,1,1)$. On a Fano line $\{i,j,k\}$ they contribute $z_iz_jz_k+(x_ix_jx_k+y_iy_jy_k)/2$. Summing the seven lines and minimizing over the $2^7$ choices gives $14+41/2=69/2$ units, hence $B\geq23/2250$ at any budget. For fixed finite $\eta$, requiring all idles fault-free multiplies each specified active triple's probability by $1+O(p)$. Its cubic contribution persists. These seven lines therefore preclude fourth order in $\mathfrak C$ at every budget (Theorem~\ref{thm:order}). Deleting one coordinate from a 49-coordinate parent gives a 48-gate phase block free of harmful gate-sign triples. Measured in $X$ after preparation jointly with Steane, it attains the floor with zero lower-order loss (Supplemental Material, Sec.~V).
\end{document}


\title{Supplemental Material for\\
\textit{Tight Bounds for Magic \texorpdfstring{$T$}{T}-State Preparation}}
\author{Jianshuo Gao}
\affiliation{School of Physics, Peking University, Beijing 100871, China}
\author{Xiao Yuan}
\email{xiaoyuan@pku.edu.cn}
\affiliation{Center on Frontiers of Computing Studies, School of Computer Science, Peking University, Beijing 100871, China}
\author{Yuan Yao}
\email{yuan.yao@pku.edu.cn}
\affiliation{Center on Frontiers of Computing Studies, School of Computer Science, Peking University, Beijing 100871, China}

\maketitle
\setcounter{secnumdepth}{2}
The circuits, the programs that evaluate them and the records of the computer-assisted searches used below are included with the source files of the Letter and its four companion archives.
\section{Phase and detectors in a fixed circuit}
Let $C_0$ be the binary span of the Steane $X$ stabilizers, $\bar x$ an $X$ logical representative, $C=C_0\oplus\langle\bar x\rangle$, and $\lambda:C\to\F$ the indicator of the logical-one coset. The amplitude of $c\in C$ in the target state is proportional to $\omega^{\lambda(c)}$, where $\omega=e^{i\pi/4}$. A linear sign on $C$ is a stabilizer if it is zero, a logical $Z$ if it equals $\lambda$, and is detected by an $X$ stabilizer otherwise.

Give each $\ket{+}$ preparation a fresh binary variable. The assignments $u$ specify computational paths, with linear boundary forms $o$ for the seven outputs and $\zeta$ for the $Z$ readouts. A discarded lifetime ends in a virtual, unreported $Z$ readout. We average over its outcome without adding a physical noise location. Purity of the corrected ideal output ensures that each nonzero refinement gives the same state. For a destructive $X$ readout, $y_i$ is its incoming bit. For a retained $X$ projection, expand its outgoing eigenket using a fresh bit and let $y_i$ be the XOR of incoming and outgoing bits. The bra and ket then contribute the common true outcome $\xi_i$ times $y_i$ in the sign exponent. This includes consecutive projective readouts. A report is the recorded outcome of a readout, which a readout fault can flip. A flip of a single report affects its recorded bit only. Write $\Phi(u)=\omega^{F(u)}$ and $F(u)=\sum_t\epsilon_t\ell_t(u)$. Up to a common normalization, the output for records $(\mathbf z,\boldsymbol\xi)$ is
\begin{equation}
 \sum_{u:\zeta(u)=\mathbf z}\Phi(u)(-1)^{\boldsymbol\xi\cdot y(u)}\ket{o(u)} .
 \label{eq:branch}
\end{equation}
The joint map $(o,\zeta,y)$ is injective, as one sees by reversing the linear CNOT maps and keeping the computational-basis value whenever a wire ends. In particular $y$ is injective on $D=\ker\zeta\cap\ker o$.

\emph{Logical-phase lemma.} Choose $\mathbf z=0$, which has positive total probability by orthogonality in $\boldsymbol\xi$, and write $a_0=a(0)$ and $b_0=\beta(0)$. Every nonzero branch at this $\mathbf z$ has support $a_0+C$. For any output string in $o(\ker\zeta)$ the $y(u)$ on its fiber are distinct and $|\Phi(u)|=1$, so Fourier orthogonality gives a nonzero amplitude for some $\boldsymbol\xi$. Conversely, a nonzero ideal branch has every string of its support. Hence $o(\ker\zeta)=a_0+C$. Since the left side contains zero, $a_0\in C$ and the support equals $C$. With $\epsilon_0=(-1)^{\lambda(a_0)}$, the raw logical phase of $c\in C$ relative to $c=0$ is $\omega^{\epsilon_0\lambda(c)}$.

Take any linear section $s_0:C\to\ker\zeta$ of $o$. In Eq.~(\ref{eq:branch}) the amplitude of $c$ equals its known ideal ratio times the amplitude of zero, so inserting the prescribed record-dependent frame gives the following identity for every $\boldsymbol\xi$, including branches of probability zero,
\begin{equation}
 \sum_{d\in D}\Phi(s_0(c)+d)(-1)^{\boldsymbol\xi\cdot y(d)}
 =\omega^{\epsilon_0\lambda(c)}(-1)^{b_0\cdot c}(-1)^{\boldsymbol\xi\cdot [y(s_0(c))+G^{\mathsf T}c]}
   \sum_{d\in D}\Phi(d)(-1)^{\boldsymbol\xi\cdot y(d)} .
\end{equation}
Since changing $\boldsymbol\xi$ by a vector orthogonal to $y(D)$ leaves both Fourier sums unchanged, it follows that $y(s_0(c))+G^{\mathsf T}c=y(Jc)$ for a unique linear $J:C\to D$. With $s=s_0+J$, Fourier inversion gives
\begin{equation}
 y(s(c))=G^{\mathsf T}c,\qquad
 \Phi(s(c)+d)=\omega^{\epsilon_0\lambda(c)}(-1)^{b_0\cdot c}\Phi(d)\quad(d\in D).
 \label{eq:section}
\end{equation}

\emph{Detector directions.} A deterministic parity with $X$-outcome mask $b$ is constant on the support of the Fourier sum at $c=0$, so the same orthogonality argument gives $b=y(d_b)$ for a unique $d_b\in D$. If the parity takes the value $\delta_b$ at $\mathbf z=0$, translation by $d_b$ multiplies $\Phi$ on $D$ by $(-1)^{\delta_b}$. Parities containing only $Z$ outcomes have $d_b=0$. The vectors $d_b$ span $D_{\rm det}$, and on $V=s(C)\oplus D_{\rm det}$ we have
\begin{equation}
 F(s(c)+d)\equiv\epsilon_0\lambda(c)+4[b_0\cdot c+\mu(d)]\pmod 8,\qquad d\in D_{\rm det},
 \label{eq:identity}
\end{equation}
with $\mu$ linear. We extend $\lambda$ by zero on $D_{\rm det}$. The restricted form on output $j$ is $f_j(s(c)+d)=c_j$.

\emph{Sign-action lemma for all records.} For any sign form $\phi$, injectivity of $(\zeta,o,y)$ implies $\phi=\delta\cdot\zeta+\gamma\cdot o+\alpha\cdot y$ for binary vectors $\delta,\gamma,\alpha$. Equation~(\ref{eq:branch}) therefore gives the faulty uncorrected branch at $(\mathbf z,\boldsymbol\xi)$ as $(-1)^{\delta\cdot\mathbf z}Z^\gamma$ times the ideal branch at $(\mathbf z,\boldsymbol\xi+\alpha)$. This identity also holds for zero-amplitude branches. With the stated frame, the two corrected outputs differ by $Z^{\gamma+G\alpha}$ up to an overall phase for every $\mathbf z$. A detector with mask $b$ changes value by $\alpha\cdot b=\phi(d_b)$, and the output sign on $c$ is $(\gamma+G\alpha)\cdot c=\phi(s(c))$ by Eq.~(\ref{eq:section}). If $\phi|_V=\lambda$, all checks pass and the corrected output is $Z_L\ket{T_L}$, giving loss one. A zero restriction gives zero loss. Each other restriction triggers a detector or an $X$ stabilizer of the final projection. The fixed matrix $G$ and deterministic ideal parities enter explicitly. Theorem~18 of Ref.~\cite{gaggioli2026limits} obtains a related classification for $Z$ faults following phase gates for correct nonadaptive preparations accepted ideally with certainty. There the propagated faults act as $I$ or $Z$ at each later phase gate and on the data entering the ideal CSS decoder, which takes logical $Z$ to $Z$; some post-phase faults reach it as logical $Z$. The restriction to $V$ here identifies the detector shift and output sign of any linear sign on each record, including with the stated frame.

\section{The support of the nonzero labels of odd multiplicity}
Identify $V^*$ with $\F^k$. Multiply Eq.~(\ref{eq:identity}) by $\epsilon_0$ and collect the signed multiplicities of the nonzero restricted gate forms, subtracting the logical form and the linear sign term with coefficient four. This normalization preserves their parities and the availability of either gate sign. Their integer coefficients $a_f$ obey $\sum_f a_f f(v)=0$ modulo eight for all $v$. For a nonempty set $J$ of basis coordinates, the coefficient of $\prod_{j\in J}v_j$ in this expression is
\begin{equation}
 (-2)^{|J|-1}\sum_{f:\,f_j=1\ {\rm for\ all}\ j\in J} a_f .
\end{equation}
Evaluating on binary inputs determines the multilinear coefficients by inversion on subsets. For $1\leq|J|\leq3$ the sum of $a_f$ must be even. The indicator of the forms with odd coefficient, with the origin added if its Hamming weight is odd, is therefore orthogonal to every monomial of degree at most three. By Reed--Muller duality~\cite{macwilliams1977theory} its support $S$ is that of a codeword of $\mathrm{RM}(k-4,k)$ (a negative order denotes the zero code); the punctured code plays the same role in $T$-count optimization~\cite{amy2019t}. If $O$ is the set of nonzero gate labels of odd multiplicity, before the logical form is subtracted, $S$ is $O\mathbin{\triangle}\{\lambda\}$, with the origin added if needed. Nonzero codewords of $\mathrm{RM}(k-4,k)$ have Hamming weight at least 16, those of weight 16 are affine four-flats, and the next possible weight is at least 24~\cite{kasami1970weight}. A derivative $S\mathbin{\triangle}(S+\lambda)$ has twice the weight of a codeword of $\mathrm{RM}(k-5,k-1)$, hence weight zero, 32, or at least 48~\cite{kasami1970weight}.

If $1\leq N\leq13$, the support has fewer than 16 points and must be empty, so $\lambda\in O$: at least one gate has a $Z$ fault that is already logical. That gate cannot be the last operation on an output, because no single output of a distance-three code carries the logical form, so by Sec.~\ref{sec:local} its label has weight at least seven. A verified circuit can compute a logical parity onto one wire, apply a $T$ gate, uncompute the parity, and verify the block again, which gives the linear coefficient $7/15$. If $N=14$ and the linear loss vanishes, a four-flat must contain $0$ and $\lambda$, and its 14 other points form seven pairs $\{f,f+\lambda\}$. At most one point of each pair can be terminal, since a weight-two logical $Z$ is excluded. The product of the two weights of a pair is therefore at least $6\cdot7$, which gives $7\cdot42/15^2=98/75$. A circuit with 14 $T$ gates attains this value. Both optimal coefficients in this paragraph refer to $q=0$. Zero phase gates cannot prepare the target, since each pure branch of a stabilizer circuit has a stabilizer output. We call a circuit that attains a lower bound a witness. Giving the one-gate witness a serial schedule preserves its nonzero linear term and gives first-order suppression with noisy idles. In the serial 14-gate witness, including every live idle gives zero linear loss and a quadratic coefficient of $51059/225$ at $q=p$. This last fraction establishes attainability of the order only. We checked these circuits by exact path sums for $q=0$ and $q=p$.

For $15\leq N\leq22$, a support of 24 points would contain both zero and $\lambda$, and the derivative argument of the End Matter then forces a complementary pair, which gives a nonzero quadratic loss. A 16-point support containing the origin fails in the same way. The condition that no complementary pair occur parallels the distinct-syndrome criterion for distance-three distillation factories~\cite{jain2026symmetry}. The remaining affine four-flat gives exactly 15 distinct nonzero labels of odd multiplicity, with 35 unordered triples of these labels summing to $\lambda$. A label can occur more than once, and zero can have either parity. The argument makes no assumption about connectivity or about where the $T$ gates are placed.

As a check on the meaning of the count, replace the first $T^\dagger$ of the 17-qubit $q=0$ witness by $T^\dagger,T,T^\dagger$ on the same wire. Their product is the original gate. Up to two faulty locations at or outside the replacement expand as linear combinations of Pauli assignments at up to two old locations. Every detector-passing amplitude orthogonal to the target vanishes on each such assignment, hence on their linear combinations. The seven lines through the repeated point now have three location realizations each. The other 28 have one each, giving $49$ harmful triples of phase-gate $Z$ faults on the same 35 label lines. In three existing layers of either 15-gate witness, prepare a fresh $\ket{0}$ ancilla, apply one $T$, and ignore its $Z$ readout. Its zero label now occurs once. The spectator neither delays another wire nor enters a check or frame. Summing its independent record traces a normalized subsystem, preserving acceptance and loss even with noisy idles.

\st{Dependence on the frame}
The label identity uses a frame linear in the $X$ records at fixed $Z$ records. A 19-phase commuting circuit can instead require the logical correction $Z^{m_1m_2}$ on two independent fair reports. All single and double post-phase signs are suppressed, although the frame truth table has odd parity. A variant records $(m_1,m_2,m_1m_2)$, whose support fills only half its affine hull. For fixed order, commuting rotation axes, deterministic clean checks and arbitrary Pauli frames, a computer-assisted count gives sharp sign-suppression thresholds 14 and 15. If all single signs are harmless, each positive clean record at 14 has at least seven full-loss pairs. If singles and doubles are harmless, each such record at 15--18 has at least 35 full-loss triples. The general 19--22 triple bound remains open. These counts concern post-phase $Z$ faults.

\section{Local fault weights with noiseless idling}\label{sec:local}
The weight of a nonzero label is the sum of the probabilities, in units of $p/15$, of all single sign faults with that restriction. Before a $T$ gate, a CNOT can leave $Z$ on its wire with weight one, and a preceding $T$ gate or $\ket{+}$ preparation provides weight five or 15. A preceding $Z$ preparation or recorded $Z$ measurement would make the restricted form zero. After the $T$ gate, $Z$ on a control passes through the next CNOT as $Z$ on the control, and $Z$ on a target passes as $ZZ$. If the next operation is an $X$ readout, the post-$T$ faults $Y$ and $Z$ have the same conditional action up to phase since $Y=iXZ$ and the left $X$ acts as a scalar on the measured eigenbra. These two alternatives on the same gate already supply ten units, also for repeated readouts with independent report flips. If the next operation is another phase gate, its own $Z$ supplies a further five units. A discard or a $Z$ readout gives zero restriction. Thus a nonterminal point has at least seven units and a point ending on an output has at least six.

For each output we record the weights $(z,x,y,c_x,c_y)$. Here $z$ is the weight of its sign class; $x$ and $y$ are the weights of the faults that leave a single $X$ or $Y$ on it after its last gate; and $c_x$ and $c_y$ are the weights of the faults that place $X$ or $Y$ on it immediately before a final $T$ gate, which we call crossing faults. An output is a point output if its restricted form is one of the 15 points. A tuple dominates another if no entry is smaller. A point output dominates $(6,5,5,2,1)$ or $(7,1,1,0,0)$. For the first alternative, consider the last CNOT before a final $T$ gate, with the output as target. Its $X$ and $Y$ faults and an $X$ just before the CNOT give crossing weights $(2,1)$. If the target was fixed by a $Z$ measurement, it copies its control, and an additional sign fault on that control increases $z$. When the output is the control, a preceding $Z$ passes through, giving $z\geq7$, and a preceding $T$ gate already gives more than six units. If the output form is a point but the last operation is a CNOT, the point has a nonterminal $T$ gate and $z\geq7$.

An output whose form is not a point, a nonpoint output, dominates $(1,2,1,0,0)$ or $(2,1,1,0,0)$. A final CNOT with the output as target transmits an earlier $X$ on that target. If the target had just been measured in $Z$, the copied control and target carry the same form, and a $ZY$ fault on the CNOT supplies the second $X$ contribution. A final CNOT controlled by the output similarly preserves an earlier $Z$, and a final $T$ gate gives at least the first of these two tuples. The one-qubit marginal of the Steane state excludes a final unentangled preparation on an output. In these counts, different Paulis on the same gate are separate events.

The Steane output labels are the seven nonzero displacements in a three-dimensional space offset by $\lambda$, so they meet the 15 points in $0$, $1$, $3$, or $7$ points. Let $P$ denote the set of outputs whose labels are among these points, and $\mathcal L_7$ the set of Fano lines. Three disjoint families of fault triples contribute to the loss:
\begin{enumerate}
\item For each of the 35 projective lines, one sign fault from each point class. Their signs multiply to $\lambda$. Points without an output have weight at least seven.
\item For each Fano line not already counted, the product of the three output sign weights. Their combined sign is also $\lambda$.
\item For each Fano line, the loss due to three output $X$-type faults, using both the $X$ and $Y$ faults after the final $T$ gates and the crossing faults.
\end{enumerate}
Three selected events contributing positive loss occupy distinct locations, because two Pauli events at one CNOT multiply to a Pauli there, which together with the third fault would already cause loss at second order. The same argument applies to one-qubit depolarizing locations. The three families are disjoint as triples of specified Pauli events, although different assignments can occupy the same three physical locations.

To obtain the line loss in the third family, we use $T^{\pm1} X T^{\mp1}=(X\pm Y)/\sqrt2$ and expand in Pauli strings. The Steane code has no weight-two stabilizer, so on the line only the all-$X$ and all-$Y$ terms with the required syndrome survive the code projection. Without a crossing fault they have loss $1/2$ each. With one crossing fault, the Paulis left on the other two outputs after their $T$ gates must be equal, and the loss is $1/4$. With two crossing faults the loss is $1/8$ for either Pauli, $X$ or $Y$, on the third output. With three crossing faults the two components interfere: for either sign product of the three $T$ gates, one parity of the number of $Y$ before the gates has loss $1/4$ and the other has zero. Taking the smaller of the two weighted sums gives a lower bound for all sign choices.

For example, when $P$ contains all seven outputs, the contribution of the first family is
\begin{equation}
 \sum_{\{i,j,k\}\in\mathcal L_7}z_i z_j z_k+4\cdot49\sum_{i=1}^7 z_i .
\end{equation}
Each Fano point lies on four further projective lines. For $|P|=0$ the expression is $35\cdot343$; for $P=\{i\}$ it is $7\cdot49 z_i+28\cdot343$; and for a line $P=\{i,j,k\}$ it is $z_i z_j z_k+6\cdot49(z_i+z_j+z_k)+16\cdot343$. These four expressions, the additional Fano $Z$ lines, and the $X$-type line losses derived above define a minimization over $4\cdot2^7$ assignments. Divided by $15^3$, the resulting lower bounds, in order of increasing $|P|$, are $24079/6750$, $46991/13500$, $4561/1350$, and $21859/6750$. The last uses four terminal weight-six choices and three weight-seven choices on a Fano line, and the 17-qubit circuit attains it. We verify this integer minimization by exact computation.

\section{Idle noise with \texorpdfstring{$q=p$}{q=p} and the width at equality}
Let $L$ be the final layer. Here the last operation on an output means its location in layer $L$, including a possible idle. An idle location now has weight five for each Pauli. A CNOT in the last or second-to-last layer that leaves $XX$ or $ZZ$ on two outputs, without a readout that detects it, would combine with a single fault on the third output of their Fano line to give a loss with two faults. One degenerate pattern can be excluded directly. A Steane output cannot be constant when the $Z$ readouts are fixed, and a fresh free bit cannot change only that output at fixed $\mathbf z$, since $C$ has no word of weight one. An output therefore cannot be taken from a single fresh, unverified qubit.

If the last operation on the output is a $T$ gate, $x=y=5$, and $(z,c_x,c_y)$ dominates one of
\begin{equation}
 (7,4,2),\quad(8,3,3),\quad(9,2,2),\quad(11,6,6),\quad(11,5,5).
 \label{eq:timedcases}
\end{equation}
An idle location in layer $L-1$ gives $(11,6,6)$, and a $T$ gate there gives $(11,5,5)$. Consider a CNOT in layer $L-1$. A partner measured in layer $L$ in the $X$ or $Z$ basis is insensitive to the identity and to the Pauli of that basis on itself, so the CNOT supplies two faults for each of $Z$, $X$, and $Y$ on the output that leave the readout unchanged. If the output $j$ is the target and its control $r$ is read in $X$, both $X_j$ and $X_r$ inserted just before the CNOT reach $j$ without changing the readout. This gives $z\geq5+2=7$ and $(c_x,c_y)\geq(2+1+1,2)$. If $j$ was freshly fixed by a $Z$ readout, it copies $r$, which adds two sign faults on $r$. If $r$ was freshly fixed by a $Z$ readout, its restricted sign vanishes, which adds sign choices on the CNOT. Both exceptional cases dominate $(9,2,2)$. A fresh $\ket{+}$ on either of the two wires would introduce a forbidden independent output bit. If $j$ controls a CNOT whose target is read in $Z$, two earlier $Z$ faults reach $j$, giving $(9,2,2)$. For the other two combinations of CNOT orientation and readout basis, all three earlier output Paulis pass, giving $(8,3,3)$. If the partner is discarded, it supplies four Paulis at the CNOT for each Pauli on the output, and the tuple again dominates $(9,2,2)$.

If the output ends with a CNOT or an idle location and $f_j$ is not a point, the weights $(z,x,y)$ after that operation dominate one of
\begin{equation}
 (8,6,6),\quad(6,8,6),\quad(7,7,7).
\end{equation}
A last CNOT with a discarded partner contributes four to each weight, and a final idle location five. A preceding CNOT with a measured partner contributes at least two to each. If the partner detects $X$ faults, two earlier $Z$ faults pass; if it detects $Z$ faults, two earlier $X$ faults pass, except in the case fixed by a readout described above, where two extra sign faults are available. The remaining orientations pass one earlier fault of each type. A preceding idle location or $T$ gate alone contributes five to each. For a point output, we include the $T$ gate on that form and a fault of the operation before it. The tuples $(z,x,y)$ then dominate one of
\begin{equation}
 (10,9,9),\quad(13,6,6),\quad(12,8,6),\quad(12,7,7).
\end{equation}
The first occurs when the $T$ gate is the operation just before the last one on the output. If the $T$ gate immediately precedes the second-to-last CNOT, its five units replace the one-unit earlier sign fault counted above, and a fault of the operation before the $T$ gate adds one more unit. Otherwise its five units and the one-unit sign fault before it are both added. When two terms use different wires of a common earlier CNOT, they use distinct Pauli events. A nonterminal point away from the outputs still has $z\geq7$.

We use the line losses of Sec.~\ref{sec:local} with these tuples, including the product of the three $z$ weights. With exactly $0$, $1$, $2$, or $3$ point outputs on a Fano line, the minima in units of $p^3/3375$ are $580$, $652$, $742$, and $854$. Only three outputs of type $(7,4,2)$ attain the last minimum. With $m$ harmful unordered triples of distinct nonzero odd-multiplicity labels, of which $h$ coincide with Fano lines, this proves the bound of the End Matter. If $m=35$, equality requires seven coincident lines and seven outputs of type $(7,4,2)$.

\emph{Proof of Proposition~1 of the Letter (seven disjoint quartets).}---For an output $j$ of this type, the gate in layer $L-1$ is $\mathrm{CNOT}_{r\to j}$, and $r$ is read in $X$ in layer $L$. If $j$ or $r$ idled or had a $T$ gate in layer $L-2$, its earlier $X$ weight would be five, making $c_x\geq8$. If $j$ and $r$ shared a CNOT in layer $L-2$, its $Z_jZ_r$ and $Y_jY_r$ faults would propagate through $\mathrm{CNOT}_{r\to j}$ to $Z_j$, up to an $X_r$ that the readout erases, and the sign weight would be at least eight. With the other two outputs optimal, these two alternatives cost at least 980 and 903 per line, both above 854. A $Z$ preparation has an $X$ fault of weight 15, and the other cases with a fresh wire are excluded by correctness or by their extra sign weight. Thus $j$ and $r$ must each have a distinct CNOT partner in layer $L-2$, and we call $j$, $r$ and these two partners the quartet of the output.

The two earlier partners are distinct for one output because gates in a layer act on disjoint wires. The seven pairs $\{j,r_j\}$ are disjoint since their CNOTs share the same layer and each $r_j$ is measured while each output receives a phase gate in $L$. For different outputs, a shared earlier partner either requires two gates on that partner in one layer or it belongs to the other output--helper pair. In the latter case a gate joins the two pairs, as follows. A gate shared between $\{j,r_j\}$ and $\{k,r_k\}$ can leave $XX$ on its two qubits. In the next layer an $X$ on $r_j$ is copied onto $j$ and disappears at the $X$ readout, while an $X$ already on $j$ stays there, and the same holds for $k$. A single $X$ fault after the last $T$ gate of the third output of their Fano line then gives two crossing faults and one fault after the gate, with loss $1/8$. Since gates in one layer act on disjoint qubits, all $4\cdot7$ wires are distinct. The 28-qubit circuit of the Letter attains this width with every idle location included. The proof fixes the final $T$, the incoming CNOT, the $X$ readout of its control, and the distinct partners in layer $L-2$. Panel 1(c) gives the additional operations used by the witness.

\emph{Partners of the outputs in the last two layers.}
For each output $j$ we count the distinct non-output CNOT partners in layers $L-1$ and $L$, counting a reused partner once. All seven outputs are already live in $L-1$. A newly prepared output followed only by a one-qubit operation would be unentangled. For a final CNOT with a traced partner, a fresh $Z$ eigenstate used as control stays fixed. Used as target it copies the control, and tracing the control removes coherence between the copied values. A fresh plus target is unchanged, while a plus control introduces a freely varying single output bit or becomes dephased on tracing its partner. These alternatives cannot produce the pure ideal Steane state at fixed $Z$ records, because it has nonconstant coordinates and its support $C$ contains no word of weight one. A retained terminal projective readout also leaves a product eigenstate on that output.

Two outputs cannot meet in a CNOT at $L$ or $L-1$. A $ZZ$ fault there survives later phase gates or a CNOT to a traced partner, up to a Pauli on that partner, and a sign fault at the third output completes a logical Fano line. Now suppose $r$ meets $j$ at $L-1$ and a different output $k$ at $L$. If $r$ controls the final CNOT, take $X_jX_r$ on the earlier CNOT, which reaches $j,k$ as $XX$, possibly crossing a final phase gate on $j$, and a final $X$ fault on the third output then gives positive loss. If $k$ controls $r$, use $Z_jZ_r$ and complete the line with a final $Z$. Each contradiction uses two physical faults. Every partner at $L$ has been prepared by $L-1$. Together with disjoint gates within a layer this proves that the partner sets of different outputs are disjoint and all are live at $L-1$. Thus any proven lower bounds $s_j$ on these partner counts obey $\sum_j s_j\leq W-7$.

\emph{Refined terminal cases.}
Write the tuple as $(z,x,y,c_x,c_y)$ in the notation of Sec.~\ref{sec:local}, write $g$ for the slot at $L-1$, the location of the output wire in that layer, and consider first a final $T$ or $T^\dagger$. Then $x=y=5$, and the following rows give $(z,c_x,c_y;s,e)$. Here $s$ is a lower bound on the partner count, and the indicator $e=1$ means that $g$ targets $j$ from a helper read in $X$ and both wires have distinct CNOT partners at $L-2$. The rows are available whether or not the output label is an odd point.
\begin{center}
\begin{tabular}{lrrrrr}
Configuration before the final phase gate & $z$ & $c_x$ & $c_y$ & $s$ & $e$\\ \hline
Target, $X$ readout, two earlier partners & 7&4&2&1&1\\
Target, $X$ readout, one shared earlier CNOT & 8&4&2&1&0\\
Target, $X$ readout, earlier one-wire slot & 7&8&2&1&0\\
Other undetecting orientation & 8&3&3&1&0\\
Control, $Z$ readout or extra signs & 9&2&2&1&0\\
Idle at $g$ & 11&6&6&0&0\\
Phase gate at $g$ & 11&5&5&0&0
\end{tabular}
\end{center}
For the target/$X$ case the two invisible Paulis on the measured control give two choices per output Pauli at $g$, and an $X$ on either wire before $g$ reaches the output. Two distinct CNOTs supply one earlier $X$ each, and a shared CNOT supplies the additional $ZZ$ and $YY$ sign choices described above. A one-wire antecedent supplies at least five $X$ units whenever allowed here, a $Z$ preparation supplies 15, and a free plus input allows an independent single-coordinate change. For a retained $Z$ readout on the target, its new value is the control value up to a known bit, so $Z_r$ and $Y_r$ yield two extra sign choices in addition to $Z_j$ and $Z_jX_r$. For a fixed control all four $Z_jQ_r$ choices, with $Q_r=I,X,Y,Z$, have the same restricted sign. These fixed-record cases use the extra-sign row. A control/$Z$ pair passes both earlier signs, and the two remaining orientations transmit all three earlier output Paulis. A traced partner allows all four Paulis on itself.

For a final CNOT to a traced partner put $c=4$, $s=2$ for a distinct measured partner at $g$. For a final idle put $c=5$, $s=1$. Both contribute $c$ units per Pauli. The following rows give the weights of a nonpoint output ending in either operation and the increment to $z$ if the output is a point. Here $c_x=c_y=0$ and the stated $s$ applies to each row.
\begin{center}
\begin{tabular}{lrrrrr}
Configuration at $g$ and its antecedents & $z$ & $x$ & $y$ & $e$ & extra $z$ for a point\\ \hline
Control/$Z$ or fixed-record extra signs & $c+4$&$c+2$&$c+2$&0&5\\
Target/$X$, distinct earlier partners & $c+2$&$c+4$&$c+2$&1&6\\
Target/$X$, shared earlier CNOT & $c+3$&$c+4$&$c+2$&0&6\\
Target/$X$, earlier one-wire slot & $c+2$&$c+8$&$c+2$&0&6\\
Other orientation & $c+3$&$c+3$&$c+3$&0&5
\end{tabular}
\end{center}
Here the measured partner gives two post-CNOT choices for each Pauli. The antecedent propagation above supplies the increments. If an odd phase label occurs earlier, its $T$ supplies five sign units and the operation before it at least one. Where an earlier unit of sign was counted already, the net increment is five. In the shared-CNOT row the distinct $ZZ,YY$ choices leave a sign available even when an earlier one is used for the point. A point whose representative $T$ immediately precedes a final CNOT may instead use $(z,x,y;s,e)=(10,9,9;1,0)$. A final CNOT following an idle or phase gate contributes at least $(8,8,8;1,0)$ for a nonpoint. Reusing the same CNOT partner also gives at least these weights since conjugation permutes the two-qubit Paulis and the partner is traced. For a point in the latter case one may use $(13,8,8;1,0)$. A traced partner at $g$ supplies four choices per output Pauli and is covered by the same conservative rows. Two final one-wire slots allow $(10,10,10;0,0)$ for a nonpoint or $(11,10,10;0,0)$ for a point. The $(8,8,8;1,0)$ and $(13,8,8;1,0)$ rows are already in the table at $c=5$. The seven terminal rows, the twenty measured-partner rows, and the three additional distinct rows exhaust the 30 local alternatives. Some configurations dominate several rows and require only one of them.

\emph{Disjoint quartets and minimization.}
The disjointness argument also applies to $e=1$ outputs ending in a CNOT or an idle location. At $L-2$ a collision of two such quartets would either use one wire twice in a layer or join their two output--helper pairs by a CNOT. In the latter case its $XX$ fault reaches both outputs as an $X$ before the final layer, with any extra $X$ on the helpers erased by their readout. A single final $X$ on the third output of the Fano line yields loss $1/8$, $1/4$, or $1/2$ when two, one, or zero of the first two errors cross a final phase gate, by Sec.~\ref{sec:local}. Since every case contradicts cubic suppression, $4\sum_j e_j\leq W$.

For the 15--22 plateau let $\mathcal P$ be the 35 projective lines and $\mathcal L$ the seven output Fano lines, identifying labels shared by the two sets. Give each non-output point weight $z=7$ and the output labels the weights of their chosen rows. Let $X_\ell$ be the coherent $X$-type line loss of Sec.~\ref{sec:local}, including its smaller allowed three-crossing parity sum. In units of $p^3/3375$ define
\begin{equation}
 \Phi(W)=\min\left\{
 \sum_{\ell\in\mathcal P\cup\mathcal L}\prod_{j\in\ell}z_j+
 \sum_{\ell\in\mathcal L}X_\ell:
 \quad\sum_j s_j\leq W-7,\quad 4\sum_j e_j\leq W
 \right\}.
 \label{eq:widthmin}
\end{equation}
The minimum runs over the four intersections of sizes $0,1,3,7$ and the eligible rows at the seven outputs. At each output choose the eligible row that holds for its actual operations, so that each real circuit supplies an assignment. Every included event has nonnegative loss, and the union counts each sign line once. This proves $3375B\geq\Phi(W)$. Testing the three-output tuples gives minima $580,652,742,854$ with zero through three point outputs. Only the first terminal row on all three outputs gives 854 for three points. With the other two fixed at that row the shared-CNOT and one-wire substitutions give 903 and 980. If $h$ Fano lines are projective, the lower bound is $343(35-h)+854h+580(7-h)$. Equality at $5194/1125$ forces $h=7$ and $e_j=1$ at every output, proving the seven disjoint quartets of Proposition~1 of the Letter. Direct integer minimization gives $\Phi(27)=15925$ and $\Phi(28)=15582$, and a second enumeration, which generates the lines by binary addition and sums the propagated Pauli amplitudes, agrees on all 30 cases and all 26 widths from 7 to 32. The width-specific bound need not be attained at each smaller width.

\section{More than 15 \texorpdfstring{$T$}{T} gates}
With at most 29 $T$ gates the support has fewer than 32 points. The Kasami--Tokura codewords of these weights are a four-flat, the symmetric difference of two four-flats meeting in a plane, a line, or a point, and a rank-six quadric~\cite{kasami1970weight}; codewords of weight below 2.5 times the minimum distance are enumerated in Ref.~\cite{kasami1976weight}. For each support we place the origin inside or outside its affine span and choose $\lambda$ on the support. We then remove $\lambda$, and the origin when present, discard placements with complementary labels, and enumerate the distinct triples that add up to $\lambda$. Of the 14\,848 placements, 576 survive, in six incidence classes whose counts of nonzero odd-multiplicity labels and unordered harmful triples are $(15,35)$, $(23,31)$, $(27,29)$, $(27,45)$, $(28,28)$, and $(29,28)$. For the $q=0$ minima we also count Fano sign lines missing from the gate triples and pairs of off-plane gate labels completing a nonpoint output, as described below. The full lower bounds in units of $p^3/3375$ are $37323/4$ at 23--26 gates, $17743/2$ at 27, and $17449/2$ at 28--29. A coarser bound, used to screen the candidates, gives only $17421/2$ at 28--29. Matching circuits attain the full bounds. For $q=p$, an explicit schedule attains the bound $3375B\geq343m+3577$ at each new minimum $m=31$, 29, and 28.

For $30\leq N\leq47$ the list of larger supports comes from classifications of small codewords~\cite{nezami2022classification,wills2026classification,wills2026generalised}. We use the classification of Refs.~\cite{wills2026classification,wills2026generalised}, which adds two classes of weight 36 to the table of Ref.~\cite{nezami2022classification}. The affine-orbit mass identities of Sec.~\ref{sec:mass} verify all 32\,377 full-span representatives through weight 48 and establish completeness. For a support and a choice of the logical point, the lower bound $343m+69/2-49D_7$, in units of $p^3/3375$, rules out most candidates. Here the degree of a point is the number of harmful unordered triples of distinct nonzero odd-multiplicity labels that contain it, and $D_7$ is the sum of the seven largest degrees. The term $343m$ assumes weight seven at every point, and $69/2$ is the output floor of the End Matter. Only a terminal weight-six point on an output lowers the cost of a triple below 343, by at most 49 units, and at most seven points are outputs; this gives $-49D_7$. The floor could be counted twice only on a coincident Fano line. If such a line contains a point output of weight seven, that output has degree at least one but saves nothing, so the saving is at most $49(D_7-1)$, and the unused 49 units cover $69/2$. Otherwise the line consists of three outputs with such terminal points, and the $X$ and $Y$ faults after their $T$ gates alone contribute more than that line's share of the floor. All other Fano lines keep their sign and $X$-type terms, so the floor $69/2$ is available, and each coincident line is counted once.

The remaining candidates use the full sum over output configurations. In coordinates translated by the logical point, let $H$ be the output three-space. A pair of gate displacements outside $H$ whose sum is a nonpoint output $j$ contributes at least $49z_j$. Both partners of such a pair are inside $H$ or both are outside. The inside terms are already in the Fano cost. To enumerate $H$, we span the gate displacements that lie in it by up to three independent directions and complete any missing directions in a fresh complement. This can remove accidental relations and relax a lower bound. If $t$ is the logical point in catalogue coordinates and $o$ is the chosen origin, the logical direction is $t+o$. We exclude this direction from $H$ and exclude output signs complementary to a present gate. In these translated coordinates a nonzero output direction in $\{o+s:s\in S\}$ violates one of these conditions ($S$ is the support). Internal origins and the representative outside the affine span are tested separately. After the $\epsilon_0$ normalization of Sec.~II, if at most one gate remains beyond the nonzero odd-multiplicity labels, their signed multiplicities must be $\epsilon_j=\pm1$. Put $\epsilon_j=1-2e_j$. For each singleton or pair of basis directions let $n_J$ count labels having all those bits and let $\lambda_J$ be the product of the corresponding logical bits. Expansion of Eq.~(\ref{eq:identity}) gives $\sum_{j:\,j\supseteq J}e_j=(n_J-\lambda_J)/2\bmod2$. Triple parities already hold. Solving these binary equations tests the residual phase on all inputs up to a linear Pauli sign, since the remaining singleton coefficients are multiples of four. For $q=0$ the test excludes the lowest geometric candidates at $N=40,41,44$. With two surplus gates the signs require a different test, and we make no such exclusion. The checks cover 121 cases with an unrestricted origin and 1287 cases with a specified origin on the support.

Section~\ref{sec:mass} gives both sharp curves from budget 23, including the classification-based steps from budget 30, and describes the timed sign exclusions and the circuits that attain the output floor.

For $q=0$ and $N\geq48$ we use a 48-coordinate phase block $Q$ obtained by deleting one coordinate of a 49-coordinate parent, on which no logical $Z$ is supported on three or fewer of the 48 coordinates that carry $T$ gates. The joint CSS code of $Q$ and the Steane block $\mathcal S$ includes the check $Z_L(Q)Z_L(\mathcal S)$ and has the logical operator $X_L(Q)X_L(\mathcal S)$. We prepare its logical plus state with verified rounds of checks, apply the 48 $T$ gates, and measure $Q$ in the $X$ basis. The stabilizer parities serve as detectors, and the logical outcome gives a $Z_L$ frame on $\mathcal S$. With a suitable order of the last two CNOTs on each output, five outputs have $(z,x,y)$ weights $(1,2,1)$ and two have $(2,1,1)$. The circuit has 3129 operations. Its coefficient, computed with a separate Pauli-propagation program, attains the bound for every $N\geq48$, without relying on the classification.

\section{Circuits, exact coefficients, and sampling}
\begin{figure}[t]
 \includegraphics[width=\textwidth]{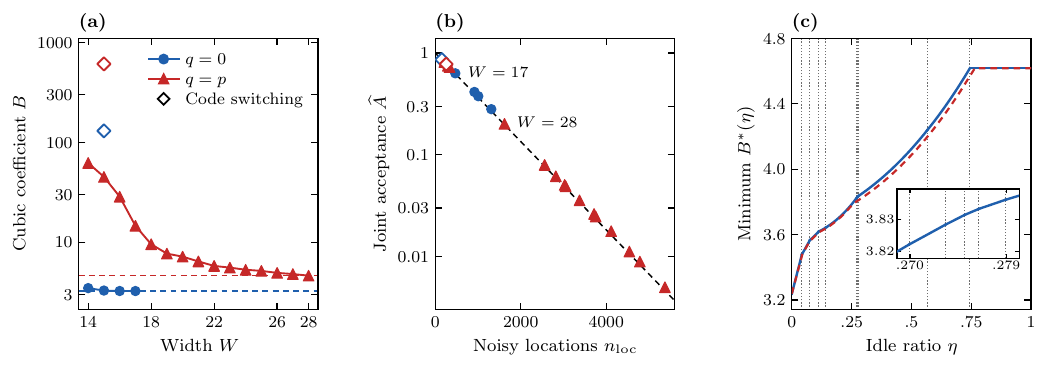}
 \caption{Width and idle noise at the 15-gate threshold. (a,b) Lowest-coefficient witnesses found at each sampled width $W$ in each noise model (19 circuits). (a) Cubic coefficients and their optima (dashed). (b) Sampled joint acceptance $\widehat A$ at $p=10^{-3}$ versus the number $n_{\rm loc}$ of noisy locations, including live idles for $q=p$. The dashed curve $e^{-pn_{\rm loc}}$ approximates the probability of no faults. The 95\% binomial intervals from 500\,000 runs per circuit fit inside the symbols. Open diamonds show the 15-qubit code-switching schedule described below, with recovery disabled. (c) Solid blue, $B^*(\eta)$ in $\mathfrak C$ for $15\leq N\leq22$. Dashed red, the conditional 15-gate bound of Theorem~4 for native one- and two-qubit Cliffords with independent depolarizing noise and common delivery after all checks (Sec.~\ref{sec:universal-fifteen}). Vertical marks and the inset show the eleven crossings of the solid curve. The inset resolves the five near $\eta=0.275$. In $\mathfrak C$ the least width steps from 25 to 26, 27 and 28 just above marks 1, 6 and 8.}
 \label{fig:tradeoff}
\end{figure}

All 19 circuits in Fig.~\ref{fig:tradeoff} use 15 $T$ gates, and their first- and second-order losses vanish exactly. A separate file of circuit diagrams shows every gate of the 17- and 16-qubit circuits for $q=0$ and of the 28-, 27-, and 15-qubit circuits for $q=p$. Each output is named by its point in Fig.~1 of the Letter, that is, by the set of Steane $X$ checks that contain it, and the diagrams use the same names.

\begin{figure}[h]
 \includegraphics[width=\textwidth]{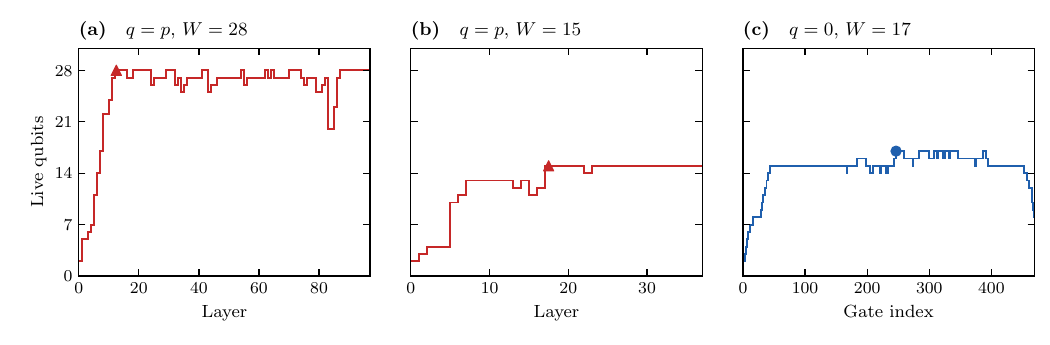}
 \caption{Live qubits during (a) the 28-qubit and (b) the 15-qubit circuits for $q=p$, against the layer, and (c) the 17-qubit circuit for $q=0$, against the position in its serial gate order. Markers show where the peak width is first reached.}
 \label{fig:profile}
\end{figure}

In the 17-qubit circuit, each of seven early $T$ gates acts on an output between two identical CNOTs from a helper qubit, which temporarily add a parity to that output. One further $T$ gate follows, and seven late $T$ gates complete the 15. The 469 operations are 317 CNOTs, 15 $T$ gates, 72 preparations, and 65 measurements; Fig.~\ref{fig:profile}(c) shows the number of live qubits. The 16-qubit circuit has the same contribution from sign faults alone, but 80 additional triples that contain $X$-type faults each add $1/27000$ to $B$. For example, $X$ errors left on outputs 13 and 12 by late CNOTs that they control, together with an $XX$ fault after a later CNOT controlled by output 23, have loss $1/8$. In total $B$ exceeds the optimum by $2/675$, and $K=13249/15$.

In the 28-qubit circuit each output $j$ has three helpers $r$, $u$, and $v$, which the diagrams draw directly below $j$. In the third-to-last layer, $\mathrm{CNOT}_{j\to u}$ and $\mathrm{CNOT}_{r\to v}$ act; in the next layer, $\mathrm{CNOT}_{r\to j}$ and $\mathrm{CNOT}_{u\to v}$; and in the last layer $j$ receives its $T$ gate, $r$ and $u$ are measured in the $X$ basis, and $v$ is measured in the $Z$ basis [Fig.~1(c) of the Letter]. In the 27-qubit circuit, five outputs use this complete gate pattern. Output 3 also has four wires, with $v\to u$ in layer $L-1$, followed by an $X$ readout of $v$ and a $Z$ readout of $u$ in layer $L$. The seventh, output 2, keeps only the helpers $r$ and $v$: it idles while $\mathrm{CNOT}_{r\to v}$ acts, then receives $\mathrm{CNOT}_{r\to j}$ while $v$ is measured in the $Z$ basis, and finally receives $T^\dagger$ while $r$ is measured in the $X$ basis. This circuit has 160 layers and 1514 idle locations, and $K=8383/3$. The 15-qubit circuit for $q=p$ has 243 operations in 37 layers, 53 idle locations, and $K=856/3$.

\emph{Evaluation.}---We propagate every elementary Pauli fault through the CNOTs and record its detector and output syndrome, its action on the frame, and the set of $T$ gates that its $X$ component crosses. At a crossed $T$ gate the fault is expanded by Pauli conjugation; related exact simulation methods for logical magic-state preparation are given in Refs.~\cite{surti2026efficient,takada2026exact,wan2026exact}. For the circuits with 15 $T$ gates, an integer Fourier sum gives the accepted code-space probability and the loss for each syndrome and set of crossed gates. Contributions that end with the same measurement record and logical action are added as amplitudes before probabilities are taken, with the signs, frame, and normalization of the actual circuit. To find the sets of one, two, and three faults whose syndromes cancel, we group the faults by syndrome and test cancellation exactly. Sums run over distinct locations and include the multiplicity of each Pauli. For an elementary fault $e$ of weight $w_e$, let $a(e)$ be its probability of joint acceptance. Then
\begin{equation}
 K=\frac{1}{15}\sum_e w_e[1-a(e)],\qquad
 B=\frac{1}{15^3}\sum_{\substack{\{e,f,g\}\\\text{three distinct locations}}}
 w_e w_f w_g\,\tr[(\pc-P_T)\sigma_{efg}] ,
\end{equation}
where $\sigma_{efg}$ is the unnormalized output of the accepted runs when the faults $e$, $f$, and $g$ occur. For the circuits tabulated here the exact Fourier calculation yields rational losses and acceptance probabilities in the sums for $B$ and $K$. The expression for $B$ holds because the first- and second-order losses vanish, which we verified.

\emph{Acceptance at finite noise.}---For each circuit we sampled 500\,000 independent fault patterns at $p=10^{-3}$, with $q=0$ or $q=p$ as appropriate and faults of all orders. A syndrome outside the span of the syndromes of $Z$ faults on the $T$ gates always leads to rejection. For every other syndrome, the coherent calculation gives the probability of acceptance, from which the accepted runs are drawn. For example, 316\,468 runs pass for the 17-qubit circuit, with 95\% Clopper--Pearson interval $[0.63160,0.63427]$, and 100\,879 pass for the 28-qubit circuit, with interval $[0.20065,0.20287]$; the seeds and intervals for all circuits are given with the data. These direct trials estimate acceptance. Section~\ref{sec:finite} gives a separate finite-noise infidelity estimate for both attaining circuits using rare-event sampling (cf.\ Ref.~\cite{bravyi2013simulation}).

\emph{Width and acceptance in the sampled set.}---At $p=10^{-3}$ the 16-qubit $q=0$ witness uses 916 operations, has $B$ within $0.1\%$ of the optimum, and accepts with sampled probability $0.4155(7)$. At widths 14--17 the best coefficients found lie within $7\%$ of the optimum. Within this group the 17-qubit witness has the largest sampled acceptance and the fewest CNOTs per accepted output. At $q=p$, width 27 gives $B=16171/3375\simeq4.79$, an increase of $3.8\%$, and acceptance $0.0616(3)$. The shorter width-15 witness gives $B\simeq45$ and $0.7505(6)$. Parentheses give one standard error. Across the 19 witnesses and the code-switching comparison below, $0.94n_{\rm loc}<K<n_{\rm loc}$ and the sample estimate $-\ln\widehat A$ lies between $0.94pn_{\rm loc}$ and $0.99pn_{\rm loc}$. The two open diamonds use about 110 and 120 CNOTs per accepted state in the two noise models. Their cubic coefficients are about 40 and 132 times the corresponding sharp bounds for 15--22 gates. Table~\ref{tab:summary} lists the acceptances estimated directly from the sampled runs. Section~\ref{sec:finite} separately reconstructs finite-noise values from weighted fault orders.

\emph{Comparison with code switching.}---We compare with a 15-qubit code-switching schedule. For comparison, the code-switching protocol of Ref.~\cite{gao2026extremely} uses 19~qubits and 82~CNOTs. With recovery disabled, the 15-qubit schedule accepts only when the $X$ readouts of the eight Reed--Muller qubits outside the Steane block have even parity. Its gate set, detectors and frame meet the Letter's corresponding restrictions. One qubit measured in the $X$ basis is measured again and then used as a CNOT control without a reset, which places the circuit outside our class. We evaluate it with the gate and idle noise of the Letter on its 26-layer schedule, which has 153 operations, including 96 CNOTs, and 103 idle locations. For a retained readout, the noise model used here projects onto the true outcome and flips the reported bit with probability $p$. The first- and second-order losses vanish, and the exact coefficients are $B=7022461/54000$ and $K=440/3$ for $q=0$, and $B=1825147/3000$ and $K=748/3$ for $q=p$; two independently written programs give the same fractions. The $Z$ faults after the 15 $T$ gates alone contribute $35/27$. If the flip is instead applied to the state before an ideal measurement, $B=950627/6750$ and $3863339/6000$ for $q=0$ and $q=p$, respectively. At $p=10^{-3}$, 431\,994 and 389\,309 of 500\,000 runs pass for $q=0$ and $q=p$, respectively.

\emph{Summary and live qubits.}---Table~\ref{tab:summary} collects the minimum $T$ counts and the optima with 15 $T$ gates. Figure~\ref{fig:profile} shows the number of live qubits during three of the circuits, counted as in the Letter: a qubit is live from its preparation through its scheduled release layer, inclusive. A retained readout does not end its lifetime. The seven outputs remain live through the final layer. The 28-qubit circuit reaches its peak early and holds it for 32 of its 97 layers. The 17-qubit circuit for $q=0$ is shown in its serial gate order.

\begin{table}[h]
\caption{Minimum $T$ counts for two classes and fifteen-gate optima in $\mathfrak C$. The first four columns give the fewest $T$ gates for quadratic ($p^2$) and cubic ($p^3$) suppression; they are the same for $q=0$ and $q=p$. $W$ is the narrowest width found at the optimal $B$, with the minimality status in the footnotes, and $\widehat A$ is its direct estimate of joint acceptance from 500\,000 trials at $p=10^{-3}$ (one standard error in parentheses).}
\label{tab:summary}
\begin{ruledtabular}
\begin{tabular}{lccccccc}
 & \multicolumn{2}{c}{This class} & \multicolumn{2}{c}{With postselection\footnotemark[1]} & \multicolumn{3}{c}{15 $T$ gates in $\mathfrak C$}\\
Idle noise & $p^2$ & $p^3$ & $p^2$ & $p^3$ & Optimal $B$ & $W$ & $\widehat A$\\
\hline
$q=0$ & 14 & 15 & 9 & 15 & $21859/6750\approx3.2384$ & $17$\footnotemark[2] & $0.6329(7)$\\
$q=p$ & 14 & 15 & 9 & 15 & $5194/1125\approx4.6169$ & $28$\footnotemark[3] & $0.2018(6)$\\
\end{tabular}
\end{ruledtabular}
\footnotetext[1]{The ideal decoder permits a probabilistic check in the nine-input protocol~\cite{gaggioli2026limits,gaggioli2026limitsa}. Theorem~3 of the Letter closes the previously known cubic interval $10$--$15$ at 15. Section~\ref{sec:gate-input} gives the per-history reduction and the noisy quadratic witness. With fixed order, arbitrary Cliffords and unit clean acceptance the quadratic threshold at $q=0$ is ten.}
\footnotetext[2]{The least attaining width is between 11 and 17 (Secs.~\ref{sec:width-eta} and \ref{sec:zero-cut}).}
\footnotetext[3]{Minimum width at the optimal $B$ by Proposition~1 of the Letter.}
\end{table}

\FloatBarrier
\section{Finite-noise performance and schedule comparisons}\label{sec:finite}
For the 17-qubit noiseless-idle schedule and 28-qubit noisy-idle schedule let $n$ be 469 and 1619, respectively. For $F=A$ or the joint loss $F=J=A\ic$, define $u_{k,F}$ by summing over $k$ distinct faulty locations, weighting each Pauli alternative by its conditional probability at its location. Independence gives
\begin{equation}
 F(p)=\sum_{k=0}^{n}u_{k,F}\,p^k(1-p)^{n-k},
 \qquad [p^r]F=\sum_{k=0}^{r}(-1)^{r-k}{n-k\choose r-k}u_{k,F}.
\end{equation}
The coherent Fourier calculation of Sec.~VI gives $A$ and $J$ for each matched syndrome, adding indistinguishable amplitudes before squaring. Through five faults, we mark the middle faulty site and combine the histograms on its left and right, and within each pair histogram we subtract pairs drawn from a single site. Each allowed set then has one marked site and contributes once. Series division of $J$ by $A$ produces the conditional coefficients. A fourth-order count using Newton's identities agrees on both circuits, and a two-qubit density-matrix calculation agrees through fifth order.
\begin{center}
\begin{tabular}{lrr}
 & 17 qubits, $q=0$ & 28 qubits, $q=p$\\ \hline
$[p^3]\ic$ & $21859/6750$ & $5194/1125$\\
$[p^4]\ic$ & $69913237/202500$ & $13209502201/405000$\\
$[p^5]\ic$ & $22797138571/2430000$ & $14807018436481/3037500$
\end{tabular}
\end{center}

The 17- and 28-qubit circuits use 317 CNOTs in 469 native operations and 836 in 1002, respectively. The latter has 617 live idles over 97 layers. Their acceptance slopes $K$ in $A=1-Kp+O(p^2)$ are $6884/15$ and $24101/15$. At $p=10^{-3}$, dividing the native CNOT counts by joint acceptance gives about 502 and 4160 CNOTs per accepted output. The equal-idle circuits at widths 14, 15 and 16 in Fig.~\ref{fig:tradeoff} require about 133, 223 and 230, respectively, using the directly sampled acceptances. Each has a larger cubic coefficient. The 15-qubit code-switching schedule of Sec.~VI uses 96 CNOTs in 26 layers with recovery disabled.

For higher orders, we sample independent left and right portions of the scheduled circuit at proposal probability $s=0.015$ and retain partial syndromes that can be completed. We match the two halves on their remaining syndrome, reweight each $k$-fault contribution by $(p/s)^k[(1-p)/(1-s)]^{n-k}$, and replace orders through six for 17 qubits and through five for 28 qubits by their exact sums. The omitted mass above 64 faults is bounded by $\Pr\{\mathrm{Bin}(n,p)>64\}$ for either joint observable, and dividing by a lower bound on the retained acceptance bounds its effect on $\ic$. The sampling errors use 1024 and 2048 independent batches, respectively, with the covariance of acceptance and loss. The intervals are approximate pointwise 95\% intervals.

At $p=10^{-3}$ the resulting $(A,\ic)$ are $(0.631960,3.5932\times10^{-9})$ and $(0.201056,4.2539\times10^{-8})$. The pointwise sampling half-widths of $\ic$ are respectively $2.8\times10^{-16}$ and $1.23\times10^{-11}$. The estimated crossings of $\ic/(Bp^3)=1.10$ are $9.1481\times10^{-4}$ and $1.4125\times10^{-5}$. The second crossing lies below the smallest grid point, $10^{-4}$, and was evaluated from the same fault-order sums. The 28-qubit quartic term has coefficient $32616.05$ and is already appreciable at the smaller crossing. We provide the integer sums, Taylor coefficients, sampled orders, their covariances, all 88 grid values per circuit and the checks, from which the estimates and pointwise intervals can be recomputed.

\st{A numerical search at $q=p=10^{-3}$}
At $q=p=10^{-3}$ the numerical search over circuit schedules quoted in the Letter, which we call the first search, ranked 4\,074 schedules by their estimated conditional infidelity. Requiring 15 phase gates and $W\leq28$ leaves 3\,789. The best of these has 27 qubits and uses 437 operations and 11 live idles. Its exact cubic coefficient and rejection slope are $B=32587/2250$ and $K=2106/5$. Figure~\ref{fig:tradeoff} uses a different width-27 schedule selected for its cubic coefficient, $16171/3375$. It has 1307 operations and 1514 live idles. The directly sampled acceptances in Fig.~\ref{fig:tradeoff}(b) and Table~\ref{tab:summary} are denoted by $\widehat A$.

\begin{center}
\begin{tabular}{lrrrr}
Schedule & $T$ gates & $W$ & $10^8\ic$ & $A$ (\%) \\ \hline
15-gate cubic optimum & 15 & 28 & $4.2559(42)$ & 20.106 \\
Width-capped & 15 & 27 & $1.50127106(65)$ & 65.625 \\
Best in search & 23 & 310 & $0.4462072(83)$ & 3.820
\end{tabular}
\end{center}
The last two rows re-estimate the best schedules of the search with and without the width cap, respectively. Parentheses give approximate pointwise 95\% half-widths in the last digits of $\ic$. The 27-qubit circuit has 2.83 times lower estimated infidelity than the cubic optimum and accepts 3.26 times as often.

The independent estimate $4.2559(42)\times10^{-8}$ for the 28-qubit reference overlaps $4.2539(12)\times10^{-8}$ above. We provide the 48, 96 and 96 paired batches, with the covariance of loss and acceptance, and the rankings of the search.

\st{Accuracy and cost in a larger search}
Fix unit bias, fifteen phases and $p=10^{-3}$. In a larger search, the accuracy columns give the schedule with the smallest point estimate under each width cap. The space-time cost $WD/A$, the number of qubit-layers per accepted output with depth $D$, refers to a separate schedule that matches the loss of the 17- or 28-qubit reference circuit attaining the cubic optimum.
\begin{center}
\begin{tabular}{ccrrrr}
$q/p$ & Width cap & Accuracy $W\times D$ & $10^9\ic$ & $A$ (\%) & Space-time cost\\ \hline
0 & 20 & $19\times908$ & $3.30598$ & 4.416 & 4634.04\\
0 & 28 & $28\times209$ & $3.287208(2)$ & 39.445 & 4096.16\\
1 & 28 & $28\times37$ & $14.53598(3)$ & 60.845 & 491.23
\end{tabular}
\end{center}
The first loss is rounded from an integer enclosure. Parentheses give approximate pointwise 95\% sampling half-widths. The $q=0$ rankings use point estimates. At $q=p$, the 37-layer estimate improves on the best 27-qubit schedule of the first search by $3.18\%$. Its all-orders integer upper bound, $1.460876342\times10^{-8}$, is below the lower bound of every schedule of the first search, all at least $1.5011662305\times10^{-8}$. This proves at least $2.68\%$ lower loss than each of those 3\,789 schedules. The upper bound accounts for the remaining positive fault mass after the enumeration of low orders. At each rate we rechecked the twenty lower bounds closest to this schedule directly from the gate lists.

At $q=p=10^{-4}$ the 98-layer estimate is $7.56773\times10^{-12}$. Its upper bound, $7.575195589\times10^{-12}$, is below all 3\,789 lower bounds of the first search. The intervals of the two best schedules of the larger search overlap there. Disjoint endpoint enclosures and continuity imply a crossover between the 37- and 98-layer circuits. At $q=p=10^{-3}$ a separate $19\times21$ schedule accepts $81.224\%$ of runs at cost $491.23$. Its upper loss is below the reference lower bound. Among all 4\,475 eligible schedules, bounds on acceptance and loss show that every other schedule costs more or exceeds the reference loss.

To see how finite-noise rankings can differ from the cubic ranking, expand each fault direction's odds $u_s=\alpha_sp+\beta_sp^2+\cdots$. A triple $J$ with joint loss $\ell_J$ contributes $\ell_J\prod_{s\in J}\alpha_s$ at third order, multiplied by $\sum_{s\in J}\beta_s/\alpha_s$ at fourth order. Four-direction products add nonnegative loss, and conditioning subtracts $Z_1B$, where $Z_1$ is the acceptance-weighted singleton rate. Since $\beta_s/\alpha_s\ge8/15$, rejecting every nonzero singleton direction gives $Z_1=0$ and $[p^4]\ic\ge8B/5$. On the 97-layer reference, four-fault sets containing a Pauli in a live idle run of at least three layers contribute $84.575\%$ of the quartic coefficient.

\FloatBarrier
\section{Optimal cubic coefficient at fixed idle strength}\label{sec:idle-ratio}

Fix the idle ratio $\eta=q/p$ as $p\to0$. Let $B^*(\eta)$ denote the least cubic coefficient at a phase-gate budget $15\leq N\leq22$. In units of $p/15$, a particular CNOT Pauli has weight one, a phase-gate Pauli five, a preparation or report flip 15, and each of $X,Y,Z$ at a live idle has weight $w=5\eta$. At positive $\eta$ the same alternatives have positive probability at every ratio. A schedule with vanishing one- and two-location losses then has a cubic coefficient $B(\eta)$ given by the nonnegative three-location losses. The ideal joint acceptance is one, and each triple containing $h$ idle faults contributes a nonnegative multiple of $\eta^h$.

\subsection{Local alternatives at the outputs}

The native faults alone imply the support restriction of Sec.~II and the Letter's End Matter. There are exactly fifteen distinct nonzero labels of odd multiplicity, $\lambda+u$, with $u$ running over the nonzero vectors of a four-space. Their 35 projective lines are unordered triples of these labels with sum $\lambda$. The seven output labels correspond to the nonzero vectors of a three-space with the same offset. The shared outputs form a set $P$ of size $k=0,1,3$ or $7$, by intersecting the displacement spaces. A point means one of the fifteen compulsory labels. We use one representative phase gate per required label and allow repeated labels and additional gates at the larger budgets.

A sign with restriction $\lambda$ passes the checks and applies logical $Z$ on every record by Sec.~I. At a gate point trace back through waits to the preceding real operation. Here and below a Pauli fault is called bare when it acts only on the indicated wires, with no factor on any other wire. A CNOT supplies a bare $Z$, a phase gate or plus preparation supplies more, and a computational preparation or retained computational readout would fix the form. The gate itself supplies five units. At the following real CNOT the sign is available as $Z$ on a control or $ZZ$ for a target, and a following phase gate also supplies it. A terminating computational readout, or discard without further interaction, makes the restricted form zero. For a subsequent $X$ readout let $P_s=(I+(-1)^s X)/2$ project onto its first true outcome. Then
\begin{equation}
 P_sY=i(-1)^sP_sZ .
\end{equation}
The two post-$T$ alternatives $Y,Z$ thus implement the same sign on each true branch with combined weight ten. Intervening faulty idle Paulis can only change the scalar sign in this identity. All later readouts and independent report flips preserve it. In particular, a sign before two successive $X$ readouts can change both true outcomes, while a single report flip changes only one. This proves a floor of seven on each off-output or nonterminal gate point and six for a terminal output phase gate.

We use the five weights $(z,x,y,c_x,c_y)$ of Sec.~\ref{sec:local}: $z$ is the selected sign weight in the label class, $x$ and $y$ are the weights of the alternatives that leave only the indicated Pauli on the delivered output, and $c_x$ and $c_y$ are those of the alternatives that place it immediately before a terminal $T^{\pm1}$. The bit-changing alternatives preserve the raw records. With $e=\min(w,4)$, Table~\ref{tab:idle-roles} gives simultaneous lower counts, derived below, for each role, that is, for each class of final operations on an output. A matched crossing pair can be placed after the phase gate for the line cost, as shown below. It suffices to minimize on $0<w\leq4$ before continuing the optimum by monotonicity.
\begin{table}[htb]
\caption{Local alternatives on a point or a nonpoint output. A zero in both crossing columns means that only final bit errors are retained. The role symbols also identify the minimizers in Table~\ref{tab:idle-pieces}.}
\label{tab:idle-roles}
\begin{ruledtabular}
\begin{tabular}{llccccc}
Output & Role & $z$ & $x$ & $y$ & $c_x$ & $c_y$\\ \hline
Point & $\mathsf A$ &7&5&5&4&2\\
 & $T_m$ &8&5&5&3&3\\
 & $T_z$ &9&5&5&2&2\\
 & $\mathsf B$ &$6+w$&$5+w$&$5+w$&2&1\\
 & $B_z$ &$7+w$&$5+w$&$5+w$&1&1\\
 & $\mathsf D$ &$7+2w$&$1+2w$&$1+2w$&0&0\\
 & $N_z$ &$9+e$&$2+e$&$2+e$&0&0\\
 & $N_x$ &$8+e$&$4+e$&$2+e$&0&0\\
 & $N_m$ &$8+e$&$3+e$&$3+e$&0&0\\
 & $\mathsf C$ &10&9&9&0&0\\ \hline
Nonpoint & $n_{x0}$ &$1+2w$&$2+2w$&$1+2w$&0&0\\
 & $n_{z0}$ &$2+2w$&$1+2w$&$1+2w$&0&0\\
 & $n_{z1}$ &$4+e$&$2+e$&$2+e$&0&0\\
 & $n_{x1}$ &$2+e$&$4+e$&$2+e$&0&0\\
 & $n_{m1}$ &$3+e$&$3+e$&$3+e$&0&0
\end{tabular}
\end{ruledtabular}
\end{table}

\emph{Exclusions in the last two layers.}
Write $L$ for the common delivery layer. At positive idle strength each output admits a final $Z$ and $X$. A CNOT on two outputs in $L$ can produce $ZZ$, completed to a logical sign by a fault on the third Fano coordinate. The same exclusion holds at $L-1$ since $Z$ survives a final wait, phase gate or CNOT to a traced partner. If a helper of $i$ at $L-1$ meets a different output $j$ at $L$, we insert $XX$ on $i$ and the helper when it controls $j$, or $ZZ$ when it is the target. The resulting pair on $i,j$ has positive loss with one matching delivery fault on the third output, even when $X_i$ crosses a phase gate (Sec.~\ref{sec:local}). These would be two-location failures.

At a final CNOT all four factors on its traced partner erase, giving four alternatives per final output Pauli. A Pauli on the incoming output also survives up to a traced Pauli. The CNOT and trace can be written as measuring the helper in its controlling basis ($Z$ for a control, $X$ for a target) and applying a conditional output Pauli. This follows by expanding the gate in its two control projectors. It cannot entangle a freshly prepared or just-measured data wire with the other six. The ideal Steane state has a mixed one-qubit marginal. At fixed computational records its support also has no fixed coordinate and no two words differing at just one coordinate.

\emph{A CNOT in $L-1$.}
If its helper $r$ is read in basis $Q$ at $L$, both partner factors $I_r,Q_r$ erase up to a true-branch phase, so they give two units each for $Z_j,X_j,Y_j$. With $r\to j$ and an $X$ readout, preceding singleton $X_j,X_r$ both reach $j$ without changing the record, giving $(z,x,y)\geq(2,4,2)$ before the final operation. With $j\to r$ and a $Z$ readout the two preceding $Z$ singletons pass, giving $(4,2,2)$. In the other two orientations all three preceding data Paulis pass, giving $(3,3,3)$. We trace back across waits to obtain each real antecedent. If both are on one earlier CNOT, their bare single-wire faults are distinct.

For $r\to j$ and an $X$ readout, a fresh independent plus on either wire would vary just one coordinate. If $j$ was fixed in the computational basis, it copies $r$ up to that fixed value. Then $Z_r,Y_r$ give two additional signs besides $Z_j,Z_jX_r$. If $r$ was fixed, all four $Z_j Q_r$ give the sign. The other wire carries the output information and supplies a further passing singleton, strictly exceeding $(4,2,2)$ in at least one entry. A computational preparation also has a bit fault of weight 15. With $j\to r$ and a $Z$ readout a freshly fixed control would fix the output and a fixed target would reveal it. In the mixed orientations a fresh data eigenstate would fix or reveal the coordinate or allow a weight-one variation, as in Sec.~IV. A plus preparation supplying a required sign supplies 15 units. An unobserved partner allows all four factors. If the last layer repeats a CNOT on this pair, take the four inverse Clifford images of $P_jQ_r$ to obtain four penultimate alternatives per specified $P_j$.

\emph{Terminal phase gates.}
A final $T^{\pm1}$ after the penultimate CNOT supplies five sign units and five units each of post-gate $X,Y$, and the earlier bit errors now cross it, giving $\mathsf A,T_m,T_z$. When a wait separates the phase gate from the last real CNOT, that CNOT gives one sign and one each of crossing $X,Y$. A data target passes an additional earlier $X$, except that a freshly fixed target copies the control and gives an extra sign, and a data control passes an earlier $Z$. These native counts are $(6,5,5,2,1)$ or $(7,5,5,1,1)$. Adding one isotropic wait gives $\mathsf B,B_z$. This also covers a last real phase gate followed by waits, by taking its native predecessors and one following wait. Two consecutive real phase gates on the same wire, possibly separated by waits, supply ten per Pauli after isotropic transfer and dominate $\mathsf C$.

Additional phase gates allowed by $16\leq N\leq22$ may end on a nonpoint. In $\mathsf A,T_m,T_z$, transferring at least two matched crossing units gives at least seven in each of $z,x,y$. In $\mathsf B,B_z$ one obtains at least $6+w$ in each. Both dominate $n_{m1}$, strictly for $w<4$, and two consecutive phase gates also dominate it. This covers a terminal even-multiplicity label without assigning it to any of the fifteen compulsory points.

\emph{A final idle or CNOT.}
A final wait adds $w$ per Pauli and a final CNOT adds four. If $L-1$ contains a CNOT, adding $e$ to its three measured-partner cases gives $n_{z1},n_{x1},n_{m1}$. For a point, include a representative phase gate's sign and a real predecessor. In the $X$-passing case the two sign choices were on the penultimate data CNOT itself, and the two phase sources add, for a base of $2+6=8$. In the sign-passing and mixed cases at most one counted unit overlaps. If the phase gate supplies a previously counted singleton, its five replace one and its own predecessor adds one. A predecessor on a common CNOT can be chosen on the phase wire, distinct from a bare sign on the other wire. Otherwise at most the phase gate's predecessor overlaps a counted unit. The bases are $4+5=9$ and $3+5=8$. Fixed-record exceptions already supply four sign alternatives on the penultimate CNOT. An unobserved partner gives at least the mixed count. This yields $N_z,N_x,N_m$.

Two final waits after a real CNOT add $2w$ per Pauli. A point has the native floor $(7,1,1)$, giving $\mathsf D$. A nonpoint has one sign and one each of $X,Y$ at this CNOT. An additional earlier $X$ passes on a data target, or $Z$ on a control. For a just-fixed target $Y_j Z_r$ also implements $X_j$ up to its previous true bit. A fresh plus target would vary only this output. These counts give $n_{x0},n_{z0}$. A final CNOT after a phase gate supplies four units in addition to five per Pauli after the phase and at least one earlier sign, giving $\mathsf C$ on a point or a stronger nonpoint count. The incoming sign acts as the outgoing sign up to a traced factor. A final CNOT after a wait supplies $4+w$ per Pauli. On a point the phase gate bearing its label and a real predecessor provide six further sign units, distinct from this CNOT and wait. This dominates $N_m$ or $n_{m1}$. These cases exhaust the possible final slots and last real operations.

\subsection{Line bound, exact switches and attaining circuits}

For each output define $s=x+y+c_x+c_y$, $d=x-y$ and $b=c_x-c_y$. Eight times the selected lower weight on a Fano line $\{i,j,k\}$, including its sign triple, is
\begin{equation}
 K_{ijk}=8z_iz_jz_k+s_is_js_k+s_i d_jd_k+s_j d_id_k+s_k d_id_j-|b_i b_j b_k| .
 \label{eq:idle-line}
\end{equation}
Among native bit triples only $XXX,YYY$ survive the code projection, each with loss $1/2$. With one crossing the other two Paulis must match and the loss is $1/4$, and with two crossings either remaining Pauli gives $1/8$. With three crossings the projected amplitudes of $XXX,YYY$ each have modulus $1/\sqrt8$ and their relative sign reverses with each switch of an incoming $X$ to $Y$ (Sec.~\ref{sec:local}). One parity has loss $1/4$ and the other zero. Their smaller weighted sum bounds the loss on every ideal branch, also after a frame update. Eight times the native bit cost is $4(x_ix_jx_k+y_iy_jy_k)$, and the contributions with one or two crossings are respectively $2(c_{xi}+c_{yi})(x_jx_k+y_jy_k)$ and $(x_i+y_i)(c_{xj}+c_{yj})(c_{xk}+c_{yk})$, summed over three placements each. The three-crossing term is the product of the crossing totals minus $|b_ib_jb_k|$, and expansion gives Eq.~(\ref{eq:idle-line}). The original sums and the smaller parity choice are monotone in every event weight, and moving matched crossing $X,Y$ weights to the two native species preserves $s,d,b$.

We count each sign line in the union of projective and Fano lines once. It has loss one. The separate bit family has a bit displacement on all three indicated output coordinates. True-branch scalar identities used in reducing an event compose even when another fault changes a true bit. If two alternatives in a positive triple occupied the same site, their Pauli product there would have positive loss together with the third fault, at order at most two. This justifies the distinct-site products as in Sec.~\ref{sec:local}. Every projective line outside the shared Fano lines contains zero or one member of $P$. A projective point lies on seven lines. Removing internal lines leaves $v_k=0,7,6,4$ external lines per shared point for $k=0,1,3,7$ (the first multiplies an empty sum). The numbers of lines missing $P$ are $u_k=35,28,16,0$. Hence
\begin{equation}
 B(\eta)\ \geq\ 
 \min_{P,\,\mathrm{roles}}
 \frac{\displaystyle\sum_{\{i,j,k\}\ {\rm Fano}}K_{ijk}
       +8\left(343u_{|P|}+49v_{|P|}\sum_{i\in P}z_i\right)}
      {8\cdot15^3} .
 \label{eq:idle-min}
\end{equation}
Each output may take every role eligible in Table~\ref{tab:idle-roles}. Allowing the favorable three-crossing parity separately on each line gives a valid lower bound for all choices of physical gate directions.

\emph{Exact finite minimization.}
On $0\leq w\leq4$ every weight is affine and the crossing imbalances are constant. Label the output coordinates by the seven nonzero binary three-vectors. In a basis adapted to their intersection with the four-space, its shared nonzero vectors have integer labels $1,\ldots,|P|$. The seven and 35 lines are the unordered triples with binary sum zero in their respective spaces. Enumerating the ten point roles and five nonpoint roles at every output gives $78\,125$, $156\,250$, $625\,000$ and $10\,000\,000$ labelled assignments for the four intersection sizes. Summing the integer parity expressions gives 87\,613 distinct coefficient vectors in units of $1/27000$. Componentwise dominance leaves 242 candidates. Exact rational comparisons determine the minimizing polynomial and the role multiset on every open interval in Table~\ref{tab:idle-pieces}. At each internal boundary just the two neighboring polynomials tie.

We carry out these comparisons by computer. Candidate crossings are first located on a grid. For each candidate minimizing polynomial the difference to every competitor is tested on the closed rational interval between crossing brackets. For a cubic $f$ on $[a,b]$ its Bernstein coefficients are $f(a)$, $f(a)+(b-a)f'(a)/3$, $f(b)-(b-a)f'(b)/3$, and $f(b)$. Nonnegative coefficients bound $f$ below by zero, with strict positivity in the interior if one is positive. The endpoints are checked separately. Subdivision gives 5\,543 subintervals on which these tests succeed, including the crossing tests. Inside a crossing bracket the other candidates strictly exceed the minimizer on the left, and the signed adjacent difference changes sign with derivative of fixed strict sign. Recounting the minimizing assignments gives the role multisets in Table~\ref{tab:idle-pieces}. An independent program tests 508\,500 pairs of role multisets and labelled Fano line systems and returns the same open-row roles and adjacent ties.

\begin{table}[htb]
\caption{Exact optimum in $\mathfrak C$ for $15\leq N\leq22$. Row $j$ covers $[\eta_j,\eta_{j+1}]$, with $\eta_0=0$ and an unbounded last row. On it $13500 B^*(\eta)=\sum_{h=0}^3 a_h\eta^h$. The right endpoint is the unique root within $10^{-8}$ of the printed decimal of $\sum_h g_h\eta^h$. The right root in row $j$ is $\eta_{j+1}$. Both vectors use ascending powers. Superscripts on roles count outputs. The last column gives the least attaining width inside each positive row. At a shared endpoint the smaller neighboring width applies. At zero $11\leq W^*(0)\leq17$.}
\label{tab:idle-pieces}
\small
\setlength{\tabcolsep}{3pt}
\begin{ruledtabular}
\begin{tabular}{r l r r r r}
$j$ & Roles & $(a_0,a_1,a_2,a_3)$ & $(g_0,g_1,\ldots)$ & $\eta_{j+1}$ & $W^*(\eta)$\\ \hline
0 & ${\mathsf B}^{4}\,{\mathsf D}^{3}$ & $(43718,75620,44400,20000)$ & $(1898,-45305,-4650,5000)$ & $0.04172317$ & 25\\
1 & ${\mathsf B}^{3}\,{n_{x0}}^{4}$ & $(45616,30315,39750,25000)$ & $(1387,-17785,-9750,19000)$ & $0.07533266$ & 26\\
2 & ${\mathsf B}\,{n_{x0}}^{6}$ & $(47003,12530,30000,44000)$ & $(1159,-9590,-8400,12000)$ & $0.11167414$ & 26\\
3 & ${n_{x0}}^{6}\,{n_{z0}}$ & $(48162,2940,21600,56000)$ & $(-1,0,50)$ & $0.14142136$ & 26\\
4 & ${n_{x0}}^{7}$ & $(48174,2940,21000,56000)$ & $(-11,-105,0,2000)$ & $0.26995185$ & 26\\
5 & ${n_{x0}}^{6}\,{n_{x1}}$ & $(48240,3570,21000,44000)$ & $(-44,-315,375,5000)$ & $0.27331171$ & 26\\
6 & ${n_{x0}}^{5}\,{n_{x1}}^{2}$ & $(48328,4200,20250,34000)$ & $(-103,-630,1725,7000)$ & $0.27511466$ & 27\\
7 & ${n_{x0}}^{2}\,{n_{z0}}\,{n_{x1}}^{4}$ & $(48534,5460,16800,20000)$ & $(-187,-210,1825,5000)$ & $0.27642003$ & 27\\
8 & ${n_{x0}}\,{n_{x1}}^{5}\,{n_{z1}}$ & $(48908,5880,13150,10000)$ & $(-124,0,1175,1500)$ & $0.27896060$ & 28\\
9 & ${n_{x1}}^{6}\,{n_{z1}}$ & $(49156,5880,10800,7000)$ & $(-8,0,25)$ & $0.56568542$ & 28\\
10 & ${n_{x1}}^{7}$ & $(49252,5880,10500,7000)$ & $(-467,210,375,250)$ & $0.74419124$ & 28\\
11 & ${\mathsf A}^{7}$ & $(62328,0,0,0)$ & --- & $\infty$ & 28\\
\end{tabular}
\end{ruledtabular}
\end{table}

\emph{Attainment and continuation.}
We give one circuit for each row of Table~\ref{tab:idle-pieces}. Each specifies the native gate list, schedule, seven outputs, detector records and Pauli frame, and each has 15 phase gates and peak width 28, counting both lifetime endpoints. Our evaluation inserts every live idle, checks zero one- and two-location loss, and evaluates the cubic sums at $w=0,1,2,3$. Interpolation with $w=5\eta$ gives the four coefficients in each table row. For example, at $\eta=1/10$ row 2 gives $18/5$. A separate history-space calculation verifies the ideal phase and frame, compares the four coefficients, and counts directly at fractional ratios, including an interior point of every row.

Each positive-ratio admissible circuit has nonnegative polynomial coefficients in $\eta$, hence its value and the optimum over this common class are nondecreasing. At $\eta=4/5$ the minimum is already the constant attained by row 11 at every ratio. This extends equality to the unbounded tail. Row 10 meets it at the unique positive root of $250\eta^3+375\eta^2+210\eta-467$, whose derivative is positive for $\eta\geq0$. On rows 0--10 the linear coefficient is positive and the higher coefficients are nonnegative. The adjacent polynomials agree at each boundary. At zero, Sec.~\ref{sec:local} applies even to circuits admissible only for noiseless idles. The first row has the same constant term $21859/6750$, proving right continuity at zero. A native 17-qubit schedule attains that endpoint.

\subsection{Least width at the optimal coefficient}\label{sec:width-eta}

Let $W^*(\eta)$ be the least peak number of live qubits among circuits attaining $B^*(\eta)$ at the stated budget. Table~\ref{tab:idle-pieces} gives its value inside each positive row. We prove the lower bounds by counting the qubits live in layer $L-2$, two layers before delivery. The upper bounds use the complete schedules described below.

\emph{Faults that make equality strict.} Every sign in Eq.~(\ref{eq:idle-min}) participates in a positive product. On an output Fano line, the delivered triples $ZZZ,XXX,YYY$ have losses $1,1/2,1/2$, respectively. When one or two bit faults cross terminal phases, a native third fault can select one uniform component of nonzero amplitude, with loss $1/4$ or $1/8$. All other bit strings of $X$'s and $Y$'s on that line have nonzero syndrome. A joint fault giving $X_iZ_l$ can instead be completed by delivery faults $Y_i,Z_k$, where $k$ completes the line through $i,l$. The $X_i$ component gives a logical sign even if it crosses a phase, and the other component then leaves a detected $Z_lZ_k$. Thus a further positive triple outside the selected count makes the bound strict. A positive completion at one or two locations already violates cubic suppression.

We specify the representatives used in this test. At an antecedent CNOT supplying a passing singleton, take the bare Pauli on its principal wire. At an early data CNOT take bare data bit faults, and choose the CNOT sign representatives to be of $Z$ type. A joint alternative at the same gate is a distinct physical event. In a pure-sign completion, two specified final signs fix the missing label. A final sign on a nonpoint belongs only to the output-line family, whose other representatives are individually passing signs. These observations distinguish the extra triples below even if the Pauli frame depends on a computational readout. We keep the physical true readouts fixed. A full Bell readout can contribute a scalar phase to the conditional operator. With a traced helper it suffices that the conditional data density matrix agree for each recorded outcome, so the same frame applies.

\emph{Three qubits for an early output and four for a late output.}
The local table fixes the following slots. A role $\mathsf B,\mathsf D,n_{x0}$ or $n_{z0}$ is early and a role $n_{x1}$, $n_{z1}$ or $\mathsf A$ is late, and an output is early or late according to its role. The last data CNOT $g_i$ of an early output acts on data $j_i$ and helper $r_i$ at $L-2$. For $\mathsf B$ it is followed by a wait and a phase in either order, and for the other three by two waits. Indeed $w<4$ on the increasing pieces, so a last CNOT cannot supply the final increment $w$. Any additional wait has positive weight. A late $n_{x1}$ has $r_l\to j_l$ at $L-1$, an $X$ readout of $r_l$ and a data wait at $L$. For $n_{z1}$ these are $j_l\to r_l$, a $Z$ readout and a data wait. The Pauli $P_l=X$ or $Z$, respectively, passes from either input (a \emph{principal}) to the output without a record flip. Role $\mathsf A$ has the $X$-passing pair followed by a data phase.

Each late principal needs a one-unit antecedent at $L-2$. A wait adds weight to the preceding real operation, a phase gate supplies five, and a newly fixed input violates the support condition or supplies extra alternatives as in the local proof above, so the antecedents are CNOTs. If the two principals shared one, $ZZ$ there for $n_{x1}$ or $XX$ for $n_{z1}$ would give an extra data sign or bit after the late gate. If principals of different pairs shared one, we insert each pair's passing axis at that CNOT; equal axes then need just one more fault to complete a line, and unlike axes give the mixed $X_i Z_l$ completion above. The partners of the two principals at their antecedent CNOTs are the outside partners of the pair, and the pair with these two partners forms the quartet of the late output. Matching in a layer then forces two distinct outside partners per pair and disjoint quartets for different outputs. For two $\mathsf A$ pairs a shared antecedent would send $XX$ through both final phases, with a third-site delivery $X$ giving loss $1/8$ at order two. The seven $\mathsf A$ quartets are also disjoint (Sec.~IV).

Two early data cannot share $g_i$, since $ZZ$ there passes to both and one final sign completes a line. On a row with both early and late outputs, all early data finish with waits. Sharing an early gate with a late principal's antecedent would transmit its passing axis on both data, again an order-two failure. Thus the early pairs $j_i,r_i$ are disjoint from one another and from the late quartets.

\emph{Final measurements that detect a helper fault.}
An error on $r_i$ just after $g_i$ that disappears conditionally would duplicate the bare $Y_{j_i}$ at that gate. Two final $Y$'s complete it, also when the first $Y$ crosses a phase. The same test on an outside partner of a late output uses the bare passing Pauli on its principal at $L-2$ and two like final Paulis. A reset or trace erases an axis. A retained rank-one readout erases its measured axis up to the true-outcome sign, including when further gates follow. A wait and a last local readout have the same obstruction.

For a phase $U=T^{\pm1}$ before a final readout of $M=X$ or $Z$, put $R=U^\dagger M U$. Its true-outcome projector obeys $\Pi_s U R=s\Pi_s U$, $s=\pm1$. For $M=Z$ this erases $Z$. For $M=X$, $R$ is a unit vector in the real span of $X,Y$. With the specified principal Pauli fixed, rotate the two equally weighted joint CNOT fault operators carrying helper $X,Y$ to $R,R_\perp$. This preserves their summed output density matrix for each subsequent record, hence their total loss. Both original joint alternatives are unused in the chosen completion. The $R$ alternative duplicates the bare one and has positive loss. This test applies to a phase on any label, including a repeated label or zero.

Such a wire therefore needs a CNOT at $L-1$. The data and late principal slots there are fixed. A final CNOT between two subsequently traced ancillas cannot reveal an input Pauli. We pull the final readouts back through the $L-1$ CNOT. A missing readout, or reading control and target in bases $(X,X),(Z,Z)$ or $(Z,X)$, leaves a nonidentity one-wire Pauli commuting with every measured product. To see why this suffices even for a missing readout, let $E_s$ be the pulled-back effect of a specified true record on the helper system $H$. For any helper Pauli $U$ commuting with $E_s$ and any joint state $\rho$ of data and helpers,
\begin{equation}
 \operatorname{tr}_H(E_s U\rho U^\dagger)
 =\operatorname{tr}_H(U^\dagger E_s U\rho)
 =\operatorname{tr}_H(E_s\rho).
\end{equation}
This unnormalized data state includes the true-record probability. A commuting Pauli may permute unobserved Kraus outcomes. Applying the recorded frame and averaging the independent report flips preserves the equality. The remaining bases $(X,Z)$ pull back to $XX,ZZ$, which sense every one-wire Pauli and define a Bell measurement of the two qubits. Each of these qubits is the Bell mate of the other. Equal Paulis on the inputs of a Bell measurement cancel both raw flips and act as a scalar on that Bell record.

Write $s_i$ for the Bell mate of $r_i$. Two early $r$'s cannot be mates. To see this, insert data $X$ and helper $Z$ at both $g$'s, and then complete the unflagged data pair by a third $X$. A late principal is occupied at $L-1$. If $s_i$ were an outside partner of a late output, we would insert $P_l$ on its principal and $Z$ on the outside partner at their antecedent, and $P_l$ and $Z_{r_i}$ at $g_i$. The Bell flips then cancel, and the third-site delivery $P_l$ gives an extra positive triple. The sign case uses a final nonpoint sign as above. The same cancellation excludes outside partners of two different late outputs with like passing axes as Bell mates. Every mate was prepared by $L-2$, including a preparation in that layer. For $E$ early and $n$ late outputs this proves that $C=3E+4n$ distinct qubits are live in $L-2$, where $E+n=7$.

\emph{Partners one layer earlier.}
The passing axis for an early $\mathsf B,n_{x0}$ is $P_i=X$, and for $n_{z0}$ it is $P_i=Z$. Write $Q_i$ for the other axis in $\{X,Z\}$. At equality $g_i$ targets $j_i$ for $P_i=X$ and controls from $j_i$ for $P_i=Z$. Reversing this direction transmits an extra opposite-axis fault from its input. A freshly fixed input cannot evade this test: conjugating its known eigen-Pauli through $g_i$ and multiplying it into the selected bare data $Y$ gives another physical alternative with the same branchwise action. A stabilizer confined to the data would fix its ideal marginal, and a copied computational target has the stabilizer $\pm Z_j Z_r$ with $X_j Z_r$ giving the extra $Y$. An independent plus variation on a confined data coordinate violates the Steane support. These are the fixed-input cases of the local proof. A phase gives five units and a wait adds to the last real singleton. The one-unit antecedent on $j_i$ consequently requires a CNOT with a partner $t_i$ in $L-3$, and this requirement is the demand of the early output. We impose no such demand on $\mathsf D$.

Each late principal must \emph{spread} $P_l$ onto its outside partner at $L-2$. Otherwise another fault of that axis at $L-3$ passes in addition to the bare $L-2$ fault. If $L-3$ fixes the input, multiply its propagated known eigen-Pauli into the bare passing fault at $L-2$. Identity would make that passing Pauli scalar on the ideal output, contradicting its mixed one-qubit marginal. The other possibilities duplicate the selected fault. Hence both principals control their antecedents for a late $X$ and are targets for a late $Z$.

Call a lifetime outside the $C$ wires in $L-2$ external. We exhaust the places where $t_i$ could lie.
\begin{enumerate}
\item On its own $r_i$, inserting $Q_i$ on both endpoints at $L-3$ leaves bare data $Q_i$ after $g_i$, an extra opposite-axis fault. For a $\mathsf B$ sign the counted native phase predecessor is $g_i$ itself. On other early data $j_l$, we insert $P_i$ and the Pauli confined to $j_l$ through $g_l$. Equal axes give a two-fault completion and different axes give the mixed completion above.
\item On another $r_l$ or $s_l$, we choose an axis $R$ confined there through $L-2$. A CNOT confines $Z$ on its control and $X$ on its target, a phase confines $Z$, and a wait confines either. An erased axis would already duplicate the antecedent of $P_i$. Otherwise we insert $P_i R$ at $L-3$ and $P_i$ on $j_l$ with $R$ on $r_l$ at $g_l$. The two $R$'s cancel on one wire or the two Bell inputs. A final $P_i$ on the third site completes the extra triple. When using an early $Z$ demand here the row is all nonpoint.
\item On its own $s_i$, a confined $Q_i$ would allow $Q_i$ on $j_i,s_i$ at $L-3$. After $g_i$ the equal Paulis on $r_i,s_i$ cancel and a surplus data $Q_i$ remains. Erasure of an axis instead duplicates the passing $P_i$. If $s_i$ has a phase $U$ at $L-2$ and $Q_i=X$, we rotate the two unused alternatives $X_{j_i}X_{s_i},X_{j_i}Y_{s_i}$ to include $X_{j_i}(U^\dagger X U)_{s_i}$, which makes the same Bell cancellation. For $Q_i=Z$ it commutes directly. Thus $s_i$ must spread $Q_i$ via a CNOT to $u_i$ in $L-2$. All early $j_l,r_l$ and all late quartets are occupied. If $u_i=s_l$ for $l\ne i$, we use $Y_{j_i}Q_{s_i}$ at $L-3$ with $Q=Q_i$. The first Bell pair cancels, leaving $Y_i$ and $Q_{s_l}$, and at $g_l$ we choose $Y_l Q_{r_l}$. The second Bell pair cancels, and a final $Y$ completes the line. Both joint faults carry a data bit. Thus $u_i$ is external.
\item On a late principal, we insert $P_i$ and the axis confined to that principal through $L-2$, and at its late $L-1$ CNOT the inverse propagated Pauli times $P_i$ on the late data. The two data now carry $P_i$ without a record flip; an insertion equal to the identity is omitted. On an outside partner of a late output with matching axis $P_l=P_i$, we insert $P_i$ on both early data and the outside partner at $L-3$. The outside partner confines this axis. At its $L-2$ gate we put $P_l$ on both the outside partner and the principal, which cancels the Pauli on the outside partner and passes $P_l$ to the late data. In either case a third-site $P_i$ completes the loss. The outside partner with the opposite axis is needed in row 8 below. In row 7 we charge just the two early $X$ demands.
\end{enumerate}

\emph{Sharing an external wire.}
Among the $C$ wires the cases above leave only two places for the partner $t_i$ of an early demand: its own $s_i$, and an outside partner of a late output whose passing axis is opposite to $P_i$. We call the demand charged when no late output passes the opposite axis. A charged demand therefore uses either an external $t_i$ at $L-3$, or its own $s_i$ there and an external $u_i$ at $L-2$. Call these uses direct and indirect, respectively. A direct wire remains live through $L-2$ since earlier disposal would duplicate the bare passing fault. Layer matchings preclude two direct or two indirect uses of one wire.

Suppose a wire $x=t_i=u_k$ serves both uses; such a wire is a double. We show that a double can only join two nonpoint $X$ demands. At $L-2$ the gate is $x\to s_k$ if $P_k=X$ and $s_k\to x$ if $P_k=Z$, so in either case $Q_k$ is confined on $x$. The direct $L-3$ choice $P_i Q_{k,x}$ leaves $P_i$ on data and $Q_k$ on $x$. At the indirect $L-3$ gate we choose $Q_k$ or $Y$ on $j_k$ and $Q_k$ on $s_k$; its copy to $x$ cancels the direct error, and the equal $Q_k$ errors on $r_k,s_k$ cancel in the Bell readout. For unlike passing axes we choose $Q_k=P_i$ on data $k$ and complete the line by one final $P_i$. For two targets we choose $X_i,Y_k$, and if either is $\mathsf B$, a final bit Pauli matching the uncrossed output, or either if both cross, gives a nonzero uniform component. Both joint antecedents differ from the bare bit choices. Thus $\mathsf B$ cannot double with another target, and unlike axes cannot double. Since there is at most one charged $Z$ in any row, every remaining double joins two nonpoint $X$ demands.

Each such double $x$ needs its own Bell mate. If $Z_x$ erases after $L-2$, the direct $X_i Z_x$ duplicates bare $X_i$. For erasure of $R_x=X$ or $Y$ we use the direct $X_i R_x$, which the gate $x\to s_k$ turns into $R_x X_{s_k}$; we then insert $X_k X_{r_k}$ at $g_k$ and complete by a final $X$, and the Bell flags at $k$ cancel. If a phase precedes an $X$ readout on $x$, both equatorial alternatives copy the same $X_{s_k}$, so their rotation includes the erased $U^\dagger X U$ with this same cancellation. A phase and a $Z$ readout use the $Z_x$ case. The two-layer sensing test therefore forces a Bell mate independently of every phase label. The mate cannot lie on the early wires or late principals, which are committed at $L-1$. Since all late outputs in rows 5--7 pass $X$, a mate on one of their outside partners would let $Z$ there and $X$ on its principal combine with the direct $X_i Z_x$ and a final $X$. Two doubles cannot be mates either, since their two direct $X_i Z_x$ faults would have cancelling flags on distinct outputs. The mates are distinct external lifetimes, all live by $L-2$.

Consider $h$ charged demands and $d$ doubles, and put $M=W-C$. The uses of the charged demands occupy $h-d$ external wires, the doubles and their mates occupy $2d$ wires, and a mate may serve a single demand. Hence
\begin{equation}
 M\geq h-d,\qquad M\geq 2d,\qquad M\geq\lceil 2h/3\rceil .
 \label{eq:idle-width}
\end{equation}
Row 0 has four $\mathsf B$ demands and no double. In row 1 only the four nonpoint targets can double. Table~\ref{tab:width-count} gives the simultaneous counts.

\begin{table}[htb]
\caption{Lower bounds on the number of live qubits in $L-2$. The role multiset of each row is in Table~\ref{tab:idle-pieces}. The last column is attained in every open row. Row 8 uses the separate argument below.}
\label{tab:width-count}
\begin{ruledtabular}
\begin{tabular}{lrrrrrr}
Row & Early $E$ & Late $n$ & $C=3E+4n$ & Charged $h$ & Extra qubits & $W^*(\eta)$\\ \hline
0    &7&0&21&4&4&25\\
1--4 &7&0&21&7&5&26\\
5    &6&1&22&6&4&26\\
6    &5&2&23&5&4&27\\
7    &3&4&25&2&2&27\\
8    &1&6&27&---&1&28\\
9--11&0&7&28&0&0&28
\end{tabular}
\end{ruledtabular}
\end{table}

\emph{Excluding width 27 in row 8.}
If the 27 wires of the early triple and the late quartets fill $L-2$, the one early $X$ demand must use an outside partner of the sole late $Z$ output $l$ as $t_i$. Its own $s_i$ would need an external $u_i$, and the other choices were excluded above. All twelve outside partners of the late outputs require Bell mates, and at width 27 they must pair among themselves, since any fresh mate would already be live by $L-2$. We show that neither choice of mate for $t_i$ is compatible with equality. If the mate of $t_i$ belongs to an $X$-passing output $m$, we insert $X_i Z_{t_i}$ at $L-3$, whose $Z$ stays on this outside partner, a control at $L-2$, and $Z$ on the mate and $X$ on its principal at their antecedent. The flags cancel and one final $X$ completes $X_iX_m$. Otherwise the mate is the other outside partner of $l$. We then use $X_i X_{t_i}$ at $L-3$, whose $X$ copies to one principal of $l$, and put $XX$ on the principal and outside partner of the other antecedent. The $X$'s on the two outside partners cancel in their Bell readout, and the late CNOT $j_l\to r_l$ takes the two principal $X$'s into $X_{j_l}$ alone, preserving the helper's $Z$ record. A third-site $X$ again gives surplus loss. Both possibilities contradict equality.

\emph{Attaining circuits, crossings and the zero endpoint.}
We give one native schedule per row and a second width-25 circuit for row 0. The first joins six outputs on 21 wires and leaves a separate block of four wires. The alternative joins five on 17 wires and leaves two such blocks. They use 4\,941 and 5\,035 operations, respectively. The first occupies 4\,889 layers and has 106\,693 live idle locations. Row 1 crosses Bell mates between two groups of outputs. Rows 2--5 combine two eleven-wire decoders for three outputs each with one four-wire block. Rows 6 and 7 use one such shared decoder and four four-wire blocks. Rows 8--11 use the width-28 circuits described above. These thirteen circuits specify every gate, layer, detector parity and frame. A lifetime occupies both its preparation and release layers, and a physical qubit can be reused only in a later layer. Sweeping these closed intervals and independently assigning the lifetimes to reusable physical qubits give the peak in Table~\ref{tab:idle-pieces}. The supplied colorings attain it. We verify the deterministic Clifford checks and the phase modulo eight on the full space of ideal marked histories. As for the width-28 circuits, the evaluation with all live idles inserted gives vanishing lower orders and the same four cubic coefficients as the history-space fault count.

At an internal crossing the exact role census permits just the two neighboring multisets. Either schedule attains the same coefficient at that point, and every attaining circuit obeys one of their lower bounds. The eleven crossing widths in order are $25,26,26,26,26,26,27,27,28,28,28$. For $\eta>\eta_{11}$ choose $\eta'$ strictly between $\eta_{11}$ and $\min(\eta,4/5)$. An attaining circuit's nonnegative cubic coefficients force its value at $\eta'$ between the same constant lower bound and its value at $\eta$. It therefore attains the all-$\mathsf A$ row at $\eta'$ and requires 28 qubits. Row 11 supplies them throughout the tail.

For noiseless idles the positive-weight exclusions no longer apply. At the cut just after the penultimate output finishes its last CNOT, six outputs are already finished. Width ten would leave at most four other qubits on which operations can still act. Conditioning on a nonzero ideal record gives a map from these qubits to the last output. The uncharged terminal Pauli probes force scalar compressions on its auxiliary inputs. The two possible positions of the last output relative to its penultimate CNOT give the matrix obstructions in Sec.~\ref{sec:zero-cut}. Together with the 17-qubit witness this gives $11\leq W^*(0)\leq17$. The coefficient is right-continuous at zero although its least attaining width jumps from at most 17 to 25.

\FloatBarrier
\section{Phase-gate count for adaptive stabilizer preparations}\label{sec:gate-input}

We consider an adaptive protocol given by a decision tree that is fixed as $p$ varies. A successful run delivers on a finite record, which may include retries, and we first consider discrete classical randomness. The circuit may prepare stabilizer ancillas, apply Clifford gates, measure Paulis, discard qubits, and use classical randomness and feedforward. Its only magic resources are its executed single-qubit $T^s$ gates, $s=\pm1$, including gates used in checks. The controller sees its prescribed measurement reports, and the faults specified below carry no extra flag. We apply the prescribed record-dependent Clifford correction, accept the passing records, and project the designated seven-qubit output ideally onto the Steane code. We assume positive clean joint success $A(0)$ and conditional infidelity $\ic=O(p^3)$ for this one output. In particular, ideal postselection may itself be probabilistic.

\emph{One resource per executed gate.}
Write $\omega=e^{i\pi/4}$ and $S=T^2$. To inject $T^s$ from an input $Z^e\ket{T}$, $e=0,1$, we first apply $S^\dagger$ to the input if $s=-1$, then apply a CNOT from data to input, measure the input in $Z$ with result $m=0,1$, and correct the data by $S^{sm}$~\cite{bravyi2005universal}. On a data basis state $\ket{x}$ the input bit before the CNOT was $m\mathbin{\oplus}x$. The corrected Kraus operator is diagonal, with entry
\begin{equation}
 2^{-1/2}(-1)^{e(m\mathbin{\oplus}x)}
 \omega^{s(m\mathbin{\oplus}x)+2smx}
 =2^{-1/2}(-1)^{em}\omega^{sm}(-1)^{ex}\omega^{sx}.
\end{equation}
Thus either outcome implements $Z^eT^s$ up to a scalar of modulus $1/\sqrt{2}$, also on data entangled with other qubits. We apply the correction immediately and forget the internal bit $m$, so that the original controller receives the same reports as for the native gate. We consume inputs in the order in which phase gates actually execute. For a fixed mask of input signs, induction over the original reports gives the same subnormalized state on each history as native gates with those post-gate signs and all other operations ideal. Unused input slots are traced out.

\emph{Isolating a fault on a history.}
Let $h$ be an accepted record (including any random choices), and let $E$ prescribe $r=0,1,2$ post-gate $Z$ faults at particular executed phase gates. Let $\sigma_{h,E}$ be the corrected subnormalized state when those faults are imposed and all other executed locations are ideal. It includes the Born probability of $h$. Write $P_T=\ket{T_L}\langle T_L\rvert$, $Q=\pc-P_T$, and $b_{h,E}=\tr(Q\sigma_{h,E})$. Since $Q$ is a projector, every $b_{h,E}$ is nonnegative. The independent noise model gives the indicated classical fault assignment weight
\begin{equation}
 w_{h,E}(p)=(p/3)^r(1-p)^{g_h-r}(1-\eta p)^{i_h}
              \ \geq\ c_{h,E}p^r ,
\end{equation}
for all sufficiently small $p$, where $g_h$ and $i_h$ count noisy active locations and live idles on $h$, $\eta=q/p$ is fixed and finite, and $c_{h,E}>0$. Additional ideal Clifford primitives contribute a factor one. For other noisy Clifford primitives it suffices that the same positive isolated assignment retains this lower bound. The full joint loss is a sum of nonnegative contributions, so
\begin{equation}
 0\leq w_{h,E}(p)b_{h,E}
   \leq \tr(Q\sigma(p))=A(p)\ic(p)=O(p^3).
\end{equation}
Here $A(p)\leq1$, so $b_{h,E}=0$ for each such assignment. For a continuous independent seed $s$ with law $\mu$, fix the finite discrete instruction and report word $h$ and its fault positions $E$. Conditional on $s$, set $b_{s,h,E}=0$ if the word is incompatible. Nonnegativity gives $\int w_{s,h,E}(p)b_{s,h,E}\,d\mu(s)\leq A(p)\ic(p)$. Divide by $p^r$ and apply Fatou's lemma along $p\downarrow0$. The right side tends to zero and $\liminf w_{s,h,E}(p)/p^r>0$ on each compatible word. Thus $b_{s,h,E}=0$ almost surely, simultaneously for the countably many finite words and masks. The argument includes records that first become possible under a fault. Positivity then implies $\pc\sigma_{h,E}\pc=a_{h,E}P_T$ with $a_{h,E}\geq0$. A sign fault may change the probability of a record or project entirely out of the code.

\emph{Fixing a successful record.}
Choose any $h$ with $a_{h,\varnothing}>0$. We keep its measurement instructions and classical choices, postselect the reported outcomes of $h$, and implement the final ideal projection by measuring the six Steane stabilizers and Clifford-decoding the logical qubit. This stabilizer protocol uses exactly the $t_h$ magic inputs corresponding to phase gates on $h$. Every mask of weight at most two either has zero joint success or yields the target. For independent input flips of probability $x$ the joint loss is bounded by $\Pr[\text{at least three flips}]=O(x^3)$, and success is at least $a_{h,\varnothing}(1-x)^{t_h}$. Thus $t_h\geq n_{\min}(T,3)$, where $n_{\min}$ is the minimum input count for one decoded target with positive clean success and this protection. This is the per-history gate-to-input comparison of Balada Gaggioli and Mare\v{c}ek~\cite{gaggioli2026limits}, applied to joint acceptance and projection. The same argument applies to each finite positive-success record of a retry tree of unbounded depth, since only locations on that record enter the inequality. Section~\ref{sec:inputs} obtains $n_{\min}(T,3)=15$ (Theorem~3 of the Letter) by exhaustive input exclusion and the 15-input Reed--Muller construction. For the converse construction, suppose the stabilizer processing is ideal and the 15 raw preparations fail independently, each with total Pauli error probability $O(p)$. The Reed--Muller accepting map has zero amplitude on the wrong output for each sign mask of weight at most two. Since $\ket{T},Z\ket{T}$ span one qubit, linearity gives the same protection for arbitrary errors on any two inputs. The probability of three or more failed preparations is $O(p^3)$, and clean acceptance is positive. This upper bound uses control of the total preparation noise. The isolated sign weights above suffice for the lower bound. Separately, the 15-gate witnesses in the Letter attain cubic order with the stated independent circuit noise, including faults on stabilizer operations. The count concerns each clean accepted history. A circuit can lower its mean cost per launched attempt by rejecting early.

\emph{Role of the independence assumption.}
Independence supplies positive weights for the clean, single- and double-fault assignments, and correlations preserving the same weight bounds also suffice. With unrestricted correlations three gates are enough. To see this, apply $T,T^\dagger,T$ to $\ket{+}$, ideally Steane-encode, and put probability $(p-p^3)/2$ on each of the three pairs of post-gate signs, probability $p^3$ on the triple, and the remaining probability on no fault, with all stabilizer steps ideal. Each gate then has marginal sign probability $p$. Pairs cancel and the triple produces the orthogonal target, so joint success is one and $\ic=p^3$ with three gates.

\emph{Quadratic suppression.}
Fourteen is the quadratic threshold in $\mathfrak C$ (Theorem~1 of the Letter). With general stabilizer operations and probabilistic ideal checks, the nine-input signed code~\cite{gaggioli2026limitsa} gives a nine-gate construction. To include noisy Clifford steps, the supplied circuit prepares a stabilizer resource for the nine-input projection followed by Steane encoding. It verifies the resource generators with verified cat states and Bell-projects nine raw $T\ket{+}$ states into its input ports. Its clean joint success is $1/131072$. Exact enumeration of its 6833 single active-location faults gives zero joint loss. Each live-idle Pauli can be moved back along its wire to the preceding operation, where the corresponding local error is covered. An independent check confirms the signed input projector.

At $q=0$, fixed order and unit clean joint acceptance with arbitrary one- and two-qubit Cliffords give quadratic threshold ten. For the nine-input unsigned code the 256 choices of stabilizer signs define orthogonal sectors. The unique positive protected signed code has clean projector mass $1/128$ up to the classification symmetries. Only four sign choices even have that mass. Other sectors can have larger mass. In a fixed injection skeleton all nonzero refined effects have the same unsigned group. Its causal injection subgroup has rank $h$. Every nonidentity element ends in $Z$ and has zero clean expectation, so the subgroup projector has mass $2^{-h}$. Unit clean joint acceptance requires all this mass to be carried by protected sectors. Enumerating all $9!$ input orders gives $h\le4$. Thus their combined mass is at most $4/128<1/16\le2^{-h}$, a contradiction. The shorter-input exclusion and a ten-phase circuit with zero single-fault loss complete the threshold.

\FloatBarrier
\section{Product-biased Pauli noise}\label{sec:bias}

We keep the fixed-order class $\mathfrak C$, its deterministic checks, and the ideal Steane projection of the Letter. For a finite bias $\zeta\geq1$, a phase gate is followed by $X,Y,Z$ with probabilities $p(1,1,\zeta)/(\zeta+2)$. A live idle has the same distribution with $p$ replaced by $q$. For a CNOT, put $w_I=w_X=w_Y=1$, $w_Z=\zeta$ and $D=(\zeta+3)^2-1=(\zeta+2)(\zeta+4)$. Each $P\otimes Q\ne I\otimes I$ occurs after the gate with probability $p\,w_Pw_Q/D$. Locations are independent, and preparations and reports are wrong with probability $p$. Repeated readouts preserve the true eigenstate and have independent report flips. At $\zeta=\infty$ a faulty phase gate or idle applies $Z$ and a faulty CNOT applies $Z\otimes Z$.

\emph{Threshold proof.}
With no phase gate a pure ideal branch is a stabilizer state. By Sec.~I, a circuit with one through thirteen phase gates has a single gate sign giving logical $Z$. Excluding such a single sign fault at fourteen gates leaves seven complementary pairs, each giving logical $Z$. The probability of a sign conditional on a phase-gate fault is $\zeta/(\zeta+2)$, reaching one at pure dephasing. These obstructions therefore hold for both $q=0$ and $q=p$. The full-support witnesses for orders one, two, and three retain their suppression under reweighting or removal of Pauli alternatives. This proves the respective thresholds $1,14,15$ in $\mathfrak C$, including the endpoint.

At fifteen gates, cubic suppression forces the labels to be $\lambda+v$ for every nonzero $v$ in a binary four-dimensional space (Sec.~I). The three signs indexed by $v,w,v+w$ pass the checks and give unit projected loss. There are $15\cdot14/6=35$ unordered triples, independent of other fault types. At pure dephasing each weighs $p^3$ to leading order. The single and seven pairs give endpoint lower bounds of one and seven at their respective budgets. Clean joint success is one, so normalization preserves the leading loss coefficient.

\begin{table}[htbp]
\caption{Sharp coefficient $B^*$ of $\ic=B^*p^3+O(p^4)$ among cubic circuits in $\mathfrak C$ with fifteen phase gates. Exact physical fault enumeration attains the lower bound in each column.}\label{tab:bias}
\begin{ruledtabular}
\begin{tabular}{ccc}
Bias $\zeta$ & Noiseless idles ($q=0$) & Equally noisy idles ($q=p$) \\
\hline
$1$ & $21859/6750$ & $5194/1125$ \\
$10$ & $25241765/903168$ & $143683/4704$ \\
$100$ & $54857941751585/1591619567616$ & $178170346291/5101344768$ \\
$\infty$ & $35$ & $35$ \\
\end{tabular}
\end{ruledtabular}
\end{table}

\emph{Matching the finite-bias lower bounds.}
We use weights in units of $p/D$. The phase-gate sign has weight $a=\zeta(\zeta+4)$. A gate label gains at least $\zeta$ from its predecessor. For a label absent from every output, the next CNOT contributes transmitted $ZZ$ of weight $\zeta^2$ on a target. On a control it supplies $Z$ of weight $\zeta$, and the sign continues. A later CNOT or phase supplies at least one unit, or an $X$ readout erases the distinction between the control's $Y$ and $Z$ alternatives. A sign ending at a $Z$ readout or discard has zero restriction. The off-output sign floor is thus $H=a+\zeta+\min(\zeta^2,\zeta+1)$. At $q=0$ the bound sums sign products over the union of the 35 phase lines and the seven logical weight-three output lines, counting each shared line once. It adds the projected bit-changing losses on the seven output lines by the local argument of Sec.~\ref{sec:local}. For $q=p$, write $S=a+2\zeta$, $u=\zeta+4$, $w=\zeta+3$ and $z_f=\zeta w$. The timed shared choices, in the order $(z,x,y;c_x,c_y)$ of Sec.~\ref{sec:local}, are $(S,u,u;4,2)$, $(S+1,u,u;3,3)$, $(S+2,u,u;2,2)$ and $(2a,w+2,w+2;0,0)$. The three nonshared choices have no crossings and $(z,x,y)=(z_f+4,w+2,w+2)$, $(z_f+2,w+4,w+2)$ or $(z_f+3,w+3,w+3)$. These follow by retaining the erased helper Paulis at the last CNOT and the passing single faults of Sec.~IV. A traced CNOT partner supplies the marginal $(z_f,w,w)$. Substitution in the coherent line loss of Sec.~VIII gives
$$
 D^3 B\ \geq\ 28SH^2+7\big[S^3+(\zeta+7)^3-1\big].
$$
We extend the shared directions to a three-space inside the phase four-space. Since $H\geq S$, we charge its seven points at least $S$ and the eight outside at least $H$. Seven phase lines lie in it and the other 28 each meet it once. The combined sign and bit-changing cost of each output line is at least $(\zeta+7)^3-1$, plus $S^3$ if all three points are shared. We charge $S^3$ separately on each line of the auxiliary three-space that is not an output line. Each coincident sign line is then included once.

\emph{Exact computations.}
For $q=0$, the 16 possible shared subspaces, two local roles for each of seven outputs, and two internal continuations give 4096 assignments. Isolating the roots of their polynomial differences gives five minimizing intervals. For $q=p$, checking the 84 unordered triples of timed local roles gives the displayed lower bound. Native fault enumeration matches all seven polynomials for $8D^3B$ coefficient by coefficient. Table~\ref{tab:bias} includes a direct pure-channel enumeration.

For $q=0$, the number of outputs ending in a phase gate rises from four to five, six, and seven as $\zeta$ crosses $1.141072261443$, $1.172986401290$, and $1.319531661876$, respectively (rounded). At each crossing the adjacent choices tie. For $q=0$ and $q=p$ the internal phase wire changes from CNOT target to CNOT control followed by an $X$ readout at $\varphi=(1+\sqrt5)/2$, where $\zeta^2=\zeta+1$.

\emph{Endpoint and readout checks.}
Direct enumeration attains the endpoint coefficients $1$, $7$, and $35$ for $q=0$ and $q=p$. With $q=p$, commuting the final CNOTs in the fourteen-gate witness removes the seven extra harmful pairs present before this change. For high bias, one equal-idle witness has 589 layers, peak live width 61, and 15\,191 live idles. It uses four consecutive $X$ readouts on each of eight internal wires and accepts agreeing reports. For each of the two high-bias constructions, two consecutive $X$ readouts per designated wire, accepting equal reports, retain its four-readout cubic coefficient as a function of $\zeta$. The acceptance can change. At pure dephasing the rejection slope for the equal-idle example falls from 18\,239 to 18\,223. A single readout gives the pure-dephasing coefficient 119 on each construction. The depth and width describe one construction.

\FloatBarrier
\section{Catalogue completeness and sharp high-budget coefficients}\label{sec:mass}

At unit bias and unrestricted width and depth, Table~\ref{tab:highbudget} gives both minima in $\mathfrak C$ with at most $N$ phase gates. At $N=30$ both witnesses use 28 gates. The table includes the earlier steps starting at 23 gates.

\begin{table}[htbp]
\caption{Exact high-budget minima of the cubic conditional infidelity coefficient $B$ in $\mathfrak C$, after the checks and the ideal Steane projection. The last row applies at every larger budget.}\label{tab:highbudget}
\begin{ruledtabular}
\begin{tabular}{ccc}
Phase-gate budget $N$ & Noiseless idles ($q=0$) & Equally noisy idles ($q=p$)\\
\hline
23--26 & $4147/1500$ & $2842/675$\\
27 & $17743/6750$ & $4508/1125$\\
28--30 & $17449/6750$ & $13181/3375$\\
31 & $10873/4500$ & $12838/3375$\\
32--33 & $3559/1500$ & $833/225$\\
34 & $1121/500$ & $12152/3375$\\
35--39 & $4067/2700$ & $1099/375$\\
40--41 & $4067/2700$ & $9548/3375$\\
42--43 & $15631/13500$ & $8519/3375$\\
44 & $23/20$ & $8176/3375$\\
45 & $15133/13500$ & $8176/3375$\\
46--47 & $343/540$ & $6461/3375$\\
$48$ and above & $23/2250$ & $812/675$\\
\end{tabular}
\end{ruledtabular}
\end{table}

\emph{Affine-orbit mass identities.}
Write $c$ for the cardinality of the even support $S$ from Sec.~I and $d$ for its intrinsic affine dimension. For a cubic circuit with $N\leq47$, $c\leq48$. The degree-three moments of $S$ vanish, and its affine evaluations form a self-orthogonal binary code of dimension $d+1$, so $d\leq c/2-1$. A spanning $e$-dimensional representative $P$ has $E_d(P)=2^d\prod_{i=0}^{e-1}(2^d-2^i)/a(P)$ labelled placements in dimension $d\geq e$, by counting affine injections and dividing by its affine stabilizer order $a(P)$. We checked the moments, span, stabilizer orders and orbit distinctness for all 32\,377 representatives, including decomposable supports.

In the seven-cube the catalogue counts at every weight through 48 agree with an independent weight count covering all $2^{64}$ Boolean polynomials of degree at most three. Write each as $g(x)+t h(x)$ on six bits $x$ and one bit $t$. We group the quadratics $h$ by polar rank and weight and count the restrictions of each cubic $g$ to the zeros of $h$. Indeed $\mathrm{wt}(g+t h)=\mathrm{wt}(h)+2\,\mathrm{wt}(g|_{h=0})$. The weight enumerator on that zero set follows by the MacWilliams transform of the shortened dual, counting the kernel of restriction with its multiplicity. Embedding covers lower-dimensional supports as well.

For $d\geq8$ mark a nonzero direction $v$. Let $\nu_v$ count the unordered pairs of support points of difference $v$. At least one direction satisfies $\nu_v\leq U=\lfloor\binom c2/(2^d-1)\rfloor$, because the sum of the pair counts is $\binom c2$. For $0\leq u\leq U$ the tested identity is
$$
 \sum_{P\ {\rm listed}} E_d(P)\,\#\{v\ne0:\nu_v(P)=u\}=(2^d-1)F_{c,d,u}.
$$
Here the sum uses full-span representatives of weight $c$ and dimension $d$. The right side counts supports from the dimension-$d-1$ quotient for one fixed direction. The singleton fibres form a predecessor support of size $c-2u$. Let $P$ be the singleton set, $D$ the chosen double fibres and $\phi(x)$ the vector of all square-free monomials of degree at most two, including one. For the singleton top bits $t_x$ the remaining cubic-moment conditions read
$$
 \sum_{x\in P}t_x\phi(x)=\sum_{x\in D}\phi(x)\quad\text{over }\F .
$$
An inconsistent right side gives zero lifts. Otherwise there are $2^{|P|-\operatorname{rank}\{\phi(x):x\in P\}}$ solutions before the span test. For $u>0$ the lift spans exactly when $P\cup D$ spans the quotient affinely. For $u=0$ a spanning predecessor also requires a nonaffine top-bit function. We count these spanning lifts for each labelled predecessor. A missing orbit contributes positively to at least one identity. Validity and distinctness exclude overcounting, so equality in all sectors establishes completeness by induction. All 176 integer identities in 136 sectors agree, including 101 empty sectors. Removing the sole weight-30, dimension-eight orbit, for instance, gives a deficit of $378\,972\,772\,761\,600$ marked placements.

\emph{Bounds and attaining circuits.}
The logical-point, output-space and sign tests of Sec.~V exclude any improvement below the tabulated noiseless-idle witnesses. With equally noisy idles a line with zero, one, two, or three point outputs costs at least 580, 652, 742, or 854 units of $p^3/3375$, respectively (Sec.~IV). At $N=40,41$ the apparent lower placement with sixteen harmful triples and seven point outputs is excluded by the sign equations at all 16\,452 admissible origins for the 41-gate budget, including 864 within 40 gates. A forty-gate schedule with sixteen triples and no point outputs attains $(343\cdot16+4060)/3375$.

At any budget the seven output lines give $B\geq7\cdot580/3375=812/675$ for $q=p$. A 48-gate schedule with 77 layers and 893 qubits live at its peak attains this value. Its 36\,251 noisy locations include 30\,675 live idles. Two independent programs that evaluate physical faults find zero single- and double-fault loss and agree on the cubic coefficient. For $q=0$ the 48-gate circuit of Sec.~V reaches the separate output floor $23/2250$. Both floors are first attained at 48 gates.

\FloatBarrier
\section{Rotated distance-three surface-code output}\label{sec:surface}

\emph{Patch and logical convention.}
We replace the final Steane projector by the ideal projector of a rotated planar $[[9,1,3]]$ code and use the Letter's fixed-order gate set with nine designated outputs, record-dependent Pauli frame, independent unit-bias noise and joint conditioning as in the Letter. Number the sites $0$ through $8$ row by row across a $3\times3$ square. A string lists the support of a check. The $X$ generators act on $0134,4578,12,67$, and the $Z$ generators on $1245,3467,03,58$. Take $\overline X$ on all nine sites and $\overline Z$ on $012$. Each generator set has rank four, the two sets commute, and the logical representatives overlap oddly. If $C_X$ is the binary span of the $X$ rows, the two logical basis states are uniform on $C_X$ and its all-ones translate. Their equal superposition with relative phase $e^{i\pi/4}$ defines the target.

Changing generators, multiplying a logical representative by a stabilizer, or permuting patch sites preserves the projector and the circuit optimum in the transported convention. The usual CSS-dual patch is a quarter-turn relabelling. The four computational-equator phases $\pm\pi/4,\pm3\pi/4$ have equal optima under output Pauli frames and complex conjugation, which reverses the phase gates and preserves the noise weights. An active exchange of logical axes with physical operations fixed lies outside this equivalence. Indeed, fix the true $Z$ record, refining discarded wires by virtual $Z$ measurements. Distinct paths to a fixed output have distinct $X$ characters by reversing the CNOTs. Summing squared amplitudes over $X$ reports gives the size of each nonempty fibre of the linear output map times a common factor. The fibres have equal size. At the fixed $Z$ record the bit-flip part of the frame is the same for every $X$ record, and its phase part preserves probabilities. The corrected pure target therefore has equal computational probabilities on its support. A logical Hadamard applied to the equatorial $T$ state gives unequal computational probabilities $(1\pm1/\sqrt2)/2$ on the two equal-sized cosets.

\emph{Threshold and sharp coefficients.}
The phase-extraction argument of Sec.~I uses the logical coset label $\lambda$ on the two output cosets and extends it by zero on detector directions. One post-phase sign of label $\lambda$, or two complementary labels, would give unit accepted logical loss. The even support with vanishing cubic moments must therefore be a four-flat through $\lambda$ avoiding zero for budgets through 22 (Sec.~II). Its other fifteen points are odd gate labels. This proves the 15-gate lower bound for this circuit class. A 19-qubit, 15-gate schedule gives zero single- and double-fault loss for both $q=0$ and $q=p$. Table~\ref{tab:surface} gives the coefficient optima and the least-width intervals. The 86- and 98-qubit schedules attain the respective coefficients. For any exact count from 16 to 22, we prepare a spectator in zero, apply the extra phases and discard its $Z$ report, scheduling these operations before the delivery layer of the unpadded circuit so that the other wires acquire no extra live idles. Tracing over the spectator preserves the joint output. Padding both witnesses at all seven counts also preserves their stated peak widths.

\begin{table}[htbp]
\caption{Sharp cubic conditional infidelity coefficient in the fixed-order CNOT class $\mathfrak C$ at every budget from 15 to 22 phase gates, at unit Pauli bias. Width intervals bound the least peak number of live qubits attaining the surface-code coefficient.}\label{tab:surface}
\begin{ruledtabular}
\begin{tabular}{lrrrr}
Idle noise & Surface code & Steane code & Increase & Width interval\\
\hline
$q=0$ & $20237/6000$ & $21859/6750$ & $4.15\%$ & $10$--$86$\\
$q=p$ & $3409/675$ & $5194/1125$ & $9.39\%$ & $27$--$98$\\
\end{tabular}
\end{ruledtabular}
\end{table}

\emph{Boundary labels and coherent faults.}
Write the restricted sign at site $j$ as $\lambda+a_j$, with $a_j$ the column of the four $X$-check masks. With the first row in the low bit the nine columns are $1,5,4,1,3,2,8,10,2$. The equal-label pairs are $03$ and $58$. The eight minimum logical $Z$ supports are $012,045,048,123,345,348,567,678$. The eight minimum logical $X$ supports are $036,037,146,147,158,246,247,258$. A pair of bit flips on $12$ or $67$ forms an $X$ stabilizer. Phase components on such a pair and a third sign can combine to a logical $Z$. For example, $Y_1Y_2Z_0$ has unit accepted loss. In a local test on the $036$ support, positive final phase gates on 0 and 3 coherently mix preceding $X$ faults with $Y$. For a subsequent $X$ on 6 the $X_0X_3X_6$ and $Y_0Y_3X_6$ components cancel in the loss amplitude. The exact loss is zero, whereas an incoherent sum gives $1/4$.

\emph{Local lower bound and its minimization.}
Let $U$ be the intersection of the phase and output displacement spaces. We extend $U$ by independent directions to obtain the phase four-space $G$. For each gate point with matching outputs, we choose one of them to carry its sign charge, preferring a site with a terminal phase on that label and otherwise the representative's own wire if it survives as a matching output. Exchanging the two sites of either equal-label pair preserves both CSS cosets. Thus a repeated label needs only one representative. Other sites of that label keep their ordinary local charges. Each such unit has weight $p/15$. We allocate seven units to each nonzero gate point absent from the outputs.

For noiseless idles we use the tuples $(z,x,y;c_x,c_y)$ of Sec.~\ref{sec:local}. An ordinary site permits $(1,2,1;0,0)$ or $(2,1,1;0,0)$, and a chosen site permits $(7,1,1;0,0)$ or $(6,5,5;c_x,1)$ with $c_x=2$ for a singleton direction and $c_x=1$ for a repeated direction. A final CNOT supplies bare $X,Y,Z$ and transmits an earlier target $X$ or control $Z$. For a copied fixed target, the control sign times a target $Y$ supplies the second $X$. A final phase supplies five of each Pauli, and its preceding CNOT supplies the two crossings. Only the chosen copy can be charged a crossing. A preceding or transmitted bare sign used by the point can overlap the ordinary allocation on its own wire, while the other copy retains its single-wire choices. A transmitted two-wire $ZZ$ uses a different assignment.

For equal idle noise we use effective $(z,x,y)$ weights. An ordinary site permits $(8,6,6)$, $(6,8,6)$ or $(7,7,7)$, and a chosen site permits $(7,7,7)$ or $(10,6,6)$. No two outputs can share a CNOT in either of the last two layers, since every pair has a logical triple completion. Across a later phase, the preimages of the required bit flip lie in the span of $X,Y$ alternatives, so at least one has positive loss. A final CNOT to a traced partner gives four units per Pauli. At a penultimate CNOT the two invisible helper choices give two more. Its antecedents transmit two extra signs, two extra $X$'s, or one of each Pauli, according to CNOT orientation and the invisible helper Pauli. A fixed target copying its control supplies two extra signs. A final phase or idle admits the symmetric row. Equal-weight incoming $X,Y$ alternatives have a channel sum invariant under the phase rotation. For a chosen point without a final phase, we keep six per Pauli and the five units of its gate sign. At most one of the five is needed at an antecedent. If its phase is in the penultimate layer, at most two are needed there, and its preceding sign is available. This gives the ten-sign row.

Let $Z_h$ be the sum of the $z_j$ over sites with $a_j=h$, plus seven if $h$ is a nonzero point of $G$ absent from the outputs. Thus each odd gate label is charged once, and directions outside both sets have charge zero. Write $u_j=x_j+(c_{xj}+c_{yj})/2$ and $v_j=y_j+(c_{xj}+c_{yj})/2$. The timed effective rows already include this averaging. Write $\mathcal X_3$ for the eight logical $X$ triples and $\mathcal X_2,\mathcal Z_2$ for the weight-two stabilizer supports of the indicated type. The restriction of the three selected fault families gives
\begin{align*}
15^3 B\ \geq{}&
 \sum_{\{a,b,c\}:\,a+b+c=0} Z_aZ_bZ_c\\
&+\frac12\sum_{\ell\in\mathcal X_3}\left(\prod_{j\in\ell}u_j+
 \sum_{\{i,j\}\in\mathcal Z_2:\,\{i,j\}\subset\ell}
 v_iv_j u_{\ell\setminus\{i,j\}}\right)
 +\sum_{\{i,j\}\in\mathcal X_2}v_iv_j Z_{a_i+a_j}.
\end{align*}
The first sum uses unordered triples of distinct populated directions. In the middle sum $u_{\ell\setminus\{i,j\}}$ denotes the weight on the remaining site. Three signs give unit loss. On a logical $X$ triple the surviving strings use $Y$ on the empty set or on a contained $Z$-stabilizer pair, each with loss $1/2$. Coherent cross terms here require crossings on both members of that pair. The noiseless allocation selects at most one, and the timed allocation uses the phase-invariant channel sum. Finally, two $Y$'s on an $X$-stabilizer pair can be completed by the sign of displacement $a_i+a_j$. These three families have zero, three and two bit changes, respectively. If two selected alternatives occur at one physical location, their Pauli product and the third fault give zero loss by second-order protection. Thus every positive contribution uses distinct locations. Every circuit supplies an allowed assignment, so minimizing this expression gives a class-wide lower bound.

An exact syndrome count and a separate sum over the physical supports agree for all 67 subspaces, covering $34\,304$ assignments at $q=0$ and $766\,197$ at $q=p$. Their respective minima, in units of $1/54000$ for $B$, are $182133$ and $272720$. Two independent native fault propagations recover both matching coefficients, the 19-qubit threshold and both Steane coefficients.

With only nine live qubits after the final output lifetime starts, the last entangling CNOT must join two outputs. Every pair belongs to a minimum logical $Z$ or $X$ support, so an appropriate fault at that CNOT and a fault at the third site's last gate give positive loss. Thus a cubic circuit needs at least ten live qubits. For $q=p$ the unique minimizing local assignment requires each of the nine outputs to meet a fresh helper in each of the last two layers. A shared helper would supply an extra terminal Pauli on a different output and complete a positive-loss triple beyond the saturated bound. In the sole timed minimizer $U=\{0\}$, and all four repeated-pair sites have $z=6$. The only potential duplicate, a helper-only sign used on a copied target, would give the same sign at the other output, so that the first output would satisfy the alternative row $(8,6,6)$. This conflicts with equality. Every output therefore has a different partner in each of its last two CNOTs, and the two sets of partners are disjoint. The two disjoint nine-helper sets and the nine outputs give the lower endpoint 27. We also checked the interference, width and padding of these schedules by direct computation.

\FloatBarrier
\section{A width lower bound for noiseless idles}\label{sec:zero-cut}
Assume $q=0$, $15\leq N\leq22$ and equality at $B^*(0)$.
Sections~I--III give the following starting point.
In the label space let $P=\langle\lambda,U\rangle$, where $U$ is the
four-dimensional displacement space of the fifteen compulsory points.
The seven Steane points lie in this geometry. Their minimizing assignment
in Sec.~III has four weight-six outputs (called untouched) and three weight-seven
outputs on one Fano line (called touched). The sign sum is $10675$ and
the bit-error sum is $509/2$, in units of $p^3/3375$.
We give the cut and both dimension obstructions here. A terminal Pauli
probe is a specified Pauli fault available at the final operation on an output.

\subsection{Consequences of equality}

Every used sign weight is strict at the minimum because its point lies on a line with two positive weights. Any additional post-$X$ or post-$Y$ event has positive cost with matching post events on two other outputs. An additional crossing has positive cost with two matching post events. The four weight-six outputs are the complement of a Fano line, so each output line has zero or two of these terminals. There is no three-crossing sign-choice relaxation to saturate. Thus all the following are necessary.

\begin{enumerate}
\item Each of the 15 mandatory characters occurs on exactly one phase gate. A second gate already supplies ten sign units. Its previous operation on the host wire must be a CNOT targeting the host. If the host controlled that CNOT, it carried the same point immediately before it, giving another sign event at the earlier operation. A fixed earlier computational value cannot carry the point. A host can serve several \emph{different} points at different times.
\item Four outputs end in their phase gate. On each the preceding CNOT targets the output. The operation just before that CNOT on the output is an outgoing CNOT. To check the latter claim, a previous phase supplies five crossing $X$ units. A fixed target gives two copies of the sign at the incoming CNOT, and a freshly prepared plus target stays separable if it is only targeted before its final phase. If the two preceding CNOTs both target the output, an $X$ before both passes both. A $Z$-fixed target at the first of the two makes $Z$ on its control times $Y$ on its target equivalent to a second target $X$ there. A fresh plus target stays separable through both. These cases exceed the minimum or violate correctness. The four local tuples are exactly $(6,5,5,2,1)$ for the compulsory classes.
\item On each of the other three outputs its own phase is followed, as the next and last operation on that wire, by an outgoing CNOT. A terminal phase has too much post-$X,Y$ weight for this role. The last CNOT on the output must supply the very same one-unit event as one of the two flanking CNOTs of its representative phase, since $5+1+1$ exhausts its sign budget. If the host were another wire, the common gate would have to give the output sign and the representative's flanking sign by the same physical Pauli. At an incoming flank the sign is on the host alone. At an outgoing flank it is on the host alone or on both wires. None equals a single $Z$ on a different output. A duplicated restricted sign at a site already exceeds the budget. The host is therefore this output, the flank is its successor, and equality with the output-only $Z$ forces it to be the control. The final tuples for these three are $(7,1,1,0,0)$, and they form one Fano line.
\item The eight points outside the output plane have a CNOT immediately before and immediately after their phase on the host, and both target the host. If the latter had the host as control, the point would remain on it and a later gate would add another sign. If the next operation were instead an $X$ readout, the post-CNOT $Y$ on the host would duplicate its post-CNOT $Z$ up to the true-outcome phase. A subsequent $Z$ readout or unreported discard makes its restricted form zero, and ending on an output would make it an output point. Each off-plane sign weight is exactly seven.
\item The sign events now consist of the mandatory phase $Z$ and the applicable one-unit CNOT flanks. Output sign events can all be taken as literal output $Z$ from the last incoming CNOT onward, since the only later CNOT there has that output as control. On an untouched output the mixed events are post-phase $X,Y$, $IX,IY$ at its incoming CNOT and output-only $X$ at the preceding outgoing CNOT. On a touched output they are $XI,YI$ at its last CNOT. The disjoint positive families have respectively 711 sign triples and 194 mixed triples. For example an exterior line costs $7^2z_j$ and there are four per output. The interior sign lines cost $7^3+6\cdot7\cdot6^2$. The mixed sum is $509/2$ units. Counting physical choices gives $4\cdot9(4\cdot2+3\cdot3)+27+6\cdot12=711$ sign triples. The touched-only Fano line gives two mixed triples. Each other line gives two all-post assignments, twelve with one crossing, and eighteen with two crossings. This gives $2+6(2+12+18)=194$. Equality requires zero loss on every remaining distinct-site assignment of order at most three. Conversely, the specified compulsory losses and this last global zero test suffice. Hence there are exactly 35 harmful pure phase-gate $Z$ triples also at location level at equality.

\end{enumerate}

\subsection{Masks, phase signs and checks}

At a CNOT the three pure sign alternatives are the two operand characters and their sum. The sign $\lambda$ is forbidden at first order, and a nonzero $u\in U$ is forbidden because the phase $Z$ of $f_u$ completes it to $\lambda$ at second order. A CNOT representing $f$ cannot have a zero or repeated other character, which would duplicate its sign event. Its two remaining signs must therefore be $a,a+f$ with $a\notin P$. The same reasoning applies at each compulsory CNOT.

Within any coset of $U$ outside $P$ at most one distinct sign character can be exposed. Two different ones have nonzero difference $u\in U$ and combine with the gate on $f_u$ to give an extra unit-loss triple. If the two events belong to the same CNOT they multiply to a forbidden lower-order event. Each coset of $P$ comprises two cosets of $U$. Once it supplies $a,a+f$ it can supply no other distinct word. Different mandatory $f$ thus require at least 15 nonzero mask cosets modulo $P$. It follows that $\dim(V^*/P)\ge4$, $\dim V\ge9$, and $\dim D_{\rm det}\ge5$. This last count concerns independent detector translations over the whole run. Classical records may persist after quantum wires are released. In particular the mask rank does not count simultaneous helpers.

\subsection{Errors compatible with an accepted record}

A terminal Pauli is a post-phase single-output Pauli on an untouched output, or an output-only Pauli at the final outgoing CNOT on a touched output. It can be moved to the final state on each fixed record, up to the phase from the Pauli frame. Write $|T\rangle$ for the encoded target in this section and $|T^\perp\rangle=Z_L|T\rangle$ for its orthogonal state inside the Steane code. The loss from a fixed record is the squared modulus of this last component. Each physical triple outside the 711 sign and 194 mixed triples has zero loss on every accepted record separately. On a clean record selected below the ideal amplitude is nonzero.

The 211 products of zero, one or two terminal Paulis, applied to $|T^\perp\rangle$, span its full 127-dimensional test space, the orthogonal complement of $|T\rangle$. Label the seven columns of a Steane parity check by the nonzero three-bit words, using the same row basis for the two CSS check spaces. A syndrome is a pair $(a,b)$ of such three-bit words, allowing zero. For a pure-axis syndrome $(a,0),(0,a)$ or $(a,a)$, the single Pauli and a pair of that type at columns adding to $a$ differ by a weight-three logical Pauli. For $a,b$ independent, one representative is $X_aZ_b$. Another is $Y_a Z_{a+b}$, which differs by the logical $Z$ on the line $\{a,b,a+b\}$, up to phase. Each nonzero syndrome thus has two independent target-space bras, since the magic state and its orthogonal state are eigenstates of no logical Pauli. The zero syndrome has only the identity among weight-at-most-two representatives. The 63 nonzero sectors have dimension two each. In particular, a single earlier physical error that occurs in no compulsory triple with terminal probes can leave only a multiple of the ideal output on each clean record. This statement includes a zero vector.

Let $G_k$ and $G_j$ be the penultimate and last \emph{output} CNOTs, on distinct finishing outputs $k,j$, in any serial order consistent with the circuit. Here the ordering is of the seven last CNOTs, one per output. Two outputs cannot finish their CNOTs at the same physical gate: two final point characters on its operands would expose their forbidden difference in $U$. At $G_k$ call the other operand $A$. It can be an unfinished output. Let $H_j$ be the preceding CNOT in the two-CNOT ending of $j$. For untouched $j$ it is outgoing just before the incoming $G_j$. For touched $j$ it is the incoming flank of the phase, followed on this wire by the outgoing $G_j$.

$G_k$ cannot equal $H_j$, or be a compulsory terminal-mixed site for another output. An incoming flank on another output would expose its distinct point at $G_k$, forbidden by the sign argument. The remaining shared-gate case would have untouched $k$ as target and untouched $j$ using its preceding outgoing CNOT as control. The word on $j$ at that gate is a mask for $k$. It then stays unchanged until $G_j$, where it differs from the incoming mask of $j$ by $f_j$. Its coset modulo $P$ would therefore be used for both distinct points, contrary to the mask lemma. The same reasoning applies to any other output's two-CNOT ending. The compulsory output events at $G_k$ have identity on $A$. Any alternative with a nonidentity Pauli on $A$ is uncharged in the terminal-probe experiments below. An off-plane point cannot complete a sign line with two output points.

\subsection{A qubit map at the penultimate finish}

We use the cut immediately after $G_k$. Six finished outputs undergo only local output unitaries thereafter, and we call a qubit mutable if it is not one of these six outputs and operations can still act on it after the cut. A pending terminal phase can be moved across disjoint helper operations. We put the six finished-output unitaries, including the fixed-record frame, into the definition of the prefix. The remaining suffix on this particular record is a linear map $L$ from the mutable qubits to the final qubit $j$. It includes arbitrary fresh preparations, readouts, refinements of discarded systems, and the local unitary on $j$. The error-free marginal on $j$ is $I/2$, because every nonidentity one-qubit Pauli has nonzero Steane syndrome. Thus $|T\rangle=2^{-1/2}\sum_i |r_i\rangle|i\rangle$ for orthonormal states of the six finished outputs. Contracting the prefix with the two bras $\langle r_i|$ gives the two columns of a matrix $V$. From this cut onward $V$ denotes this prefix matrix. Up to a fixed common normalization, $LV=\alpha I_2$ with $\alpha\ne0$. Inserting an operator $E$ on the mutable wires gives the two-by-two compression $LEV$. Its Pauli trace against $P$ is proportional to $\langle T|P_j|\mathrm{out}(E)\rangle$. Other finished-output components of a faulty branch need no assumptions.

Let $R$ be a Pauli on $A$, and let $E$ be a one-site insertion on a different mutable wire at this cut. Such an insertion is available at the latest operation on its wire: a CNOT admits an arbitrary one-leg Pauli, and a phase gate admits every Pauli. At a preparation the ideal vector and its one physical flip span the action of all one-qubit operators on that prepared eigenstate. Immediately after a retained rank-one measurement with no subsequent operation on this wire before the cut, the fixed-record wire is a known product factor. It can instead be contracted into $L$ and omitted from the mutable space. This also permits padding a smaller cut with independent dummy factors in the dimension proofs. No fault model for an idle location is used.

Let $l$ be the third point of the Fano line through $k,j$. For each $S=X,Y,Z$ we use the two probes $S_j$ and $S_k S_l$. The Pauli on $k$ is available at $G_k$ \emph{together with $R$}, so each experiment uses at most three physical locations in total, including the site of $E$. For untouched $k$, we use the linear span of post-CNOT Paulis on $k$ to pull $S_k$ through its final phase. The Pauli on $j$ or $l$ is a literal terminal Pauli. If two insertions share a CNOT they compose to an allowed Pauli or identity at that one location and the lower-order zero test applies. When $R\ne I$, all the modified $G_k$ alternatives are outside the compulsory assignments. When $R=I$, the same zero test holds if $E$ has no compulsory assignment with these probes. This includes every helper-only event, every event solely on $j$ before $H_j$, and the two axes on $j$ perpendicular to its conserved axis after $H_j$. A pure sign on an earlier off-plane host cannot complete a line with the two terminal points. For a touched $j$ only its sign can survive before its outgoing CNOT. For an untouched $j$ only the crossing $X$ can survive from its preceding outgoing CNOT through this interval.

For the faulty branch with just $R,E$ inserted, these probes kill its projections onto both $S_j|T^\perp\rangle$ and $S_kS_l|T^\perp\rangle$. They span the same two-dimensional syndrome sector as $S_j|T\rangle,S_j|T^\perp\rangle$, since $S_jS_kS_l$ is a nonidentity logical Pauli and $|T^\perp\rangle$ is no Pauli eigenstate. Consequently
$$
L R_A E V \ \text{is scalar}.
$$
For $E=I$ and $R\ne I$ we also use a $Z_k$ at the modified $G_k$ and the two terminal signs $Z_j,Z_l$. Their product is logical $Z$, so this extra, uncharged triple sets the trace of $L R_A V$ to zero. In particular for arbitrary one-qubit $R$,
$$
L R_A V=\alpha\,\frac{\operatorname{Tr}R}{2} I_2 .
$$
The same fixed, nonzero clean transcript defines both maps. Postselection gives independent prefix and suffix maps, so the argument allows $L\ne V^\dagger$.

\subsection{Two algebraic obstructions}

The first obstruction concerns three shares $S,B,C$. The dimension of $S$ is unrestricted and $B,C$ are qubits. There do not exist a two-column $V$ and a two-row $L$ with $LV=\alpha I\ne0$ for which \emph{every} operator supported on any one of the three shares has scalar compression. To see this, reshape the two columns of $V$ into matrices $V_i$ with rows on $S$ and columns on $BC$. Write the two rows of $L$ as $F_i$ in the same indexing, using transpose, with no extra conjugation. The condition on $S$ is
$$
V_iF_j^{\mathsf T}=\delta_{ij}D,\qquad \operatorname{Tr}D=\alpha .
$$
For a two-by-two matrix $x$ set $T_x=\sum_{ij}x_{ij}F_i^{\mathsf T}V_j$ on $BC$, and put $T=T_I$. Direct multiplication gives $T_xT_y=T_{xy}T$, and $T$ commutes with all $T_x$. For traceless $x$, both partial traces of $T_x$ vanish by the conditions for $B,C$. It lies in the span of the nine products of two traceless Paulis, called the correlation space here.

On two qubits a commutator of two elements of the correlation space belongs to the span of the six single-qubit traceless Paulis. A commutator of an element of this latter space with a correlation is a correlation. These statements follow by multiplying Pauli pairs: for a nonzero commutator of two two-leg Paulis, exactly one leg anticommutes and the other equal leg disappears. For a logical Pauli $P$, induction with the other two cyclic Paulis and $[T_x,T_y]=T_{[x,y]}T$ shows that $T^{2h+1}T_P$ is in the single-qubit space for all $h\ge0$, while $T^{2h}T_P$ is in the correlation space. The two spaces are orthogonal under the trace pairing. Since $T_P^2=T^2$,
$$
\operatorname{Tr}T^{2h+3}=0\quad(h\ge0).
$$
Group the nonzero eigenvalues $z$ of the four-by-four $T$ by their distinct squares $b=z^2$. For each square let $c_b$ be the sum of the eigenvalues in that group, counting algebraic multiplicity. The preceding identities give $\sum_b b^{h+1}c_b=0$ for all $h$. The Vandermonde matrix on the distinct nonzero $b$ is invertible, hence every $c_b=0$. Zero eigenvalues add nothing to the trace, including for nondiagonalizable $T$. This contradicts $\operatorname{Tr}T=2\alpha$.

The second obstruction is that no invertible complex four-by-four matrix $U_0$ takes $Z\otimes M$ into the correlation space by similarity for \emph{every} two-by-two $M$. The commutators $[Z\otimes M,Z\otimes N]=I\otimes[M,N]$ would take $I\otimes X$ and $I\otimes Z$ into the single-qubit space. Write either image as $A\otimes I+I\otimes B$ with $A,B$ traceless. Its square is $I$, and $A^2,B^2$ are scalar by the two-dimensional characteristic polynomial, so its correlation component $2A\otimes B$ must vanish. Each image therefore lives entirely on one factor. The two images anticommute, so they live on the same factor and generate its full matrix algebra. The image of $Z\otimes I$ commutes with that algebra and consequently acts on the other factor alone. It was also required to be a correlation, and the correlation space meets this one-factor algebra only in zero. Since its square is $I$, this is a contradiction.

\subsection{Excluding ten live qubits}

Suppose width is at most ten. At the cut following $G_k$ at most four mutable qubits accompany the six finished outputs. If $H_j$ is later than $G_k$, none of the mutable wires has any charged single-leg alternative for the probes in the qubit-map argument. We name the marked partner $A$ and pad the other mutable space to three qubits $B,C,D$ if necessary. The probe identity for arbitrary $R_A,E_B$ says that the whole algebra on $AB$ has scalar compression. The singleton algebras on $C$ and $D$ do also. The first obstruction applies with the grouped share $S=AB$. This case includes a last output whose lifetime has not yet started.

If $H_j$ is earlier than $G_k$, the pending output $D=j$ is live and distinct from $A$. Its only further CNOT is $G_j$. Before that gate, an untouched target preserves its $X_D$ through the incoming CNOT, and a touched control preserves $Z_D$ through the outgoing CNOT. All additional operations are on other wires or are the specified local phase. Thus there is a Pauli axis $P_D$ with $L P_D=P'_j L$, where $P'_j$ is a unitarily rotated final axis. Choose their eigenbases to give identical diagonal $Z$ matrices. The two branches of the resulting map are bras $l_i$ on the three remaining helpers $A,B,C$ (padded if needed),
$$
L=\sum_{i=0,1}|i\rangle\langle i|_D\otimes l_i .
$$
Put $v_i=(\langle i|_D\otimes I)V|i\rangle$; no condition is imposed on the other component of $V|i\rangle$.

The single-port trace identity gives $l_i R_A v_i=\alpha\,\operatorname{Tr}(R)/2$. The off-diagonal matrix $|1-i\rangle\langle i|_D$ is a linear combination of the two uncharged perpendicular axes on the pending wire. Its compression with $R_A$ is scalar, so its $(1-i,i)$ entry $l_{1-i}R_Av_i$ vanishes. Define $v_i^a$ and $l_i^b$ on $BC$ by fixing the respective $A$ index. The matrix $U_0$ with columns $v_i^a$ and the matrix with rows $l_i^b$ therefore multiply in row-times-column order to $(\alpha/2)I_4$. Both are invertible. Finally the scalar-compression identity with $E_B$ or $E_C$ gives
$$
l_0 R_A E v_0=l_1 R_A E v_1
$$
for every $R$ and every single-qubit $E$ on $B$ or $C$. Taking matrix units for $R$ and using the inverse just found shows that each $U_0(Z\otimes M)U_0^{-1}$ has both partial traces zero. It is in the two-qubit correlation space for every $M$. This violates the second obstruction. The two temporal cases exhaust all orders, proving
$$
\boxed{W^*(0)\ge11\quad\text{for }15\le N\le22,\ q=0.}
$$

\st{Conditional cuts and narrower witnesses}
Write $G_i$ for output $i$'s last CNOT. At equality, suppose the last three output CNOTs occupy one layer, use distinct helpers and leave all seven outputs live with only local evolution. Then $W\ge12$, or $W\ge13$ if the three outputs form a Fano line. A compact block on the last two outputs also requires twelve. Their finishes $G_k,G_j$ use distinct helpers, $H_j$ couples $j$ to a helper before $G_j$, and the other five outputs are finished. Only the prescribed output phases and independent helper rotations intervene on these wires.

For the serial order $G_k<H_j<G_j$, width eleven is excluded when the active suffix from the third-last finish uses only CNOTs, preparations, $X/Z$ readouts and prescribed terminal phases. Extra phases may commute before the suffix while preserving its fault tests, or act on disconnected spectators. A separate four-helper routing test allows an arbitrary prefix. From the third-last finish to delivery only prescribed phases occur, and from that finish to the last finish no measurement or release occurs. These hypotheses imply $W\ge12$. At widths $14,15,16$ explicit circuits with $21,19,19$ phases have $B=30317/9000,7363/2250,7291/2250$, respectively, unit clean acceptance and zero lower orders. The least width attaining $21859/6750$ at $q=0$ remains in $[11,17]$.

\FloatBarrier
\section{Fifteen noisy inputs for cubic distillation}\label{sec:inputs}
This section proves Theorem~3 of the Letter, $n_{\min}(T,3)=15$, and the higher-order bounds quoted there. Section~\ref{sec:gate-input} converts the input count into the phase-gate count. The notation of this section is local. Here $t$ counts noisy inputs and $N=t+1$ includes the marked output $o$, unlike the gate budget $N$ elsewhere. The order is $d$, $k$ is the original input-support dimension and $K$ is the dimension after normalization. We write $\varpi=1-\omega$ for the cyclotomic prime and $C$ for a binary code. Subsections N1--N3 reduce a general protocol to a finite list of supports. N4 and N5 give the exhaustive phase tests, N6 the upper bound and additional checks, N7 the independent implementations and checks, N8 the results at higher order, and N9 the fifteen-input classification and recycling widths.

\subsection*{N1. The accepted branch and its two output amplitudes}
\st{Noise and success} Let $\omega=e^{i\pi/4}$ and $\ket T=(\ket0+\omega\ket1)/\sqrt2$. For a fixed stabilizer protocol with at most $t$ inputs, we assign a slot to each input use and discard unused slots. For each mask $e$ let $\rho_e$ be its unnormalized accepted state on the ideally decoded qubit, $s_e=\operatorname{tr}\rho_e$, and $b_e=\operatorname{tr}[(I-\ket T\!\bra T)\rho_e]$. The acceptance event includes any selected stabilizer syndrome. All $b_e$ are nonnegative. Clean acceptance means $s_\varnothing>0$. For independent flips of probability $x$ the conditional infidelity is
$$
 \frac{\sum_{e\subseteq[t]}x^{|e|}(1-x)^{t-|e|}b_e}
      {\sum_{e\subseteq[t]}x^{|e|}(1-x)^{t-|e|}s_e}.
$$
The denominator tends to $s_\varnothing$. If the numerator has any nonzero terms, its leading power is the least $|e|$ with $b_e>0$, with strictly positive coefficient. This proves the stated equivalence to order at least $d$ for a protocol independent of $x$. Every accepted corrected history is included, including the clean one.

\begin{lemma}[Marked-state criterion]\label{lem:marked}
An order-$d$ protocol exists if and only if some pure stabilizer state $S$ on $N$ sites obeys
$$ a_S(e)=0\quad(e\subseteq[N]\setminus\{o\},\ |e|<d),\qquad a_S(\{o\})\ne0,\qquad
 a_S(e)=\overline{\langle Z^e T^{\otimes N}|S\rangle}. $$
\end{lemma}
\begin{proof}
We resolve discarded systems by computational-basis measurements and include the outcome-dependent Clifford frame and the decoder in each history. For a protected mask, the accepted output is a sum of positive rank-one operators on the target line. Its bad weight is the sum of squared bad amplitudes. Every summand therefore has zero bad amplitude. Choose a refined history $B$ with nonzero clean vector. Acting on Bell halves with this postselected map prepares a nonzero scalar multiple of $\sum_x\ket{x}B\ket{x}$, a stabilizer vector. We then apply $P=\operatorname{diag}(1,i)$ on each reference and an output Clifford $U$ taking the target to $Z\ket T$. Since $\bra T P=(1,\omega)/\sqrt2$, the reference bra $\bra T Z^{e_j}P$ supplies the transposed input ket $Z^{e_j}\ket T$ at each input. Thus $a_S(e)$ tests the bad component and $a_S(e\cup\{o\})$ the good component for any input-only $e$. Both may vanish for a rejected fault. Conversely, we apply $P^\dagger$ on the references of $S$, project each input and its reference onto a Bell pair, and apply $U^\dagger$ on the output; the Bell contractions then reproduce the two tests up to a common nonzero scalar. A final ideal Clifford encoding gives any requested single-logical-qubit stabilizer encoding.
\end{proof}

\st{Physical code and logical frame} The mark cannot be a product factor. In that case nonzero clean good amplitude would give a nonzero input factor, while the clean bad zero would require a one-qubit stabilizer orthogonal to $\ket T$. No such stabilizer exists. A single-site stabilizer marginal has either rank one or is $I/2$, as follows by tracing the Pauli expansion. Here it is $I/2$. The projection of the stabilizer group onto the two binary Pauli coordinates at $o$ has rank two. Otherwise a nonidentity mark-only Pauli centralizes the full stabilizer and is in it up to sign, contradicting the mixed marginal. The input-only stabilizers therefore have rank $N-2=t-1$. Their signed joint eigenspace is a two-dimensional code and half its projector is the input marginal. In the frame of Lemma~\ref{lem:marked} this marginal is proportional to $P^{\otimes t}(B^\dagger B)^{\mathsf T}(P^\dagger)^{\otimes t}$. The fixed sitewise conjugation followed by $P$ preserves the magic ray and $Z$ faults. It also preserves the input equivalences in N6. For the directly measured code projection followed by decoding, let $B$ now be its Kraus operator, so $B^\dagger B$ is the rank-two projector. Its normalized Choi state carries the factor $1/\sqrt2$ since $\operatorname{tr}(B^\dagger B)=2$. The joint good probability on mask $e$ is $2|a_S(e\cup\{o\})|^2$ and the bad probability is $2|a_S(e)|^2$. Using the normalized Choi resource with $t$ specified Bell outcomes instead multiplies both probabilities by $2^{-(t+1)}$.

We call a pure stabilizer state that satisfies the conditions of Lemma~\ref{lem:marked} a witness.

\begin{lemma}[Parity normalization]\label{lem:parity}
If a witness exists at input budget $t$, a witness at the same budget has even linear binary support $C$. Its tests are Fourier coefficients on $\F^K$, with $K=\dim C$.
\end{lemma}
\begin{proof}
Diagonal stabilizers impose affine equations on the support. The $X$ parts of the remaining generators translate it transitively. Multiplying a fixed sequence of independent generators with binary exponents $x_i$ gives equal-magnitude amplitudes, a linear power of $i$ and a quadratic sign. Conversely a uniform superposition, phase and controlled-$Z$ gates, a linear embedding and a translation realize each such table. Write the words as $w=a+G^{\mathsf T}x$ and the stabilizer entry as $\alpha i^{-P(x)}$, where $\alpha\ne0$ is common,
$$ P(x)=\sum_i b_i x_i+2\sum_{i<j}q_{ij}x_i x_j\pmod4,\qquad
 b_i\in\Z/4,\quad q_{ij}\in\F. $$
Define the integral sum $A(e)=\sum_x\omega^{|w|}i^{P(x)}(-1)^{e\cdot w}$. The physical overlap obeys $a_S(e)=2^{-N/2}\overline\alpha A(e)$. All valuation statements below concern $A$.

The automorphism $\sigma(\omega)=-\omega$ fixes $i$ and takes $A(e)$ to $A(e+\mathbf1)$. The even and odd sums are $(A(e)\pm\sigma A(e))/2$. Each preserves every required zero, and at least one keeps the marked amplitude nonzero. The corresponding projection measures total $Z$ parity. The local Clifford $W=(X+Y)/\sqrt2$ exchanges computational bits and has $\ket T,Z\ket T$ as eigenvectors of eigenvalues $+1,-1$. Applying $W$ on the ones of any occupied word translates the successful half to a linear space, all of whose words are even. This also works for an initially odd half. With $f_j$ the columns of the resulting generator and $u(x)=i^{|G^{\mathsf T}x|/2+P(x)}$, the integral test is
$$ A(e)=\widehat u\Bigl(\sum_{j\in e}f_j\Bigr),\qquad
 \widehat u(s)=\sum_{x\in\F^K}(-1)^{s\cdot x}u(x). $$
Evenness gives $f_o=\sum_{j\ne o}f_j$. Parity postselection need only preserve a nonzero clean amplitude. For classifying physical codes one must also restore the discarded half (N6.2 and N9).
\end{proof}

\subsection*{N2. The leading residue and the hull bound}
\begin{lemma}[Leading residue]\label{lem:valuation}
Let $G$ be an $m$-row basis matrix for the directions of an affine support. In $\Z[\omega]$ let $\varpi=1-\omega$ have valuation $v_\varpi(\varpi)=1$, with $v_\varpi(0)=+\infty$. For any offset, Clifford phase and fault sign in the integral sum of Lemma~\ref{lem:parity},
$$ v_\varpi(A)\ge m,\qquad
 \varpi^{-m}A\bmod\varpi=\det(GG^{\mathsf T})\ \text{in }\F. $$
\end{lemma}
\begin{proof}
Setting $\omega=1$ in $\omega^4+1=0$ gives the residue field $\F$. The factorization $2=\prod_{u=1,3,5,7}(1-\omega^u)$ gives $v_\varpi(2)=4$ since each odd geometric quotient has residue one. In particular $v_\varpi(\omega^{\pm1}-1)=1$ and every nonzero $i^b-1$ has valuation at least two.

For a column with variable set $D$ its parity as an integer-valued Boolean polynomial is
$$ L_D(x)=\sum_{\varnothing\ne J\subseteq D}(-2)^{|J|-1}\prod_{j\in J}x_j. $$
Its magic factor is a unit times $1+(\omega^{\pm1}-1)L_D(x)$, with the inverse allowing an affine complement. A selected monomial of degree $r$ costs $1+4(r-1)\ge r$ powers of $\varpi$, with equality only for $r=1$. A selected linear Clifford factor costs at least two for one variable, and a quadratic sign costs four for two. Fault signs are included among the Clifford signs. If a term forces the set $U$ of variables to one, summing the free bits gives $2^{m-|U|}$. Its valuation is at least $|U|+4(m-|U|)\ge m$. Equality requires all variables, each matched once to a singleton from a different physical column. Each matching contributes one in the residue field. For a fixed set of $m$ columns its matching parity is its maximal minor. Over $\F$ a determinant equals its square, so Cauchy--Binet gives the claimed Gram determinant. The argument includes $m=0$ and cancellation to zero.
\end{proof}

\begin{lemma}[Hull condition]\label{lem:hull}
For the direction $C$ of any witnessing affine support, before or after parity projection, $h=\dim(C\cap C^\perp)\ge d$.
\end{lemma}
\begin{proof}
Let $H=C\cap C^\perp$. The input coordinates separate $H$ because the output-only unit vector has odd self-dot-product. Choose $h$ input sites whose restrictions form a basis of $H^*$. Fixing these bits to zero leaves a nonempty affine slice, as the map on $H$ is onto. Its direction $V$ satisfies $C=H\oplus V$. A vector of $V$ orthogonal to $V$ is orthogonal to all of $C$, hence belongs to $H\cap V=0$. The slice has nondegenerate dot product. Fixing the selected bits is a stabilizer projection, so its nonempty affine support retains a Clifford phase. Lemma~\ref{lem:valuation} makes its sum nonzero. Averaging the bad amplitudes $A(e)$ over subsets of the selected sites gives exactly this slice sum. For $h<d$ every one of those amplitudes vanishes, a contradiction.
\end{proof}

\st{Equatorial and polar logical frames} Write $r_X$ for the rank of the input stabilizers' $X$ masks. The $t-1-r_X$ diagonal generators give input-support dimension $k=r_X+1$. The support consists of two cosets of the stabilizer translations, one per diagonal logical basis state. For each input word in a coset, the original encoded Bell vector has that coset's logical basis label on the mark, followed by a one-qubit Clifford. This follows by preparing the Bell pair in the encoded basis. Logical basis changes at the mark transpose to one-qubit Cliffords. If logical $Z$ is the zero Bloch component of the good magic ray (equatorial frame), the Clifford taking that ray to $Z\ket T$ preserves the $Z$ axis up to sign. It is monomial, so the mark is determined by the input and the joint dimension is $k$. In a polar frame the zero component is on another Pauli axis. The reference Clifford takes the computational basis to a balanced Pauli basis, so both mark values occur over each occupied input and the joint dimension is $k+1$. These exhaust the one-qubit Clifford orbit. As $h\le N-\dim C$, Lemma~\ref{lem:hull} gives $t-k\ge d-1$ in the equatorial case and $t-k\ge d$ in the polar case. After parity projection the output bit is determined by the inputs. Since restriction and translation cannot increase the input-support dimension, $K\le k$. All length decisions below concern existence at fixed $t$ over both original frames.

\subsection*{N3. Shortening and enumerating supports}
\st{N3.1. Reductions for existence}Let $f_j$ be generator column $j$, a linear form on $\F^K$. A mask has character $\sum_{j\in e}f_j$. Write $B_o=\{0\}\cup\{f_j:j\ne o\}\cup\{f_j+f_l:j<l,\ j,l\ne o\}$ at third order. A mark with $f_o\in B_o$ fails the two tests of Lemma~\ref{lem:marked}. We contract a constant input with the computational bra of its occupied bit. When two inputs have the same bit $b$, their magic factor is $i^b$, and we contract the pair with the stabilizer bra $(\bra{00}-i\bra{11})/\sqrt2$, which supplies $i^b$ in the conjugate amplitude. Opposite affine bits contribute a constant and permit the plus odd-parity Bell bra. These operations sum over all removed fibers even if the physical dimension falls. They preserve the surviving amplitudes up to one nonzero constant. A constant output or an output equal up to a constant to an input would equate its good coefficient, up to sign, with a required zero (the clean mask or the corresponding single fault). Thus a length-minimal witness for $d\ge2$ has distinct nonzero columns, which we call a simple support. Length-by-length exclusions use this reduction only after the shorter lengths have been covered.

Fix one input $j$ in the computational basis. The two contributions with its known magic factor are the half-sum and half-difference of $A(e)$ and $A(e+\{j\})$. For an input fault of weight $<d-1$ on the other sites both are zero. The good contributions add to $A(\{o\})\ne0$, so a successful half exists. If necessary translate by an occupied word with bit $j=1$ to exchange the halves. For $d\ge2$ this gives $n_{\min}(T,d)\ge n_{\min}(T,d-1)+1$ \cite{gaggioli2026limitsa}. A relation $f_j+f_a+f_b=0$ among three inputs creates an equal pair after fixing $j$. At order three, deleting that pair gives a second-order protocol on $t-3$ inputs. The computed absence of order two through eight inputs therefore permits removal of input triples at $t=10,11$. A triple containing the marked site is excluded directly by $A(\{o\})\ne0$. From $t=12$ onward we retain input-only triples. One cut and the order-two exclusion rule out order three for every $t\le9$.

\st{N3.2. Complete support census}We enumerate all possible supports up to coordinate permutation; we call such an exhaustive enumeration a census. Starting from the zero subspace, we generate self-orthogonal even spaces $H$ by adding an even coset in $H^\perp/H$, and a flag inside any target supplies its path through this construction. For each $H$ of dimension at least $d$ we enumerate the row-reduced subspaces of $(H^\perp\cap\mathbf1^\perp)/H$ and keep those with nondegenerate induced dot product. Their inverse images are exactly the even codes with hull $H$. Coordinate permutations can be tested by mapping a basis of generator-column types to independent types and checking the multiplicity of every type. An independent census instead grows the dual $D=C^\perp$ from $\langle\mathbf1\rangle$. All subcodes of an eligible $D$ inherit the applicable minimum weight (at least three for simplicity and four when all triples are excluded). Equivalently, dual words of weights one and two encode zero and repeated columns, and a dual word of weight three encodes a triple relation. After each extension the candidate primal space and its hull are computed. For $d=3$ the hull bound alone implies $N\ge6$, since both $C$ and $C^\perp$ contain $H$. The all-simple baseline below covers every remaining length through $N=13$. For a proposed next dual dimension $r$, distance at least three gives $2^r(N+1)\le2^N$ by disjoint radius-one balls. At distance four one may puncture a site, preserving dimension and leaving distance at least three, so $2^r N\le2^{N-1}$. These stopping tests and $K\ge d$ discard only impossible dimensions. The orbit tests first partition the candidates by simple invariants and delete a candidate only after finding an exact isomorphism. Both constructions therefore cover every support.

Let $b(C)$ be the number of $K$-element sets on which the columns are independent, and $\operatorname{Aut}(C)$ the group of coordinate permutations preserving $C$. Choosing and ordering an information set and its complement, then row-reducing, gives systematic matrices $[I_K\mid B]$. Each matrix has $|\operatorname{Aut}(C)|$ preimages. Its orbit therefore contributes
$$ \frac{K!(N-K)!\,b(C)}{|\operatorname{Aut}(C)|} $$
to the labelled systematic mass. Sorting the odd-weight rows of $B$, restoring their multinomial multiplicities and checking the Gram-kernel and column conditions counts the same quantity in a second way. Choosing ordered basis \emph{words} of equal weights and matching every coordinate tuple gives an alternative isomorphism test and explicit physical permutations.

\subsection*{N4. Exhaustive phase checks through twelve inputs}
\st{N4.1. Direct charts}On even $C$ the weight factor is $i^{|w|/2}$. We split the support variables into inner variables $y$ and two outer bits $z$. All Clifford phases are obtained by a shared inner polynomial $P(y)=\sum a_i y_i+2\sum q_{ij}y_i y_j$ with binary $a_i,q_{ij}$, a character $(-1)^{s_z\cdot y}$ and a constant $i^{c_z}$ on each face. The four $s_z$ have exclusive-or zero and $c_{11}-c_{10}-c_{01}+c_{00}$ is even. The cross terms and the outer controlled-$Z$ phase realize every such choice. For the physical word $w(y,z)$, set $F_z(c)=\sum_y(-1)^{c\cdot y}i^{|w(y,z)|/2+P(y)}$. The joint coefficient is $\widehat u(c,r)=\sum_z(-1)^{r\cdot z}i^{c_z}F_z(c+s_z)$. A physical translation $v\in C$ changes the weight exponent, up to its constant, by $-|w\cap v|$ modulo four. Translating an existing Clifford phase adds only a character and a constant. In a basis of inner physical rows $r_i$, the translation thus changes the low diagonal and quadratic bits by $|r_i\cap v|$ and $|r_i\cap r_j\cap v|$ modulo two. These changes are linear in $v$, so iterating a complement and all face characters and constants covers all equivalence classes.

In the first implementation the outer bits are two individual input coordinates. The clean mask, the two pivot singles and their pair are the four Walsh characters on these bits. Their vanishing forces each face center to vanish. For another input $j$, the equations for $j$ and its pairs with the two pivots force the four signed face entries to lie in the remaining full-parity character. Finite Walsh transforms on $y$ compute these entries with Gaussian integers, and the search then tests all remaining input pairs and the nonzero marked coefficient explicitly. Selecting pivot charts that avoid every allowed mark at least once covers all outputs.

The second direct implementation uses two disjoint \emph{pair parities}, $z_1=f_a+f_b$ and $z_2=f_c+f_j$, chosen independent. For a permissible additional input or zero character $g$, the equations for $f_a+g$ and $f_b+g$ agree or differ in sign between the $z_1$ halves. Taken together they force separate zeros on the two halves. The four protected labels $f_a+f_c,f_a+f_j,f_b+f_c,f_b+f_j$ form a translate of the span of the two pair parities. Walsh inversion forces a zero on each face at the inner character of $f_a+f_c$. The search joins compatible halves with the same polynomial constraints, then tests the entire fault list. At order two one outer bit suffices. These filters follow from sums or differences of required equations and preserve every solution.

\st{N4.2. Independent shortening and lifting}Fix a chosen input to zero as in N3.1. Write the fixed input last. The zero slice consists of $(w,0)$ with $w$ in an even linear space. The one slice consists of $(w+v,1)$ over that same space, with $v$ of odd weight. If the lower Clifford phase is $i^{p(w)}$, its counterpart has phase $i^{p(w)+a}(-1)^{\ell(w)}$ for arbitrary $a$ modulo four and an arbitrary binary linear form $\ell$. The new selector bit permits precisely a linear coefficient and all bilinear cross terms. The known weight factor and each physical fault sign are then evaluated on the actual upper word. Translating the half by a lower word extends to the parent. This exhausts the lifts of each surviving second-order half, also when one ideal slice is dark.

\st{N4.3. Coverage and checks}Table~\ref{tab:direct} summarizes the two independently generated support lists and their phase scans, none of which finds a witness. At ten and eleven inputs this table uses the permitted triple restriction. In separate searches retaining all input-only triples, the unmarked counts at the same lengths are 16 and 50. The count at twelve remains 121. At total lengths $N=6,7,8,9,10$ the all-simple census gives $0,1,2,2,4$ support orbits, respectively. At a length where all marks collide, no phase search is needed. Each inner block carries its own enumeration of face characters and phases, and the number of blocks depends on the chart.

\begin{table}[h]
\caption{Core order-three search. The last two columns use the method based on shortening (N4.2). Relative phases count physical upper-slice choices after finding a positive lower half.}
\label{tab:direct}
\centering
\begin{tabular}{rrrrrr}
\toprule
Inputs & Support orbits & Input-pivot blocks & Pair-parity blocks & Physical marks cut & Relative phases tested\\
\midrule
10&2&1,024&1,024&22&0\\
11&22&3,217,712&3,218,960&264&61,696\\
12&121&19,243,344&19,824,484&967&19,902,464\\
\bottomrule
\end{tabular}
\end{table}

At twelve inputs one shortening strategy grouped the marks into 500 permutation orbits. In 224, a pair already equalled the marked label. For the other 276 an explicit word-by-word, mark-preserving permutation established each reduction to one of 151 half problems, and all selected halves failed the order-two test. The other strategy used a fixed cut for each of 967 eligible physical markings. It found 19,568 positive halves, tried their relative phases as in Table~\ref{tab:direct}, and found no valid parent. The choice of cut explains how the two results coexist. The first implementation divided its search into 1,448 contiguous intervals, and the second direct search, including both orders and the positive control, into 807 intervals in 319 charts. A repeated computation reproduced all 807 direct and 1,265 shortening intervals. The positive controls with signed codes and with the Reed--Muller code are described in N6.

\subsection*{N5. Extending the calculation to thirteen and fourteen inputs}
\st{N5.1. A Gaussian face test}Order three forces the sum on each face obtained by fixing $p=0,1,2$ distinct input bits to specified values to be zero, by Fourier inversion on those bits. On simple support they are independent when $p=2$. Put $m=K-p$, $\pi=1+i$, and $s=\lceil m/2\rceil$. For the full generator $G$ with rows $r_i$, translation by $v=G^{\mathsf T}\tau$ changes low diagonal bit $i$ by $r_i\cdot v$, by N4.1, so the search takes one low diagonal from each coset of $\operatorname{im}(GG^{\mathsf T})$ in $\F^K$, or $2^{\dim H}$ choices. At fixed low diagonal we write the weighted function on the face, pointwise, as a known fourth root times $\prod_j(1-2u_j M_j(x))$, with binary unknowns $u_j$ and Boolean linear or quadratic monomials $M_j$; the known fourth root may vary with $x$. A high linear bit is a singleton sign and an off-diagonal bit is a quadratic sign. Setting the variables in a product of $a$ selected monomials to one fixes at most $2a$ more independent bits. An inconsistent restriction contributes zero, and otherwise the remaining affine sum has even physical weights and is Gaussian. By Lemma~\ref{lem:valuation} its $\pi$-valuation is then at least $\lceil(m-2a)/2\rceil$, since $v_\varpi(\pi)=2$, and multiplying by $(-2)^a$ gives $\pi$-valuation at least $s+a$. In particular products involving two or more unknowns vanish modulo $\pi^{s+2}$, and each single-unknown term is divisible by $\pi^{s+1}$. If the known face sum fails that divisibility, we reject the diagonal; otherwise we divide by $\pi^{s+1}$ and reduce modulo $\pi$. The resulting equation in the phase bits is affine linear over $\F$. Every true zero satisfies every such equation, and Gaussian elimination enumerates their common affine family. Projecting the family to the shared inner coefficients and restoring all permissible face characters and constants can only enlarge the remaining search space.

Let $D_F(J)$ be the sum of the known weighted phase on the face $F$ restricted to $x_j=1$ for $j\in J$, and set $D_F=D_F(\varnothing)$. At fixed low diagonals and with $s=\lceil m/2\rceil$, each surviving family satisfies
$$ D_F/\pi^{s+1}+\sum_{1\le |J|\le2}u_J(-2D_F(J))/\pi^{s+1}=0\pmod{\pi}. $$
The division is taken only after the constant divisibility check. A face specified by dependent physical coordinates is used with its actual rank. The polynomial may be restricted to an affine subspace because substitution of binary affine forms preserves the Clifford phase class.

\begin{figure}[h]
\centering
\includegraphics[width=0.6\textwidth]{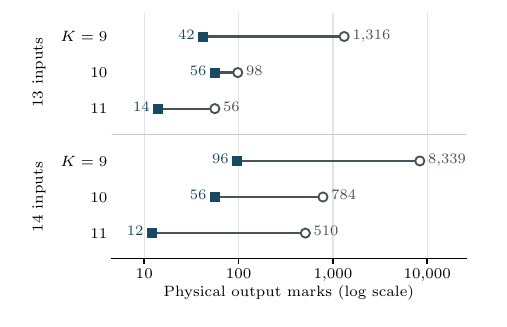}
\caption{Possible physical output sites at high normalized dimension $K\geq9$. Each line joins the number of marks that pass the label-collision test (open circle) and the number consistent with the simultaneous face congruences (filled square). Counts sum over unmarked support representatives. A surviving mark still requires a compatible phase and a nonzero good amplitude.}
\label{fig:marks}
\end{figure}

\st{N5.2. Mass and chart checks}A second labelled count at these lengths applies inclusion--exclusion to equal coordinates, with an extra distinguished coordinate fixed to zero. Each partition enforces the equalities within its blocks. Its sign and multiplicity are the partition-lattice M\"obius factor $\prod_B(-1)^{|B|-1}(|B|-1)!$ including the distinguished block. This factor follows from cancellation of the signs of permutations of any block of size at least two, grouped by cycles. Counting even subspaces with given dimension and hull in the constrained ambient space then recovers the mass of simple codes. In detail, the ambient alternating form splits into a radical of dimension $r$ and a symplectic quotient of dimension $2u$. After choosing a $j$-space in the radical and the projected subspace of dimension $K-j$ and hull $h-j$, there are $2^{(r-j)(K-j)}$ graphs lifting it. In a symplectic space one first chooses the radical of the projected subspace by successive independent orthogonal vectors and divides by the number of its ordered bases. Its orthogonal quotient is symplectic. Nondegenerate subspaces there are counted by the symplectic group order divided by the orders on the subspace and its orthogonal complement, because symplectic bases on the two pieces concatenate. This counts each labelled space once, and the result is compared with $\sum_C N!/|\operatorname{Aut}(C)|$ in each $(K,h)$.

To obtain the ambient parameters explicitly, fix to zero the block containing the distinguished coordinate. Let $e$ and $b$ count even and odd sizes among the other blocks. Their common bits have ambient dimension $D=e+b-[b>0]$, since even total weight imposes one parity equation on the $b$ odd blocks if any occur. The form pairs just the odd blocks. Its radical has dimension $r=e+[b>0\ \mathrm{and}\ b\ \mathrm{even}]$ and $2u=D-r$. Brackets denote indicator values.

We also obtained these subspace counts from an extension recurrence in the same ambient space. For an $l$-space with hull dimension $h$ and ambient-radical intersection dimension $j$, let $M=2^{D-l}$, $E=2^{D-l-h+j}$ and $L=2^{r-j}$. Among its cosets, $E$ are orthogonal to its hull, since just $h-j$ independent pairings survive. Of these $L$ meet the ambient radical, including the zero coset. Extending by a nonzero coset gives $(h+1,j+1)$ in $L-1$ ways, $(h+1,j)$ in $E-L$ ways and $(h-1,j)$ in $M-E$ ways. To see this, subtract a vector of a nondegenerate complement of the old hull to kill the new vector's pairings there. It then joins the radical or forms a nondegenerate pair with one old hull direction. Every new $(l+1)$-space has $2^{l+1}-1$ hyperplanes, giving the divisor at each step from the unique zero space. The partition sum of these counts contains neither orbit representatives nor automorphism orders. It provides an independent denominator for the orbit sum.

\begin{center}
\begin{tabular}{@{}lrrrrrrrrr@{}}
\toprule
&\multicolumn{8}{c}{Normalized dimension $K$}&\\
\cmidrule(lr){2-9}
Inputs &4&5&6&7&8&9&10&11&Total\\
\midrule
13 &0&3&19&238&93&114&7&4&478\\
14 &1&10&50&810&415&728&61&38&2,113\\
\bottomrule
\end{tabular}
\end{center}

The following table gives the physical marks before and after screening. Figure~\ref{fig:marks} resolves the marks by normalized dimension at $K\geq9$. The partition masses agree in every $(K,h)$ sector. A separate check reconstructed the projected phase families of the first program and verified every transfer of a mark. The two programs use different coordinates: the first fixes two input pivots, whereas the second uses pair parities or individual input coordinates. Both recovered the fifteen-input example at all sixteen marks and checked its protected amplitudes by direct projection. Table~\ref{tab:certcounts} gives their complete interval and block counts. At thirteen inputs the rank-eleven search of the second program used Gaussian sums over four slices on independently chosen coordinates.

\begin{center}
\begin{tabular}{lrr}
Noisy inputs & 13 & 14\\
\hline

Marks passing label collisions & 4\,163 & 18\,788\\
Marks after high-$K$ screen & 2\,805 & 9\,319\\
Phase assignments reaching final test & 29\,544 & 39\,840\\
Witnesses & 0 & 0\\
\end{tabular}
\end{center}
The high-$K$ screen applies at $K\geq9$. All collision-free marks at lower $K$ are included in the post-screen count. The last two rows use the charts of the dual method (N5.4).

\st{N5.3. Completing the fourteen-input exclusion}Write the inner and two outer parts of a character as $(c,r)$, where $r\in\F^2$. Let $B_o$ be all characters of clean, single and double input faults at the proposed mark. If $(c,r)\in B_o$ for every $r$, the four required amplitudes are the outer Walsh coefficients of the four entries $i^{c_z}F_z(s_z+c)$ of N4.1. Inversion forces every entry to vanish. For a fixed inner polynomial, collect the shifts $s_z$ satisfying these zero constraints for \emph{all} complete cosets. A possible good amplitude requires at least one shift on every face and at least one face with an allowed shift giving $F_z(s_z+f_{o,\mathrm{inner}})\ne0$. If either requirement fails, no choice of relative phases or compatible shifts can produce a witness. The argument uses only necessary equations and allows the shifts to vary independently.

The 2,397 completed intervals of the first program through $K=10$ account for 13,607,808 blocks and find no witness. The chart of the last $K=11$ family is as follows. In its zero-based order, words have even parity separately on sites $0$--$3$, $4$--$7$, $8$--$11$ and $12$--$14$. Sites $0$ through $11$ are equivalent legal marks. At site $0$, fixing pivots $12$ and $13$ fixes the last three-bit word. The four unshifted inner tables therefore differ only by constant phases. The protected characters contain 12 complete cosets of zeros at each tested mark. We apply the complete-coset test in two parametrizations. In the first, 56,008 of 262,144 marked blocks have nonempty shift sets on all four faces, and in the second the counts are 168,024 of 786,432. In neither parametrization does any block permit a nonzero marked entry, while the same test retains the known fifteen-input positive control in both. The complete phase search of the first program, including its rank-eleven check with four slices, covers 13,869,952 blocks across 2,401 intervals, and the full phase search of the second program finds no witness on the same support catalogue across 1,847 intervals and 10,240,912 blocks. The complete-coset test gives a further, separate check of the uppermost sector.

\st{N5.4. Independent checks of the physical domain and phase cover}
An independent third search, which we call the dual method, does not take its generators from the hull catalogue used by the two programs above. It builds its own catalogue by growing the dual code as in N3.2, and the two catalogues are matched only after the search (N7). At the target lengths the hull bound requires $K\le11$. Indeed $N-K\ge3$, and for odd $N$ the odd all-ones word lies in the dual outside the even hull, giving $N-K\ge4$. To show that two catalogues are equivalent, it suffices to give a bijection of their entries and, for each matched pair, a coordinate permutation taking a full-rank generator into the target row space of the same rank. Inclusion then gives equality. Summing $N!/|\operatorname{Aut}(C)|$ in each $(K,\dim H)$ sector checks the physical labelled count. A legal mark can be represented by another site if an explicit automorphism carries one to the other. The coordinate permutation then carries each fault and the nonzero output test with it.

More generally, let $s+D\subset B_o$ be an affine set of protected characters. On a face with fixed values of a basis of $D$, the signed sum of $(-1)^{s\cdot x}u(x)$ is a Walsh average of the coefficients on $s+D$. All of those coefficients vanish. Thus N5.1 applies also to these faces, including affine planes and linear spaces of dimension three contained in the protected set. A nonempty intersection with a chosen sign monomial still fixes at most two further independent bits. The same divisibility bound gives binary affine equations for the unknown signs. For fixed diagonal and new basis vectors $v_i$, evaluation of the Clifford exponent $P$ gives its new diagonal from $P(v_i)$ modulo two and its new pair coefficient from
$$ [P(v_i+v_j)-P(v_i)-P(v_j)]/2\bmod2 . $$
The numerator is even. At fixed low diagonal these coefficients are affine functions of the sign variables. Projecting a representative and every homogeneous direction therefore gives the full affine image. The translations and shift compatibility of N4.1 then cover every remaining phase.

The dual method chooses two input sites as pivots. The single fault at another input and its two pairs with the pivots impose three Walsh zeros on the four signed slice contributions. Only the parity character of both pivots can remain. After multiplying by that character the four values must agree. Grouping slice entries by weighted sums of these values is a necessary equality test, even when the sums are reduced modulo an integer. A collision only sends extra entries to the final test. Where each slice has a fixed marked contribution and their signed sum vanishes, the group cannot give a good output. For every surviving compatible assignment the final test checks the original protected characters and the marked coefficient in exact Gaussian arithmetic.

The catalogue comparison checked all 478 and 2,113 permutations and every automorphism order. The sector masses agree in all 12 and 14 sectors, respectively. A Fourier-difference implementation checked all 35,872 mark/diagonal systems using physical faces, adding further flats when needed to determine the stored solution space. It recovered all 203 surviving sign families. A separate check of the charts covered all their projected images. The 1,006 and 3,861 target charts cover every allowed mark and phase after these reductions. The joins sent 29,544 and 39,840 candidate assignments, respectively, to the final exact test. None passed. Table~\ref{tab:certcounts} gives all block and interval totals.

The four-slice implementation additionally groups pair equations from characters differing by one outer bit. Adding and subtracting them forces the corresponding contributions to cancel separately in each outer half. A weighted sum of such required equalities is still necessary after modular reduction. For two shift sets with indicator functions $a,b$, the attainable differences $d$ have multiplicity $\sum_x a(x)b(x+d)$. Walsh transformation turns this into pointwise multiplication, by character orthogonality. Thus a convolution test drops only unattainable differences. With inner length $L\le512$ the unnormalized inverse is bounded by $L^3<2^{31}$. The dual method instead tests compatible triples of shifts directly. Every real or imaginary part in its final sums has absolute value at most $2^{11}=2048$, so these sums are evaluated exactly in integer arithmetic. A modular profile match is always followed by the compatibility and exact amplitude tests whenever a good mark remains possible.

The controls in N7 include the fifteen-input example after site permutations and a row-basis change. At $K=9,10,11$ one prescribed block per padded witness recovered its specified shifts and phases, checked on physical words. The negative decisions use every target interval. The dual method retains all input-only triples at shorter lengths, giving a base through twelve independently of the order-two classification.

\subsection*{N6. Attainment and additional checks}
\st{N6.1. Fifteen-input upper bound}Index the $16$ sites by $p\in\F^4$ and take $C$ to be all truth tables of affine functions $w_p=b+a\cdot p$. Choose any marked point $o$. Products of two affine functions have even sum on four binary variables, so this five-dimensional support equals its hull. The $32$ tables have weights $0,8,16$ and their magic phases are all one. The stabilizer sign $(-1)^{w_o}$ makes the Walsh sum equal to $32$ exactly at the character $f_o=(1,o)$, and zero elsewhere. Other single columns are different and the sum of two columns has first bit zero. Hence no protected input mask has character $f_o$, and the good amplitude is nonzero. This is the fifteen-input Reed--Muller construction \cite{bravyi2005universal,gaggioli2026limitsa}. By Lemma~\ref{lem:marked} the signed state gives an implementable postselected branch. A harmful triple is $\{a,b,a+b\}$ in the translated set of $15$ nonzero input labels in $\F^4$. Each pair determines its third point and each triple is counted three times. There are $\binom{15}{2}/3=35$ such triples. For a single or distinct pair the good coefficient also vanishes, since their character is nonzero. Thus these faults are rejected and the example has exact order three. For one signed input-code syndrome the clean probability is $2^{-15-5}32^2=2^{-10}$. The ten independent diagonal checks of the punctured affine support distinguish $2^{10}$ cosets. Correcting their outcomes as in N8.2 gives unit clean acceptance.

\st{N6.2. Undoing parity projection}An even successful half with support $C$ can have an odd partner on $v+C$, with $v$ odd, as in N4.2 without the new input. A stabilizer Pauli exchanges the halves because support translations are transitive. All relative Clifford phases are $i^a(-1)^{\ell(w)}$. The odd magic-weighted table equals the even table times $\omega^{|v|}i^{-|w\cap v|+a}(-1)^{\ell(w)}$ at the translated word. The even and odd sums belong to $\mathbb Q(i)$ and $\omega\mathbb Q(i)$, respectively, whose intersection is zero. Each half must have every required zero. The odd marked amplitude is allowed to vanish. All odd cosets and relative phases are tested. The ten-input enumeration includes the normalized nine-input witness with one fixed input as an additional starting point, and tests all odd extensions of this starting point as well. A zero column fixes that input on the even half, so this accounts for every such parent. An equal input pair would reduce to an excluded eight-input code.

For the physical equivalence relation, trace out the mark and compare the input projector including its signs. A permutation and the allowed input $W$ gates act on its magic-weighted Gram matrix by permuting and translating the two word indices. The entire Gram matrix determines the projector up to its fixed trace. Alternatively, we extract the signed input Pauli stabilizers by matching the phase difference under each possible word translation with a linear sign. Sitewise $W$ swaps $X,Y$ and changes the sign of $Z$. Exhausting permutations and $W$ masks on the full signed groups thus supplies a second complete comparison. The Clifford and conjugation conventions on reference halves identify the same physical equivalence relation.

\st{N6.3. Signed input-code counts}Through eight inputs both classifications are empty. At nine inputs the unique class is the published signed code, whose original $X$-rank is six \cite{gaggioli2026limitsa}. Its clean code-projection probability is $1/128$, all single faults are harmless and all 36 pairs are harmful. Reference~\cite{gaggioli2026limitsa}, Sec.~S4, already identified 96 equivalent instances through $X$-rank six at nine inputs. Our classification also covers ranks seven and eight, which were left open there. At ten inputs the respective counts at original $X$-ranks $3,4,5,6,7$ are $1,2,3,1,2$. All other ranks are empty. Three of the nine classes contain an independent stabilizer input. The raw solutions of the order-two phase search and the physical code classes count different objects. Both implementations identified the same complete signed groups after undoing parity projection.
\st{N6.4. Cross-check by physical input dimension}Fixing one input label $F$ reduces the support coordinates by one and the protected order by at most one. After restricting the other labels modulo $F$, let $O$ be the singletons and $M$ the doubled classes. The parent is simple, so each quotient class contains at most two labels. Its input count is $1+|O|+2|M|$. The two magic factors of a doubled class combine to a Clifford phase, but a single fault on it still imposes a sign test. Rebuilding the second half requires the choice of which lift of each singleton was present, both lifts of every doubleton, the logical form on the second half, a relative phase and all cross characters. The argument of N4.2 proves that these choices exhaust the phases. A successful parent may receive its clean amplitude from either half.

For a normalized even support, puncturing the marked site is injective because a word supported there would have odd weight. Hence the input labels span $K$ dimensions. The output bit supplies a nonzero linear form on these variables for every legal mark. Summing separately at the two values of this form yields the two logical components in the input-label formulation, with the logical Clifford frame of Lemma~\ref{lem:marked}. Thus an exclusion in that formulation at original $k$ applies at $k=K$ for this representative. The inequalities for an original protocol before projection still use its own $k$ (N2).

Two independent lifts from six-dimensional halves excluded original $k=7$ at $t\le14$, and two from seven-dimensional halves excluded $k=8$ over the same range. The former catalogue has 797 joint half orbits, 436 of full rank. The latter has 8,248, of which 2,244 are full rank. The rank-eight experiment also matches the known signed nine-input code and recovers the Reed--Muller parent in an enlarged coordinate system. Its physical support dimension remains five. Combining these results, a separate check at low dimension, the inequality $K\le k$, and a direct check at $K=9$ excludes original $k=9$ through fourteen inputs. The direct input-label lifts end at $k=8$. The additional high-dimensional searches use the marked Choi state. At thirteen inputs its complementary rank-eleven implementation tested 167,772,160 quadratics in 640 independent parts and found no witness. At fourteen inputs the rank-ten and rank-eleven phase search covered 5,308,416 blocks in 44 parts. Physical-word reconstruction checked the face congruences and the changes of coordinates. The higher-dimensional input-label check combines those results with the lower-rank input-label scans and the first census of N3.2 through twelve inputs. Its fourteen-input face test uses the valuation condition of N5.1 with independently computed equations.

\subsection*{N7. Independent implementations and checks}
The cubic exclusions at thirteen and fourteen inputs rest on three phase searches. Two of them take their generators from the hull catalogue of the shorter-input census and construct their face equations and charts separately. The same implementation of Gaussian sums over four slices serves the second of these programs at thirteen inputs and the first at fourteen, and N5.3 reuses the lower-rank intervals of the first program and one complete-coset test in two parametrizations.

The third search, the dual method of N5.4, shares with the independent short-input census of N3.2 only the generation of dual codes, the basic binary routines with the baseline charts, and the short scans with one low-rank comparison. Its target search, face equations, division into intervals, transfers of marks and mass recurrence are separate and use its own catalogue and intervals, which are matched to the hull catalogue only after the search. The input-label checks of N6 use the shorter-length decisions at higher dimension.

\begin{table}[h]
\centering
\caption{Complete target searches. An interval is a half-open, contiguous range of shared inner polynomials. A block is an inner block of a chart, which carries its own enumeration of face characters and phases, so the work per block differs between charts. None of the six searches found a witness.}
\label{tab:certcounts}
\begin{tabular}{@{}lrrrr@{}}
\toprule
&\multicolumn{2}{c}{13 inputs}&\multicolumn{2}{c}{14 inputs}\\
\cmidrule(lr){2-3}\cmidrule(l){4-5}
&Intervals&Blocks&Intervals&Blocks\\
\midrule
Hull catalogue, first program &891&18,473,712&2,401&13,869,952\\
Hull catalogue, second program &621&3,588,336&1,847&10,240,912\\
Dual method &2,097&39,309,264&4,023&18,512,032\\
\bottomrule
\end{tabular}
\end{table}

We compare the three searches as follows. The physical site permutations of the dual method match each entry of the hull catalogue exactly once, by equality of row spaces, and the matched automorphism orders and sector masses agree with the hull census. Permutations of the mark transport the fault tests, separate checks of the faces and charts verify the affine sign spaces and their projections, and in every chart the completed intervals tile the planned range. For each interval we record its endpoints, the number of completed blocks, the final candidates and the solutions found.

Positive controls test the same programs on cases with a known answer. Both short-input methods recover the Reed--Muller code directly and by shortening, and both hull programs verify its physical amplitudes at all sixteen marks. The dual method searches 64 inner blocks on a permuted copy of the Reed--Muller code in changed coordinates, and at $K=9,10,11$ it checks family membership and searches one prescribed inner block of each rank, including the compatible shifts and phases. A direct implementation of the tests, which sums over codewords, reproduces the complete set of $1{,}514{,}185$ solutions that the dual method finds in these positive controls, and neither implementation finds a solution in a sample of 102 target blocks. Running the dual method again independently reproduced all 6,120 of its target intervals in Table~\ref{tab:certcounts}, and a separately compiled hull program reproduced the maximal-rank fourteen-input exclusion and its positive control in both parametrizations of N5.3. The records, the programs and the instructions for these checks are in the companion archive \path{order3-evidence.zip}.

\subsection*{N8. Higher orders of suppression}
We use the same per-attempt input count and the same ideal operations as in N1. In the even linear representation of Lemma~\ref{lem:parity}, let $\zeta=f_o$ be the marked column and $B_j$ the sums of at most $j$ input columns. The protected Fourier coefficients $\widehat u(s)$ vanish on $B_{d-1}$, while $\widehat u(\zeta)\ne0$. Thus every input representation of $\zeta$ costs at least $d$ sites.

\st{N8.1. A length bound for every order}For $d\ge2$ we have
$$
 n_{\min}(T,d)\ge 3d-2,\qquad n_{\min}(T,d)\ge 3d-1\quad(d\ {\rm even}).
$$
To see this, let $H=C\cap C^\perp$ be the hull and $h=\dim H$. By Lemma~\ref{lem:hull}, $h\ge d$. We regard each column as a linear form on the support $C$. If $h$ forms have restrictions forming a basis of $H^*$, their common kernel in $C$ is a complement of $H$. Its dot product is nondegenerate, since a vector in its radical would be orthogonal to all of $C$ and belong to $H$. Lemma~\ref{lem:valuation} makes the overlap on that kernel nonzero, including after multiplication by any sign character. Let $\Lambda$ be the span of the chosen forms. With the unnormalized transform of N1, character orthogonality gives
$$
 \frac{1}{|\Lambda|}\sum_{\ell\in\Lambda}\widehat u(s+\ell)
 =\sum_{x\in\Lambda^\perp}u(x)(-1)^{s\cdot x}.
$$
The right side is the nonzero signed overlap on the common kernel. Thus every translate $s+\Lambda$ contains a nonzero coefficient.

Call a set $W$ of input sites a relation if its columns sum to zero. Write $w=|W|$ and $r$ for the rank of its coordinate forms restricted to $H$. Choose $r$ independent restrictions from $W$ and complete them to a basis of $H^*$ with $h-r$ input sites. Such a completion exists because the inputs separate $H$, as in N2. A subset of $W$ and its complement in $W$ give the same column sum. Thus the whole span of the chosen forms can be represented at cost at most $h-r+\lfloor w/2\rfloor$. The nonzero coefficient in this span lies outside $B_{d-1}$, so
$$ r\le h-d+\lfloor w/2\rfloor. $$

Let $H_0=\{v\in H:v_o=0\}$. It has dimension at least $h-1\ge1$. Choose a maximum-weight word of $H_0$ and use $W$ for its support. It is an input-only relation since $H\subset C^\perp$. Restriction to $W$ is injective on $H_0$, since a nonzero word disjoint from $W$ could be added to increase the weight. Hence $r\ge h-1$ and $w\ge2d-2$. The all-ones word belongs to $C^\perp$ by evenness. Adding it to the chosen word gives a relation containing $o$ and exactly $t-w$ inputs. These represent $\zeta$, so $t-w\ge d$. Adding the two inequalities proves the first bound.

If $t=3d-2$, then $w=2d-2$, $t-w=d$ and $r=h-1$. Restriction to $W$ has a one-dimensional kernel on $H$. Its nonzero word has marked bit one by injectivity on $H_0$. As a dual relation it must contain at least $d$ inputs, and only $d$ sites outside $W$ are available. Its total weight is $d+1$. Every word in $H\subset C$ is even, excluding this equality for even $d$.

\st{A parity refinement}For an input relation of \emph{positive even} weight $w$, let $r_{\rm ev}$ be the rank on $H$ of the column sums of its even subsets. Then $r_{\rm ev}\le h-d+w/2-1$. To prove it, we choose $r_{\rm ev}$ even-subset sums independent on $H$, complete the restrictions with $h-r_{\rm ev}$ input sites, and translate their span by the sum of a subset of $W$ of parity opposite to $w/2$. Every resulting label on $W$ has that parity, as does its complement, so one representative costs at most $w/2-1$. The translated-span argument now gives the inequality. Positive weight guarantees a subset of the required parity exists. At $w=0$ the required parity class is empty. For the verified ten-input branch with $h=d=2$, substituting the zero word would give $0\le-1$.

\st{N8.2. Finite exclusions and constructions}The separate higher-order census reports exclusions through $18,22,24$ inputs at orders four, five and six. Its terminal pools contain $2{,}660$, $103{,}810$ and $2{,}874$ marked candidates. Gaussian phase equations exclude the first and third pools, and all but one candidate in the middle pool. A recomputation regenerates the marked supports and checks every remaining phase at $16$--$18$ inputs for order four, $20$--$22$ for order five, and $24$ for order six. At each order, one-input shortening and the preceding lower bound cover the smaller lengths. The recomputation also checks labelled masses and recovers the nine-, fifteen- and 43-input positive controls. Its records and programs are in the companion archive \path{higher-order-evidence.zip}, and the programs can also regenerate every hull from the zero space. The cubic theorem and shortening alone give $16,17,18$.

\st{Fourth-order exclusion at 19 inputs}A further search raises the fourth-order lower bound to $20$. For a four-input parity relation, contraction gives a clean-accepting cubic child on fifteen inputs. The argument uses the shorter-length classification of normalized, complementary-invariant support directions. An odd-plane count on the Reed--Muller child then forces the output to be represented by three inputs, contradicting order four. Without a four-site relation, $49{,}419{,}676$ quotient directions give $3{,}504$ marked support classes. Exact phase constraints leave three supports, each with two complementary sectors. All six physical Boolean systems have machine-checked unsatisfiability proofs. We provide the decision, its shorter-length premises and these proofs.

For the exceptional mark at $22$ inputs, the $23$ frequencies outside the protected set have distinct unordered pair sums. At each nonzero pair sum, Fourier transforming $|u|^2=1$ gives twice the real inner product of just that pair of amplitudes. Hence at most two are occupied. One must be the mark. After removing its sign character and setting $u(0)=1$, the remaining phase is constant on the two halves of one binary parity. Its value on the other half is a fourth root of unity, so it is a Clifford phase. Yet three physical rows, given by the integer masks $2040,14580,137799$, overlap in precisely one site. In the exponent $|G^{\mathsf T}x|/2$ modulo four their cubic coefficient is twice this overlap. A Clifford phase has zero cubic coefficient. This excludes every choice. A direct computation on the full marked generator checks both the pair sums and this overlap, and a separate check covered six terminal candidates per order, this exceptional mark, and the four- and six-site rank tables.

\st{The 35-input projection}We measure the 34 signed checks of the supplied protocol, keep their joint $+1$ outcome, and decode its logical $X,Z$ to the single-qubit $X,Z$. The construction retains the nine-input seed and thirteen sites of each of two 17-site verification blocks. On each block we remove sites $0,2,4,5$ in zero-based order and change the Clifford phase as specified in the protocol. The columns and polynomial of its port realization use the same input order. Bell contraction transposes the prepared port ket, whose phase is $i^q$, into an input bra, so the corresponding input-code ket has phase $i^{-q}$.

For the port description let $u\in\F^{16}$, $y_j(u)=f_j\cdot u$ and $b(u)=\zeta\cdot u$, so that $y$ is the 35-bit input word and $b$ is its logical bit. On the $2^{15}$ words at fixed $b$, the logical ket has amplitudes $2^{-15/2}i^{-q(u)}$, where $q$ is the linear and controlled-$Z$ phase polynomial of the protocol. For flips on the set $E$, let $s=\sum_{j\in E}f_j$. Contracting the noisy inputs with the logical kets and the target bra gives the good and bad sums
$$
 A_+(s)=\sum_{u\in\F^{16}}
 i^{q(u)+(|y(u)|-b(u))/2}(-1)^{s\cdot u},\qquad A_-(s)=A_+(s+\zeta).
$$
The joint probabilities are $2^{-51}|A_\pm(s)|^2$ by the input, logical-ket and output normalizations. At $s=0$, $A_+=-4096-4096i$ and $A_-=0$, giving clean acceptance $2^{-26}$. All $7{,}176$ masks below weight four have $A_-=0$. Of the $\binom{35}{4}=52{,}360$ four-flip masks, $980$ have $A_-\ne0$. One example is $\{0,1,9,22\}$, with $A_+=0$ and $A_-=-4096+4096i$. Weighting those masks by their joint bad probabilities gives conditional infidelity $(607/2)x^4+O(x^5)$ at independent input flip rate $x$.

\st{Accepting the diagonal syndromes}The probabilities in Table~\ref{tab:higher} refer to one signed code syndrome. In the 35-input projector, 19 independent diagonal checks have binary masks forming the rows of $H$. We measure them first, record their syndrome $r$ (bit one denotes a negative outcome), solve $Hv=r$ over $\F$, and apply $W=(X+Y)/\sqrt2$ at the sites in $v$; we then measure the remaining 15 signed checks and retain their joint $+1$ outcome.

Let $Q_r$ project onto the diagonal syndrome and $B$ denote the original signed projection followed by decoding, so $BQ_0=B$. As $WZW^\dagger=-Z$, the product $W^v$ obeys $W^v Q_r=Q_0W^v$. On the noisy product ket $\ket{\psi_e}=Z^e\ket T^{\otimes t}$ it has eigenvalue $(-1)^{e\cdot v}$. The unnormalized decoded vector for outcome $r$ is therefore
$$ B W^v Q_r\ket{\psi_e}=(-1)^{e\cdot v}B\ket{\psi_e}. $$
Summing the $2^{19}$ distinct records multiplies both accepted bad mass and total acceptance for every mask by $2^{19}$. Clean acceptance is $2^{19}2^{-26}=1/128$, with the same conditional output at each flip rate. At zero noise this feedback rule consumes a mean of $35\times128=4{,}480$ inputs per accepted output.

\st{Ordinary code distance}The input code has ordinary Pauli distance five. Among Paulis of weight at most two, any pair with the same check syndrome has the same commutation signs with both logical generators. Every Pauli of weight at most four splits into two such factors. Their product therefore either has nonzero syndrome or acts trivially on the code. The weight-five operator $Z_9Z_{10}Z_{13}Z_{14}Z_{30}$ is logical. The fourth-order distillation test includes amplitudes entering the syndrome from outside the code. We also verify an obstruction to equivalence to a Calderbank--Shor--Steane code under local Cliffords and permutations. In such a basis the projection onto the pure-$X$ component preserves the stabilizer space. In the given basis each site's conjugated projection would have trace one. Orthogonality to the normalizer imposes binary linear equations on its entries, ten of which sum to $0=1$.

\st{Two-block constructions}We start from an even witness of exact order $a$ with marked bit $b$. Let $V$ be a self-orthogonal binary code of odd length $m$ and dimension $(m-1)/2$. Then $V^\perp=V+\langle\mathbf1\rangle$ and the odd coset has minimum weight $\delta=\min_{v\in V}|\mathbf1+v|$. We keep the old inputs, adjoin $v+b\mathbf1$ and $v+b'\mathbf1$ as two new input blocks, and mark $b'$, with $v\in V$ and $b'$ free. Puncturing the old mark is injective by evenness. The old inputs determine the old message, and the two new blocks then determine $v,b'$. The change in total weight including the mark is
$$ 2|v|+(m-1)b+(m+1)b'-2(b+b')|v|. $$
Modulo four, $|v|$ has even linear coefficients and vanishing quadratic coefficients in a row basis of $V$, by self-orthogonality. The displayed change therefore gives a diagonal Clifford phase in powers of $\omega$, which we cancel before multiplying by $(-1)^{b+b'}$.

Let $e$ be the old fault mask and $u_1,u_2$ the two new masks. In channel $c$ ($0$ bad, $1$ good), summing over $b'$ and $v$ requires $|u_2|\equiv1+c\pmod2$ and $u_1+u_2\in V^\perp$. The surviving amplitude is $2|V|$ times the old one with its output character shifted by $(1+|u_1|)\zeta$. The clean good amplitude survives. In the bad channel $|u_2|$ is odd. If $|u_1|$ is even, at least $\delta$ faults are needed and a minimum odd word in the second block attains this with no old faults. If $|u_1|$ is odd, one needs at least one fault in each block and $a$ old faults. Identical single-site masks in the two blocks and a first harmful old mask attain this cost. The new order is exactly $\min(\delta,a+2)$.

The $17$- and $23$-site check codes we use have $\delta=5$ and $7$. Applying the first to the nine-input seed gives the unshortened $43$-input parent. It has $612$ harmful four-flip masks and clean acceptance $2^{-32}$ for one syndrome. The grouped deletions below shorten this parent and the subsequent $23$-site check. Applying the $17$-site code to the fifteen-input Reed--Muller seed gives the $49$-input branch. For each signed projection in Table~\ref{tab:higher}, N1 gives $P_0=2^{-t-K}|\widehat u(\zeta)|^2$, where $t$ is the input count and $K$ the dimension of the marked support. The table counts each input mask once.

\st{Grouped deletion and the 77-input branch}Let four inputs have the distinct labels $P=\{p,p+u,p+v,p+u+v\}$. Their sum is zero, so removing them preserves even weight. On message $x$, put $w_P(x)=\sum_{f\in P}(x\cdot f)$, interpreting each bit as an integer. An $S=\operatorname{diag}(1,i)$ gate applied to the parity $x\cdot p$ during preparation multiplies the weighted phase by $H(x)=i^{x\cdot p-w_P(x)/2}$. With $\chi_f(x)=(-1)^{x\cdot f}$ one has the signed identity
$$
 4H=(1-i)\big[2+i(-\chi_p+\chi_{p+u}+\chi_{p+v}+\chi_{p+u+v})\big].
$$
When $x\cdot u=x\cdot v=0$, all four bits equal $x\cdot p$, and the signed character sum in parentheses is $2\chi_p$. Otherwise the weight is two and that sum is $-2\chi_p$. Substitution of $x\cdot p=0,1$ proves the identity. Multiplying by the old weighted phase and transforming gives a linear combination of the old amplitude at $s$ and its four shifts $s+f$, with the displayed signs. Disjoint deletions multiply in the message variable. Contributions to a common frequency must be added before testing for zero.

In the two copies of the $17$-site check, the position pairs $(0,2)$ and $(4,5)$ give two disjoint four-input planes. Their removal leaves $26$ new inputs. In the two copies of the $23$-site check, the pair $(0,1)$ gives a third plane, leaving $42$. Coordinates in each block start at zero. The nine-input seed therefore gives $9+26=35$ and then $35+42=77$ inputs. The ordered columns, marked label and Clifford phases for the final branch are given in the supplied protocol.

For this rank-$28$ marked support the clean bad sum vanishes and the clean good sum is $-2^{24}$. The N1 normalization gives $P_0=2^{-77-28}2^{48}=2^{-57}$ for the specified input-code projection. Of the $21{,}187{,}244$ masks with at most five flips, $3{,}695$ can be accepted, all with the correct output. Exactly $27{,}748$ of the $\binom{77}{6}=237{,}093{,}780$ six-flip masks are harmful. The mask $\{0,1,9,22,35,56\}$ has bad sum $2^{24}i$ and good sum zero. These counts agree between direct enumeration of the input masks and a dual weight enumerator. A third calculation contracts the two blocks at their common message bit and counts subsets by weight and syndrome.

Wills, Jain and Singh's Table~2 gives single-$T$ entries of $52$ and $48$ inputs at order four and $53$ and $49$ at order five in their generalized triorthogonal classification \cite{wills2026classification}. Their Table~2 lists the undominated choices at fixed output when comparing input count, distance and space footprint. The $35$-input projection uses thirteen fewer copies per attempt than their shortest tabulated fourth-order entry. The $49$-input construction matches their shorter fifth-order entry.

\begin{table}[ht]
\centering
\caption{Input bounds and checks of their upper endpoints. Each mask is a subset of the noisy inputs. A mask is harmful when the accepted output has a nonzero component orthogonal to the target. $P_0$ is the clean acceptance of one code-syndrome branch. The left endpoints come from the finite searches of N8.2, including the exclusion at 19 inputs, and each upper endpoint is checked by exact computation.}
\label{tab:higher}
\begin{tabular}{@{}crrrrrr@{}}
\toprule
Order & Input range & Seed and new sites & Masks below order & Harmful below & Harmful at order & $P_0$\\
\midrule
$4$ & $20$--$35$ & $9+2(13)$ & $7{,}176$ & $0$ & $980$ & $2^{-26}$\\
$5$ & $23$--$49$ & $15+2(17)$ & $231{,}526$ & $0$ & $1{,}411$ & $2^{-35}$\\
$6$ & $25$--$77$ & $35+2(21)$ & $21{,}187{,}244$ & $0$ & $27{,}748$ & $2^{-57}$\\
\bottomrule
\end{tabular}
\end{table}

\st{Bounds within two restricted families}For a branch with positive clean acceptance, suppose the nonzero Fourier coefficients occupy an entire affine space. Such a branch needs at least $49$ inputs at order five and at least $64$ at order six. A single-frequency $49$-input protocol attains the fifth-order bound. The $77$-input protocol has $5{,}590$ occupied frequencies.

For serial checks coupled to the seed only through its old output, write the two port bits as $a\cdot y$ and $a\cdot y+z$, with $z$ a free bit. Each fresh pair has bits $g_j\cdot y$ and $g_j\cdot y+z$ in either order. The checker may carry any Clifford phase on $(y,z)$. Within this family, strictly raising the order to at least four, five or six requires at least $26$, $34$ or $42$ added inputs, respectively. For chains starting with seeds of order at most three, the sharp total costs at orders five and six are $49$ and $77$. Table~\ref{tab:higher} refers to the unrestricted model. We provide the derivation, the integer checks and the positive controls for these two families.

\st{N8.3. A linear family}Write $F=\mathbb F_{64^2}$ and $\operatorname{Tr}$ for its absolute trace to $\F$. We use the cubic trace form of Eq.~(36) in Sec.~7.1 of Ref.~\cite{sanjose2026asymptotically}. Its Corollary~7.7 corrects a growing block at fixed sufficiently small noise and bounds the input cost per returned state. Here the finite-length guarantee specifies one designated output and a budget for each prescribed order. For this field an explicit list of $43$ binary linear forms $\ell_j$ on $F$ satisfies
$$ \sum_{j=1}^{43}\ell_j(x)\ell_j(y)\ell_j(z)=
   \operatorname{Tr}\!\left(xyz(x+y+z)\right). $$
We provide the field polynomial, basis and forms of the local encoder. Equality on the $364$ unordered basis triples, including repetitions, verifies this symmetric trilinear identity. For coefficient $\gamma\ne0$, replacing each argument by $\alpha$ times itself, with $\alpha^4=\gamma$, multiplies the expression inside the trace by $\gamma$. A zero coefficient uses no sites.

Choose distinct rational places $P_\infty,P_0,P_1,\ldots,P_n$ on a curve over $F$ of genus $g$. Put $D=LP_\infty$ and let $\mathcal L(D)$ denote functions with poles bounded by $D$. If $n>4L$, evaluation at the $n$ input places is injective on $\mathcal L(4D)$ by the zero count. Evaluation at $P_0$ is therefore a linear combination of the input evaluations, with coefficients $\gamma_i$. Choose $\beta$ of trace one. We use functions $f\in\mathcal L(D)$ with $f(P_0)=b\beta$, $b\in\F$, encode $f(P_i)$ with the forms for $\gamma_i$, and keep $b$ as the mark; the image is a binary linear support. When we apply interpolation to $f_1f_2f_3(f_1+f_2+f_3)\in\mathcal L(4D)$ and take the trace, the mark contributes $b_1b_2b_3$ because $\operatorname{Tr}(\beta^4)=1$. All triple overlaps of the full binary words are even. Repetitions give even pairs and even weights. Expanding the bit parities modulo eight shows that the weight has even linear, four-divisible quadratic and zero higher coefficients. Its magic phase can be canceled by a Clifford phase, leaving the marked sign character. The constant function $\beta$ ensures a nonzero mark and the clean good coefficient survives.

Suppose faults meet a set $J$ of at most $L-2g$ places. The divisors $D-\sum_{i\in J}P_i$ and $D-\sum_{i\in J}P_i-P_0$ both have degree at least $2g-1$. Riemann--Roch gives a dimension difference of one, hence there is a function vanishing at those places with value $\beta$ at $P_0$. Its binary word has mark one and is zero at every faulty input. The fault label cannot equal $\zeta$. This gives order at least $L-2g+1$ against arbitrary binary input masks.

For $q=64$, the second Garc\'ia--Stichtenoth tower \cite{garcia1996asymptotic} over $\mathbb F_{q^2}$ has $[F_i:F_1]=q^{i-1}$, at least $(q-1)q^i+1$ rational places, and genus at most $q^i$ (see also Sec.~2.2 of Ref.~\cite{guo2026explicit}). In $F_{i+1}/F_i$, translating the root of $y^q+y=x^q/(x^{q-1}+1)$ by $\mathbb F_q$ gives the full group of order $q$. For $0\le j<6$ its subgroup of size $s=q/2^j$ has a fixed field with at least $(q-1)M+1$ rational places and genus at most $M$, where $M=q^i2^j$. Indeed, at most $s$ rational places lie over each one below, and Hurwitz gives $g-1\le(g_{i+1}-1)/s<M$. These $M$ cover all powers of two from $64$ onward.

For $4d\le q^2+2$, we use the projective line, $L=d-1$ and $n=4L+1$, and at least $n+2$ places are available including the pole and the mark. Otherwise we choose the least eligible $M$ with $(q-9)M\ge4d-2$. The threshold exceeds $64$, so $M<2(4d-2)/(q-9)$, and we take $L=d+2M-1$ and $n=4L+1$. The inequality $n+2\le(q-1)M+1$ supplies the required places. In both regimes the distance bound gives order at least $d$. The number of noisy inputs is at most $43n$, hence
$$ n_{\min}(T,d)<\frac{4(64+7)43}{64-9}\,d=\frac{12212}{55}\,d<223d\qquad(d\ge1). $$
We verify the finite constructions, the local trace identity and the exceptional mark of N8.2 by exact computation.

\subsection*{N9. The positive fifteen-input branch and its live width}\label{sec:input-classification}
\st{Classification of the physical map}
We fully specify an accepted record, including independent coins, and refine each discard by a Pauli measurement. Write $P_r$ for its ideal success and $b_r(e)$ for its joint bad mass with input sign mask $e$. For $P_r>0$, cubic protection requires all bad amplitudes through weight two to vanish. A slice is bright if its marked amplitude is nonzero. Under the classification below, the ray of its Kraus map is Reed--Muller. The equivalences are a permutation of inputs on this branch, the Clifford translations $(X+Y)/\sqrt2$ on individual inputs (which preserve both magic eigenrays), a consistent decoded frame, and an overall scalar.

The parity reduction of Lemma~\ref{lem:parity} and the exclusion through fourteen inputs force distinct nonzero input columns. The mark differs from every empty, single and double input sum. Complex conjugation followed by a simultaneous bit flip preserves the zero conditions. If the all-ones direction is absent, adjoining the conjugate slice gives an invariant stabilizer phase with a nonzero marked amplitude for a suitable relative fourth root of unity. When that direction is present, this involution changes the phase by a character. Its two level sets give invariant slices and at least one is bright. Both possible complement phases are retained. Classifying such a slice and recovering its parent therefore suffices.

An independent census generated 18\,514 marked support directions after the geometric tests. It grew the unmarked duals first and then enumerated mark orbits. Writing $r$ for the dimension of the subspace of dual words vanishing on the mark, it checked $F_r=(2^{r+1}-1)M_{r+1}$, where $M_{r+1}$ is the labelled mass of admissible input duals and $F_r$ counts their admissible labelled extensions from rank $r$. Each child contains precisely that many hyperplanes. The first list and this dual list agreed up to physical coordinate permutations. The filters by the valuation condition of Lemma~\ref{lem:valuation} and by excluded shorter children reduce this list to 73 supports and 803 diagonals, and the intersections of their stages were checked again. The signed catalogues at shorter lengths, including the eleven-input catalogue used in contractions of four-input relations, are taken from the shorter-length classification above. The independent calculation regenerated the permutation reduction and tested the physical phase constraints on \emph{all} 235 residual diagonal orbits. Exactly one orbit was bright, and both phase calculations recovered the Reed--Muller code. The census programs and the intermediate filter records are in the companion archive \path{classification-stages.zip}.

To recover the full branch, let $R=\mathrm{RM}(1,4)$ on the sixteen sites including the mark. The protected input sums leave only the marked Fourier frequency. Fourier inversion fixes the weighted function and its phase on each occupied translate of $R$. A second parallel slice $v+R$ can have the same required zeros only if $i^{|v\cap w|}$ is a sign character up to a constant for $w\in R$, by taking the ratio of the two stabilizer phases and magic weights. Thus $v$ is orthogonal to every coordinatewise product of two words of $R$. These products span the monomials of degree at most two, whose orthogonal complement is $R$. Hence $v\in R$ and there is no proper parallel-slice lift. A missing all-ones direction would give a four-dimensional parent with sixteen distinct nonzero columns, which is impossible.

\st{Triples, acceptance and distinct instruments}
Label the inputs by nonzero four-bit vectors $j$. The normalized Kraus representative is $K_0=SV^\dagger$, where $S=\operatorname{diag}(1,i)$ and $V\ket s=\tfrac14\sum_{x\in\F^4}\ket{(s+x\cdot j)_{j\ne0}}$. Summing the sign $(-1)^{s|e|+x\cdot\bigoplus_{j\in e}j}$ over $x$ rejects nonzero label sum. At zero sum the record has probability $2^{-10}$ and output $Z^{|e|\bmod2}\ket T$. Each of its 35 triples $\{a,b,a+b\}$ contributes its full clean success to the bad mass. The representative has operator norm one, so multiplying it by a physical Kraus scalar cannot increase the single-record acceptance. Measuring the ten independent input coset checks and translating the observed coset gives $2^{10}$ equivalent records and aggregate ideal acceptance one.

At least one positive record exists, and its triples alone give a lower bound of 35 on the union of harmful triples. In the normalized cubic coefficient the positive records contribute $35\sum_rP_r/\sum_rP_r=35$, and ideal-dark records can add further loss. The corrected coset instrument attains both minima. Mixing it equally with a transposition of two input labels gives 47 distinct harmful triples at the same coefficient. Alternatively, we can mix it equally with an arm that projects three disjoint pairs onto singlets and prepares $\ket0$ on success. That arm first accepts with one fault on each pair, and its eight such triples each have joint bad weight $1/16$ in that arm, giving the combined coefficient $71/2$. Thus classification of the positive branch permits inequivalent instruments.

\st{Width when only the inputs are noisy}
For one unencoded output with ideal stabilizer processing, count the arriving input and all unreleased qubits. Across a processed input prefix $D$ the Choi ray has Schmidt rank $2^{e(D)}$, where $e(D)=|D|-\log_2|S_D|$ and $S_D$ is its stabilizer subgroup supported inside $D$. The memory must support this rank before the next input arrives. Measuring newly available stabilizers and releasing their decoded qubits attains the corresponding branch width. Exhausting input orders for the classified nine-input quadratic branch and for the fifteen-input Reed--Muller branch gives five live qubits in both cases, attained by recycled circuits. The latter lower bound uses the physical-branch classification above. At width three no finite protocol suppresses a single input fault on a pure nonstabilizer output. The minimum at ten inputs for quadratic suppression is therefore four. A recycled circuit attains it. With at least sixteen inputs available, the minimum cubic width is between four and five.

\FloatBarrier
\section{Fifteen gates in any stabilizer protocol}\label{sec:universal-fifteen}
This section proves Theorem~4 of the Letter, conditional on the computer-assisted physical-branch classification in Sec.~\ref{sec:inputs} and the finite minimizations below. Let the instruction tree be fixed independently of $p$. The only magic resources are the at most fifteen $T^{\pm1}$ gates actually executed on a history, including failed attempts. The controller sees past reports and independent coins and can choose operations, acceptance, the seven output coordinates and any Pauli frame. A nonterminating history delivers no output. Single-qubit Pauli preparations and projective readouts have preparation and report-flip probabilities $p$. The true eigenstate is retained if the wire stays live. Every physical one- or two-qubit Clifford, including routing or a conditional correction, has the depolarizing channel of its arity ($p/3$ or $p/15$ per nonidentity Pauli). All faults are hidden and independent. An internal multi-qubit check uses these noisy gates. The final ideal Steane projection defines the joint acceptance $A$ and conditional infidelity $\ic$. We require $A(0)>0$ and $\ic=O(p^3)$.

With noiseless idles the sharp coefficient is $21859/6750$. For $q=\eta p>0$ there is one operation per wire per layer. A report from a layer can steer the next. A live unoccupied wire pays $q$, including waits for feedback. All seven outputs stay live through the common delivery after all physical acceptance checks. Only classical processing and the final Pauli frame are free. Write $G=A$ when CNOT in either orientation and CZ are native, and $G=B$ when every two-qubit Clifford is native. Both allow arbitrary one-qubit Cliffords. At each fixed $\eta$, including zero, we show that there are $C<\infty$ and $p_0>0$ such that
$$
  \ic(p)\ge B_G(\eta)p^3-Cp^4\qquad(0<p<p_0).
$$
Finite fixed-order circuits attain the leading coefficient. The proof identifies the refined input map, counts disjoint physical events near its fifteen gates and seven outputs, and bounds the remainder uniformly over histories. This one-sided statement also covers trees whose acceptance or infidelity lacks a Taylor expansion.

\subsection{From a magic-input branch to physical sign faults}
We use the Reed--Muller Kraus map $K_h\doteq SV^\dagger$ of Sec.~\ref{sec:inputs}, N9 on a positive protected branch. Here $\doteq$ suppresses a nonzero scalar in the chosen branch gauges.

Translations by $(X+Y)/\sqrt2$ and the allowed frame conventions preserve the input and output $Z$ axes up to sign. Write $L=A\ic$ for joint bad mass.

\st{Fixing a record and identifying the operator}
Fix a finite original record, its coin choices and a refinement of every discarded system by a computational readout. We retain the reported outcomes and run the instructions chosen on that record. A changed true outcome can reach the same reported record. The corresponding Born weight is always included. The injected circuit of Sec.~\ref{sec:gate-input} can fix each internal injection result to zero. For either input sign $e$, this inserts $2^{-1/2}Z^e T^{\pm1}$ on arbitrary entangled data. The common scalar is restored when computing physical branch probabilities. The original controller has no access to the injection bits or the virtual discard results.

On a finite branch each isolated assignment of $r\leq2$ native faults has positive weight of order $p^r$, so its joint bad mass is zero by positivity and $L(p)=O(p^3)$, also for assignments reaching an ideally dark record. On any branch with positive clean joint success $\pi_h$, projection and decoding therefore give a protected input protocol, and the classification forces fifteen inputs. Let $e$ be an input sign mask, $d(e)=\bigoplus_{j\in e}j$ and $k(e)=|e|\bmod 2$. On the affine word $(s+x\cdot j)_{j\ne0}$ the sign is $(-1)^{s k(e)+x\cdot d(e)}$. In particular
$$
 K_h Z^e \doteq Z^{r}K_h
 \quad\Longleftrightarrow\quad
 d(e)=0,\quad r=k(e).
$$
Here $K_h$ includes the accepted code projection and decoder, and $\doteq$ denotes equality up to a phase of modulus one. The converse follows by varying $s$ and $x$ on all 32 occupied words. The statement concerns the linear maps on all input vectors. Contracting with the ideal magic inputs sums the character over $x$, so the contraction vanishes for $d(e)\ne0$, and for $d(e)=0$ it has the clean norm and logical sign $k(e)$. Exactly the 35 triples $\{a,b,a+b\}$ have $d(e)=0$, and each has joint bad mass $\pi_h$.

\st{A fault equivalence that survives other faults}
We defer all reported and refined readouts on this fixed branch, using fresh record wires: a retained readout can coherently copy its eigenvalue to such a wire, and a report flip is then an $X$ on the copy, leaving the true retained state as prescribed. We also dilate resets with fresh wires, inject the phase gates, supply Bell references for the magic ports, and append the ideal syndrome extraction and Clifford decoder. Before all the record and syndrome bits are selected, this construction gives a pure stabilizer state $\ket\Psi$. The unfolded circuit is Clifford, so each Pauli insertion, preparation flip or report flip propagates to a Pauli on the final registers; for a preparation we choose any Pauli that changes its prepared eigenstate. We work with Pauli labels modulo phases and form the binary vector space
$$
 {\cal V}_h=
 {\cal P}\big/\big\langle\operatorname{Stab}(\Psi),\,Z_i\ (i\text{ a measured register})\big\rangle .
$$
Labels add under composition. A stabilizer factor can be commuted through any other propagated Pauli and removed on $\ket\Psi$. A measured $Z_i$ is a scalar at postselection. Thus equal labels give equal projected subnormalized maps up to phase in the presence of every other fault on the fixed circuit. For a Pauli $R$ on the unmeasured registers, its label vanishes precisely when it stabilizes the selected nonzero Choi ray. To see the reverse implication, expand its expectation against the projector onto the fixed measured bits. A nonzero numerator contains a nonzero expectation of $R Z^v$ on $\ket\Psi$ for some measured-register mask $v$. A Pauli with nonzero expectation on a pure stabilizer state belongs to its unsigned stabilizer. The same argument works for projection onto any commuting stabilizer checks.

Write $\lambda$ for the label of decoded logical $Z$. The post-gate sign of slot $j$ has the label of $Z$ on its magic reference. In the injection CNOT their difference is a measured $Z$, with transposition leaving $Z$ unchanged. The preceding operator identity and lifting statement identify the fifteen gate labels as $\lambda+d_j$, where $j\mapsto d_j$ is an injective linear map on $\F^4$ with $\lambda$ independent of its image. For example pairwise sums and the line identities give additivity, while the converse in the displayed equivalence excludes extra relations. A triple of faults in the three corresponding classes has joint bad mass equal to the clean success probability whenever the three slots form a line.

\st{Forgetting only virtual discard results}
For a fixed instruction path, including the controller's reported outcomes and coins, one may sum over the virtual discard outcomes. All nonzero conditional Choi rays of the same Clifford measurement circuit have the same unsigned data stabilizer, by the lifting criterion just proved. Thus if one refinement is bright, its zero-sum sign identities hold on every nonzero refinement. For each nonzero syndrome $d$, take the singleton $d$ and any pair $\{a,a+d\}$ with $a\ne0,d$. Their parity differs and their difference is a zero-sum triple. Their decoded states differ by logical $Z$ up to phase. Both have zero bad mass at order at most two, so both states vanish. The identities then kill every sign mask of that syndrome. A refinement dark at the empty mask also vanishes on the entire zero-syndrome class. Such a projected Kraus map vanishes on a complete product basis and is zero. Hence on a positive fixed path the same 35 triples have joint bad mass equal to its summed clean success after forgetting only these virtual results. Coarse graining over distinct instruction paths can combine different line geometries.

\st{The clean output before projection}
The following argument needs only zero bad mass for at most two of the local insertions it uses. A last unitary supplies each final Pauli. On a prepared Pauli eigenstate each Pauli is either scalar or the preparation flip up to phase. Let $R$ consist of the outputs ending at a retained readout. If a Fano line meets $R$ in a nonempty set whose axes are all $M$, then its logical $MMM$ can be applied by faults on the other at most two sites, since the measured factors are scalars. This has positive projected bad mass. In particular a line cannot contain exactly one site of $R$. The complement of $R$ is closed under completing Fano lines and has size $0,1,3$ or $7$. If it is a line of size three, every pair among the four sites of $R$ must have different axes, impossible with three Pauli axes. With zero remaining sites the product of measured eigenstates gives a stabilizer or zero after projection. With one remaining site the projection and decoder, with the other six stabilizer factors inserted, form a one-input one-output stabilizer Kraus map. A rank-one such map has stabilizer output. A rank-two map has a maximally entangled stabilizer Choi ray and is proportional to a Clifford, since its two input Pauli generators have anticommuting output partners in the stabilizer. A magic output would then be damaged by a single available Pauli on that site. A last preparation there also gives a stabilizer input. This leaves $R$ empty. Two final single-output errors can now be supplied with at most two faults. If a depolarizing location is shared, multiply its two Paulis there.

Index the seven positions by $\F^3\setminus\{0\}$. The syndrome of $X_a Z_b$ is $(a,b)$, with an index zero denoting the identity. Every nonzero syndrome has two representatives of weight at most two that differ by a nonidentity logical Pauli. In the pure $M$ syndromes, $M=X,Y,Z$, use $M_a$ and $M_jM_{a+j}$ for $j\ne0,a$. For $a,b$ nonzero and distinct use $X_a Z_b$ and $Y_a Z_{a+b}$, whose difference is logical $Z$. In each syndrome sector both representatives must send the sector component into the target ray or zero. A nonidentity logical Pauli has no magic eigenray, so the component vanishes. The zero-syndrome part is the clean target. Hence on this refined record the corrected physical state before projection is precisely a scalar times $\ket{T_L}$. An ending that fixes one output by a preparation, or by a preparation followed only by a local unitary, is excluded. Every one- and two-output marginal of the clean state is maximally mixed. Every nonidentity Pauli of weight at most two anticommutes with a Steane check.

\subsection{Noiseless idles and the local endpoint bound}
We use $u=p/15$ as the first-order unit. A nontrivial gate sign has five units from its own $Z$. Tracing through waits to the preceding real operation on that wire, we find that this operation supplies at least one unit in the fresh-preparation case. A two-qubit gate supplies a single-wire $Z$, a one-qubit gate supplies five units and a complementary-basis preparation supplies fifteen. A preceding $Z$ eigenstate would make this sign scalar. For the moment suppose a complementary-basis readout is followed by a fresh preparation before its next gate. Direct reuse is treated below. A following Clifford supplies its conjugate of $Z$. A following phase gate supplies its own $Z$. A following $X$ or $Y$ readout of axis $M$ makes the post-gate faults $Z$ and $MZ$ equivalent up to phase at its eigenbra, even with repeated readouts and noisy reports. A following $Z$ readout, reset or discard erases the sign. Thus a nonterminal point has at least seven units and a terminal phase gate on an output has at least six. On a discarded lifetime one may choose the virtual refinement in $Z$.

For output $j$, $z$ denotes the available weight in its sign class. For its final $X,Y$ and for $X,Y$ immediately before a terminal phase gate we use locally transported elementary events, of weights $x,y,c_x,c_y$. These latter lists implement the specified unitaries before the ideal code projection. At a final two-qubit Clifford $U$, each output Pauli has a one-unit representative at $U$. The three preimages of the single-output Paulis mutually anticommute. If two have weight two they differ on just one tensor factor and their product has weight one. Hence at least one preimage is a single-wire Pauli, and if two preimages have weight one all three lie on the same wire. A preceding noisy unitary on that wire supplies at least one further unit. For a fresh or retained eigenstate of $M$ on that wire, $D=UMU^\dagger$ stabilizes the state just after $U$ up to sign. At $U$ the faults $P$ and $PD$ implement the same desired single-output $P$. Both are nonidentity because a fixed Pauli on the output is incompatible with its clean marginal. These two alternatives also cover the case in which a readout flip on the retained input acts on the earlier record. This yields the three permutations of $(2,1,1)$ as the allowed options for $(z,x,y)$. A final one-qubit Clifford supplies $(5,5,5)$.

If $U$ immediately precedes a final phase gate, the same calculation applies before that gate. Its own $X,Y$ have weight five and its own $Z$ adds five units. With a preceding one-qubit unitary all three incoming weights are at least five. A preceding preparation or retained measurement leaves the final output unentangled. The terminal tuple $(z,x,y,c_x,c_y)$ therefore dominates one of
$$
 (6,5,5,2,1),\qquad (6,5,5,1,2),\qquad (7,5,5,1,1).
$$
Different Paulis at the same gate are distinct elementary events. A qubit with noiseless idle steps propagates every local Pauli across those steps.

\st{Closure and the physical third sign}
Let $s_j$ be the final $Z_j$ label and set $v_j=s_j+\lambda$. A Fano triple of physical signs equals a logical $Z$ up to a Steane stabilizer. Its three labels sum to $\lambda$. With $v_0=0$, the map $j\mapsto v_j$ is linear on $\F^3$. If any $v_j$ vanished, an available final $Z_j$ would be a harmful single. Thus this map is injective. No $s_j$ can vanish either, since the two other signs of a line through $j$ would be harmful. The outputs sharing a gate label form the nonzero part of the intersection of this three-space with the four-space of the $d_j$. Call this set $P$. Its size is $0,1,3$ or $7$. In particular if the output signs at $a,b$ are gate points, the sign at the third position $c$ equals the third gate-point label. A gate whose label equals $s_c$ can be terminal only at $c$, by injectivity. A point output without a terminal phase gate therefore has $z\geq7$ and dominates $(7,1,1,0,0)$.

There is a stronger clean-record statement when the other two gates are terminal. Let $J$ be the Choi vector after the actual record has been selected and before the Steane projection. Choose $\bar Z=Z_a Z_b Z_c$, and denote the three external sign operators on the injected input ports by $Z_{t_a},Z_{t_b},Z_g$. The operator $D=Z_{t_a}Z_{t_b}Z_g\bar Z$ stabilizes the projected Choi ray. It commutes with the code checks. Expanding the code projector in those checks as above lifts $D$ to a stabilizer $DS_0$ of $J$ for some Steane stabilizer $S_0$. Each terminal input sign can be moved to its physical output, giving the two preprojection stabilizers $Z_{t_a}Z_a$ and $Z_{t_b}Z_b$ of $J$. Their product with $DS_0$ gives $Z_gZ_cS_0$ up to sign. On the clean inputs the single fault of $g$ thus gives the unnormalized physical state proportional to $Z_c\ket{T_L}$ with the clean-record norm. Inserting any other native Pauli faults preserves the projected equivalence derived in $\mathcal V_h$. This distinguishes an operator statement from comparing two single-fault losses, both of which vanish after projection.

\st{Losses and counting}
For each of the 35 gate lines we select one event in each of its three sign classes, and for each of the seven output Fano lines that lies partly outside $P$ we also select one event in each of its three output sign classes. Every such event triple has joint bad mass $\pi_h$ by the label identities. The class sets of different counted lines differ. An output line lies wholly in the gate geometry exactly when all three positions belong to $P$.

On each output Fano line we also select locally transported $X$-type events on its three distinct outputs. The possible physical axes after the frame are $X,Y,(X+sY)/\sqrt2,(-sX+Y)/\sqrt2$, up to signs. The last two represent the crossing directions and $s=\pm1$ includes the direction of the final phase gate and the fixed Pauli frame. Each selected fault has the same action on the unprojected branch as its displayed output unitary, also with the other insertions. On the line only $XXX$ and $YYY$ survive code projection. They act as logical $X$ and $-Y$ in matched CSS conventions. Their amplitudes into $Z\ket T$ have the same magnitude $1/\sqrt2$ and a relative sign. Without a crossing the nonzero loss ratio is $1/2$, with one crossing it is $1/4$, and with two it is $1/8$. With three crossings one parity of the number of pre-gate $Y$'s has ratio $1/4$ and the other has ratio zero. All ratios are relative to $\pi_h$.

A physical event cannot serve two different local output directions in these lists. Acting on the clean state would give proportional unprojected vectors, excluded by the one- and two-site maximally mixed marginals. Distinct active crossing and terminal axes on the same wire are also nonproportional. The positive partial-loss triples consequently count distinct event sets. Their loss is strictly less than $\pi_h$, which separates them from both full-loss families. If two events of a positive counted triple shared a native location, we could multiply their Paulis at that location and keep the third fault. A preparation or report flip is binary. This would give positive bad mass at order at most two, a contradiction. This reasoning permits a noisy gate to touch two eventual outputs.

\st{Finite minimization}
We identify a binary projective line with $\{a,b,a+b\}$ using nonzero binary vectors and, up to a change of coordinates, take $P=\varnothing,\{1\},\{1,2,3\},\{1,\ldots,7\}$, where integers denote binary vectors. A gate point outside the identified outputs receives weight seven. Each $j\in P$ takes its $z_j$ from one of the three terminal tuples or $(7,1,1,0,0)$, and each $j\notin P$ takes any permutation of $(2,1,1)$ with zero crossing weights. Such an output cannot end in a phase gate. All contributions are nondecreasing in these weights.

We sum the products of the three weights over gate lines and over output sign lines partly outside $P$. For the last family, we write each axis numerator as the real coefficient pair $(1,0),(0,1),(1,s),(-s,1)$ in the $(X,Y)$ basis. For a triple with $k$ crossing choices, let $a$ and $b$ be the products of its first and second entries. The loss ratio is $(a+b)^2/2^{k+1}$ in consistent frames. Only the interference term depends on a common sign choice for the line. We use the smaller of the two signed sums, keeping the same sign throughout that line, and multiply each ratio by the product of its three event weights. This gives a lower bound for every assignment of physical gate signs. Direct integer enumeration gives
$$
\begin{array}{c|cccc}
 |P| & 0 & 1 & 3 & 7\\ \hline
 \text{minimum }B & 12034/3375 & 23473/6750 & 3797/1125 & 21859/6750
\end{array}
$$
A separate computation evaluates the two surviving logical amplitudes and enumerates the lines directly. At the minimum the three families contribute $10675,0,509/2$ in units of $u^3$. The exact native evaluation of the 17-qubit witness gives zero single and double loss and this cubic coefficient.

\st{Reusing a measured equatorial eigenstate}
Suppose the last real operation before a phase was a retained $X$ or $Y$ readout. For either true eigenvalue and any fixed Pauli background the phase then produces a product factor $\ket{\tau}$ with equatorial Bloch coordinates of absolute values $(1/\sqrt2,1/\sqrt2,0)$, so that $X\ket{\tau}=\alpha\ket{\tau}+\beta Z\ket{\tau}$ with $|\alpha|^2=|\beta|^2=1/2$. This phase cannot be terminal on an entangled output. Because its native sign must remain detectable, a complementary readout or trace cannot immediately terminate that factor, and the next real gate supplies the ordinary outgoing sign. We use the physical $X$ at the phase as an extra sign event of effective weight $5/2$. When a counted triple with $b$ such substitutions is expanded, every term missing a sign has at most two faults and zero bad amplitude, and the all-sign term has bad mass $2^{-b}\pi_h$. This supplies the missing predecessor weight, including at a remote shared point. Its singleton projected success is $|\alpha|^2\pi_h$, whereas ordinary gate signs and transported one-output directions have zero singleton success, so the discounted alternatives are distinct from those lists. Completing each discounted switch by the other two gate signs on its line also gives positive loss in the stopping-time argument below.

\subsection{Noisy delivery windows}

\st{Final operation and its transmitting input}
We use $u_0=p/15$ as the weight unit and $w=5\eta$ per idle Pauli. A phase sign has its native five and at least one from the previous real operation, with the effective equatorial-readout alternative just derived. We trace backwards over waits, commuting through other idle Paulis up to phase. A preparation contributes its flip or makes the sign scalar. A following real Clifford gives a conjugate representative, another phase supplies $Z$, and a complementary readout of $M$ identifies the post-phase alternatives $Z$ and $MZ$ on the true eigenbra. This identity persists through repeated reports and arbitrary later decisions on the path. A subsequent $Z$ readout or discard with no intervening interaction erases the sign. A nonterminal sign therefore has at least seven native units, and a terminal output phase at least six. No report flip is required as a phase-sign representative.

A last-layer two-output gate could produce a bare $ZZ$ pair. A final sign on the third coordinate of its line would give two-fault loss. At a final gate $V$ on one output and a discarded partner, $P\otimes R$ supplies each target Pauli $P$ for four choices of $R$. We project the symplectic action of $V$ onto the outgoing output Pauli plane. Its two rows have symplectic pairing one, the sum of the determinants of the two input blocks of size $2$ by $2$ over $\F$. Exactly one input block is invertible, and we call the corresponding input the transmitting input, or transmitter. All its Paulis pass with a permutation of the axes modulo the trace. The secondary input has rank zero or one. For a fixed transmitting input the channel from the secondary input is invariant under conjugation by a nonidentity input Pauli in that block's kernel. It factors through single-qubit dephasing, so cannot leave the delivered output entangled with the remainder. This holds also after postselection on remote wires. A new nominal output can receive data through a native SWAP. The preceding slot to inspect is on the transmitting input. A one-wire final operation has its own input as transmitter.

No two transmitting inputs can share a penultimate gate, because its noise includes a product of the two preimages of delivered $Z$'s, including $Z$ through a final phase, and a third final sign completes the line. If a partner of one transmitter enters the secondary port for another output with nonzero influence, we choose a Pauli on that partner transmitting a nonidentity axis $M$, and choose the other factor to give $M$ at the first output, or a direction having a nonzero $M$ component through its final phase. A final $M$ on the third coordinate then leaves the matching term after projection and has positive loss, and the Pauli product on the penultimate gate is one fault. Both exclusions preserve all observed reports. A rank-zero secondary port is erased. A pair of repeated gates on the same two wires gives four inverse images of $P\otimes R$ at each gate and hence eight units per axis. These alternatives exhaust connections to other outputs by disjointness within a layer. A remaining penultimate helper is actually read out in a Pauli basis, or its entire continuation is traced. A final gate involving only discarded systems has no effect on this trace.

\st{Observed, traced and open penultimate windows}
Let $U$ act on the transmitting wire and its partner. We call the window after $U$ observed when the partner is read out at $L$, traced when the partner's continuation is traced, and open otherwise. With a readout of $M$ at $L$ let $m=U^\dagger(I\otimes M)U$. The events $P\otimes I,P\otimes M$ at $U$ supply two units per output axis on either true readout, including a postselected outcome. If $m$ has weight two, its two single-wire factors are the only nonidentity singleton commuting antecedents, and both give the same nontrivial output axis modulo $m$. If $m$ has weight one, the three singletons on the other wire give three different output axes. Following each incoming wire across any intervening waits, we reach its previous real gate, which supplies at least one unit per passing singleton. Two short waits alone need not pay two units. A common two-qubit antecedent supplies distinct bare Paulis on its two wires.

A previous preparation or retained readout can fix a singleton $S$. If $S=m$ the other wire transmits all three axes. If $S,m$ commute independently, the output after this readout has a known nontrivial Pauli and cannot serve as transmitter. If $S,m$ anticommute, we use the input stabilizer on the right and the readout axis on the left in the Kraus map. This gives four distinct native representatives for each output axis. With both inputs fixed this observed or traced cut cannot deliver an entangled transmitter. At an open cut two fixed inputs can instead create a Bell pair for later teleportation. The two independent propagated stabilizers then supply four representatives per axis of an entangled output at the gate. The identities work for either true eigenvalue and with Pauli backgrounds in a preceding wait. Thus the observed window dominates $(4,2,2),(2,4,2)$ or $(3,3,3)$ in axis order $(Z,X,Y)$, with $(2,2,4)$ also possible in model $B$. For CNOT and CZ the doubled axis when $m$ has weight two is $X$ or $Z$, by conjugating the three readout bases. A fully traced partner already supplies four at the gate itself.

For an open continuation at least one of $U^\dagger(P\otimes I)U$ is a singleton. Two anticommuting weight-two strings agree at one site and their product is a singleton. Thus the open window dominates a permutation of $(2,1,1)$, with $X$ or $Z$ heavy for CNOT and CZ. If the corresponding input is fixed, multiplying gate faults by its transported stabilizer gives two per axis. A CNOT from data into a retained $Z$ target, leaving that target open, has local counts $(3,2,2)$ with a generic data antecedent. The observed-window conclusion fails at this cut.

\st{Timed rows}
Let $(z,x,y,c_x,c_y)$ count the sign class, final $X,Y$ and the two bare directions immediately before the last physical phase when that phase is terminal up to waits. Set $e=\min(w,4)$ and $\Delta(t)=(t,t,t,0,0)$. Each row of Table~\ref{tab:adaptive-idle-roles} gives a simultaneous lower bound on line loss. We count physical triples first. If $C_x=T^{\pm1}XT^{\mp1}$ and $C_y=T^{\pm1}YT^{\mp1}$, expansion gives $C_x\rho C_x^\dagger+C_y\rho C_y^\dagger=X\rho X+Y\rho Y$ also on an entangled input. Thus equal crossing weights can be transferred together to the final columns. The transferred entries represent their summed channel.
\begin{table}[htbp]
\caption{Lower bounds on the local fault weights for a fixed record. Each asterisk also allows the $X,Y$ mirror in model $B$, swapping both final and pre-phase bit columns.}\label{tab:adaptive-idle-roles}
\begin{ruledtabular}
\begin{tabular}{lllc}
 & Role & Native $(z,x,y,c_x,c_y)$ & Addition\\
\hline
Point & $\mathsf A^*,T_m,T_z$ & $(7,5,5,4,2),(8,5,5,3,3),(9,5,5,2,2)$ & $0$\\
 & $\mathsf B^*,B_z$ & $(6,5,5,2,1),(7,5,5,1,1)$ & $\Delta(w)$\\
 & $\mathsf D$ & $(7,1,1,0,0)$ & $\Delta(2w)$\\
 & $N_z,N_x^*,N_m$ & $(9,2,2,0,0),(8,4,2,0,0),(8,3,3,0,0)$ & $\Delta(e)$\\
 & $\mathsf C$ & $(10,9,9,0,0)$ & $0$\\
Nonpoint & $n_{x0}^*,n_{z0}$ & $(1,2,1,0,0),(2,1,1,0,0)$ & $\Delta(2w)$\\
 & $n_{z1},n_{x1}^*,n_{m1}$ & $(4,2,2,0,0),(2,4,2,0,0),(3,3,3,0,0)$ & $\Delta(e)$
\end{tabular}
\end{ruledtabular}
\end{table}

First take $0<w\le4$. A final phase adds five signs and five of each final bit type to an observed or traced boundary. If a wait precedes or follows the last real phase, we use the open counts and one isotropic wait. A wait before the phase gives a matched crossing pair for the transfer. A preceding one-wire unitary adds five of each incoming axis and a real antecedent gives the eleventh sign unit. A fresh or just-measured wire followed only by one-wire unitaries cannot deliver the entanglement. At fifteen gates a terminal phase up to waits is always a point.

A final wait, traced Clifford or one-qubit Clifford adds respectively $w,4,5$ to each delivered axis, and we combine this with the observed or traced penultimate counts in its transmitted basis. At a shared output we include the representative gate $g$ and a real predecessor. For a doubled bit axis both selected base signs occur at the penultimate gate. The representative adds six. It cannot follow that gate on the measured or traced helper, since a phase immediately traced is scalar, and a terminal phase at a different output has a different sign. For a doubled sign or mixed row the phase adds at least five net units. If the phase lies elsewhere its native five are distinct, although its predecessor can overlap a passing event. A different Pauli choice at the same phase is also distinct. If its own $Z$ was the passing singleton counted with one unit, we replace that one by five and add the predecessor. When one earlier two-qubit gate serves both wires, the bare sign on the phase wire is distinct from the passing singleton on the other wire. Extra paired choices on a fixed-input gate can supply the base signs entirely at that gate. A final one-wire Clifford in $A$ may rotate a doubled axis to $Y$. Its five units cover the mixed row since $e\le4$. A final traced CNOT or CZ preserves the axes on its transmitting input.

Two waits after a nonphase real gate use its open counts and two isotropic waits. A point uses its seven native sign units there. A penultimate phase followed by a traced Clifford gives nine per axis and at least a tenth sign for a point, for which we use the representative's earlier sign if it is that phase or the separate representative if it is elsewhere. A penultimate wait and final traced gate give $4+w$ on all axes and six additional native signs at a point. Reusing the same pair gives eight per axis and five further signs at a point. A penultimate one-qubit Clifford supplies five per axis and a separate point phase supplies five signs. A final one-qubit Clifford covers the corresponding traced-gate cases as well. These arguments inspect a bounded number of real antecedents independently of the number of intervening waits.

At $q=p$ the terminal-phase rows in $(z,c_x,c_y)$ are $(7,4,2),(8,3,3),(9,2,2),(11,6,6),(11,5,5)$, with $(7,2,4)$ added in $B$. A nonphase nonpoint has the options $(8,6,6),(6,8,6),(7,7,7)$, also $(6,6,8)$ in $B$. A nonphase point has $(10,9,9),(13,6,6),(12,8,6),(12,7,7)$, also $(12,6,8)$ in $B$. The open, observed and traced window checks cover all 720 unsigned native Clifford actions in $B$ and the three oriented gates in $A$. These endpoint and affine coverage computations check the lists of local options without a width constraint.

\st{Counting loss}
Put $\pi_h$ equal to the base joint success on the fixed path. Each gate line and each output Fano sign line not already a gate line has joint bad mass $\pi_h$ per triple of representatives. On a Fano line a locally transported bit axis is $X,Y,(X\pm Y)/\sqrt{2}$ or $(Y\mp X)/\sqrt{2}$ up to sign. Only the $XXX$ and $YYY$ products survive projection. Their bad amplitudes have magnitude $1/\sqrt{2}$ relative to the base and a real relative sign. At zero, one and two crossings a positive loss is respectively $1/2,1/4,1/8$ times $\pi_h$. With three crossings one parity has loss $\pi_h/4$, the other zero, and we lower-bound the interference by its smaller parity sum.

Positive bit triples have strictly fractional loss, which distinguishes them from full-loss triples. An elementary event cannot supply two directions on different output sites, since their raw single-error vectors are orthogonal, and distinct final and crossing axes on one site have nonproportional vectors. Distinct labels distinguish different full-loss lines. In the ordinary location model, two events on one native site in a positive triple would multiply there to a Pauli producing loss with at most two faults, and this also handles a gate touching two eventual outputs. These arguments precede the matched-channel transfer.

For a role put $S_i=x_i+y_i+c_{xi}+c_{yi}$, $D_i=x_i-y_i$, $H_i=c_{xi}-c_{yi}$. Eight times the lower loss on three Fano sites $i,j,l$, including their sign term, in units $\pi_h u_0^3$ is
$$
 K_{ijl}=8z_i z_j z_l+S_i S_j S_l+
          S_i D_jD_l+S_jD_iD_l+S_l D_iD_j-|H_i H_j H_l| .
$$
We choose shared coordinates $1,\ldots,k$, set $z=7$ on external gate points, sum $K$ on the seven Fano lines and add eight times the products on the remaining gate lines, each of which has at most one point in the intersection. The sum is divided by $27000$ and minimized over the eligible roles and the four choices of $k$. The positive-event expression gives monotonicity in actual weights. For $w\ge4$ we use the counts established at $w=4$, since every selected idle first-order weight is then at least four. This step applies within each section independently of the total success probability.

\st{Finite minimum and upper witnesses}
Sorting roles separately inside and outside the intersection leaves $30,30,6,30$ labeled Fano line systems in the four sectors. We compute the line tensor from the two surviving amplitudes and interpolate its integer numerator in $\eta$. Coefficientwise elimination leaves 242 polynomials for $A$ and 169 for $B$. Exact real-root and sign tests on rational intervals give Table~\ref{tab:adaptive-idle-pieces}. Each interior endpoint is specified exactly as the unique root of the difference of its neighboring integer polynomials within $10^{-8}$ of the displayed decimal. Either adjacent row applies at equality. Table~\ref{tab:idle-pieces} already gives the twelve pieces for $A$. At $\eta=0$ the zero-idle theorem covers circuits suppressed only in that model.
\begin{table}[htbp]
\caption{Sharp fifteen-gate coefficients for independent depolarizing noise and common delivery after all checks, conditional on the classification and finite minimizations of Theorem~4, with all one- and two-qubit Cliffords native. Each row gives $(a+b\eta+c\eta^2+d\eta^3)/27000$, starting at the preceding endpoint or at zero.}\label{tab:adaptive-idle-pieces}
\begin{ruledtabular}
\begin{tabular}{crrrrr}
Native gates & $a$ & $b$ & $c$ & $d$ & Right endpoint\\
\hline
$B$ &87436&151240&88800&40000&0.040548854\\
 &91128&60550&79500&50000&0.074634716\\
 &93892&24760&60000&88000&0.113049204\\
 &96276&5400&42000&112000&0.251768912\\
 &96372&6540&42000&88000&0.254303852\\
 &96660&8880&37500&52000&0.256330151\\
 &97152&10460&30000&28000&0.259438537\\
 &97496&10840&25500&20000&0.263292994\\
 &97928&10800&21000&14000&0.763643412\\
 &124656&0&0&0&$\infty$
\end{tabular}
\end{ruledtabular}
\end{table}

The twelve schedules of Sec.~VIII attain the $A$ curve within $\mathfrak C$. For $B$ the same first and last pieces and eight interior native schedules attain the enumerated minimum. At $\eta=1/2$ the values are $18557/4500$ for $A$ and $4597/1125$ for $B$. At $\eta=37/50$ the respective minima are $215936/46875$ and $641108/140625$, a relative decrease of $1675/161952$ (about $1.034\%$). At $\eta=1$ both give $5194/1125$. The symmetry of a two-qubit Clifford can interchange the heavy $X$ and $Y$ directions at selected decoders, changing the bit-error sum on Fano lines.

For the interior witnesses we prepare a stabilizer superposition of the gate forms $v+h\cdot u$ and output forms $v+h'\cdot j$, sharing the chosen subspace of the two displacement spaces. Fifteen negative phases supply $v$ modulo eight. A detached form uses a four-site block with checks $XXXX,ZZZZ,ZIZI$, logical sign $ZZII$, and a CNOT, phase, CNOT sequence. Only $I,ZZ$ on its two active sites pass the checks. The three sign sources have weights $1,5,1$. The source generators are verified with repeated verified cats, one control per data site. With at most three faults a clean pass projects the accepted resource and subsequent errors affect at most one data site per fault modulo its stabilizers. Entry probes are detected or harmless. Expanding in the two possible input signs and the output Pauli basis kills every bad amplitude confined to at most two ports. The surviving cubics are products of three single-port faults, with the terminal directions summed coherently. Contracting the actual schedules at four idle weights fixes each cubic polynomial.

\st{Uniform passage to arbitrary trees}
In a finite tree the ideal-positive records contribute at least $B_G(\eta)\sum_h\pi_h$ to the cubic joint loss, dark records add nonnegative loss, and $A(p)=\sum_h\pi_h+O(p)$. With continuous independent seeds the zero-loss assertions hold simultaneously almost surely by the argument in Sec.~\ref{sec:gate-input}. To include unbounded stopping times, we take a section of the probability space on a fixed finite visible history and realize each depolarizing channel on $D=4$ or $16$ phase-free Pauli labels by independent binary switches, one per nonidentity Pauli, with probability
$$
 r_D(t)=\frac{1-(1-Dt/(D-1))^{2/D}}{2}=\frac{t}{D-1}+O(t^2).
$$
A nontrivial Pauli character is negative on $D/2$ labels, so its expectation has the required value $1-Dt/(D-1)$, which determines the channel. We use $t=p$ for a gate and $t=\eta p$ for an idle; a preparation flip is already one switch.

On each history we reserve finitely many switches, which are varied explicitly below while the unreserved switches form a fixed background, and the following choice bounds their number. We first reserve the native signs of all phase gates and the predecessor and successor representatives in their sign lemma, and then final bare output probes at the last slot, that is, specified single-output Pauli faults at the final operation on an output, using the single flip at a preparation. If the last two layers have a forbidden connection of data ports, we also reserve the specific compound Pauli at the shared gate and the completing final probe; such a history cannot have a positive base passing all changes of weight at most two. In the other geometries we reserve the penultimate, open-boundary, antecedent and wait representatives used above, retaining only physical representatives of nonidentity gate signs, raw or pre-phase output directions, and the discounted alternatives of the equatorial-readout case, together with the probes excluding terminal eigenstates. This selection is determined by the instruction word: it follows the unique transmitting port, inspects the partner's readout basis or trace, uses the syntactically known input axes, and takes the bare singletons passing the specified cut and the indicated paired gate alternatives. Their identities hold for all actual eigenvalues, report flips and Pauli backgrounds. For a window in which a delivered or transmitting qubit would be fixed, the bare probes already rule out a viable base. No knowledge of $P$ is needed to reserve a remote phase sign, as every phase's signs were included at the first step. Each switch is reserved at most once. There are at most fifteen phase neighborhoods and seven output windows, and each window inspects two final slots, the last real operation when skipping waits, and at most two earlier real antecedents at each required two-wire cut. Only finitely many native labels per slot are possible, uniformly in history length.

A discounted switch has a positive triple with the two own signs of its gate line. Fix the unreserved background. Let $a_v,b_v$ be the joint success and bad masses for reserved switch word $v$ on this record, summing physical traces. We ignore sections with no success and let $m$ be the least Hamming weight with $a_v>0$. If some word of weight at most $m+2$ has $b_v>0$, the section's conditional loss has positive leading order at most two. Otherwise we choose a minimum-weight successful $v$, from which all changes of at most two switches have zero bad mass. Its fixed background, including the switches of $v$, consists of stabilizer insertions, and the input classification, purity argument and two-location exclusions apply at this base. On every remaining path each reserved switch belongs to a positive triple: a gate sign is completed by two own signs on its line, a final sign by two Fano signs, a bare bit Pauli by two of the same axis, and a crossing direction by two final $X$'s on its line. Each such triple uses three distinct switches by nonzero sign labels or distinct raw output directions. A reserved switch already on in $v$ would give a positive bad word of weight at most $m+1$ by toggling its entire triple, hence $m=0$. All counted triples at this base give distinct switch words. Different switches at the same location are independent in this exact representation. Consequently the section has cubic coefficient at least the tabulated minimum when divided by its own success.

We keep the bounded reserved switch registers coherently, using a controlled Pauli per switch, and leave up to fifteen magic inputs open. The controls are Clifford. Selecting the reported results and tracing the discarded registers gives, up to a common scalar, a mixed stabilizer projector on a bounded number of qubits comprising switches, input references and outputs. Partial trace of a stabilizer projector retains precisely its stabilizers trivial on the traced system. There are finitely many normalized possibilities and finitely many lists of switch probability types at fixed $\eta$. They determine all $a_v,b_v$ up to their common scalar by reading the switch registers, contracting the magic inputs and testing the code and bad projections. Each sectional ratio has a one-sided analytic expansion after removing the leading denominator power. Common constants $p_0,C$ therefore work across sections, including those with lower-order loss. Multiplying the sectional inequality by its success and background probability and summing or integrating over finite accepted histories and coins proves the bound without interchanging a Taylor expansion and an infinite history sum.
\subsection{Delivery before the last physical check}
If all data may enter noiseless storage together before the final helper readout, we encode four terminal sites on the complement of a Fano line and three nonterminal sites on that line. Each output has a five-site decoder with data $0$ and helper sites $1$ through $4$, and $C_{ab}$ denotes a CNOT from $a$ to $b$. We prepare the inverse Clifford encodings with the indicated positive helper flags, and disjoint operations in a row are simultaneous. All seven data are delivered after the third row, and later reports serve only to accept or reject.
\begin{center}
\begin{tabular}{cll}
Layer & Four terminal outputs & Three nonterminal outputs\\ \hline
0 & $C_{02},C_{13}$ & $C_{20},C_{31}$\\
1 & $C_{10},C_{23}$ & $T^\dagger_0$\\
2 & $T^\dagger_0,C_{14},M_{X,2},M_{Z,3}$ & $C_{01},C_{32}$\\
3 & $M_{X,1},M_{Z,4}$ & $C_{41},M_{Z,2},M_{X,3}$\\
4 & & $M_{Z,1},M_{X,4}$
\end{tabular}
\end{center}
The nonterminal phase commutes through its control CNOT. The resulting rows are $(6,5,5,2,1)$ and $(7,1,1,0,0)$, with eight detached phases. The charged idle singletons on the remaining blocks are detected or harmless. The sign and bit sums are $10675$ and $509/2$ in units of $(p/15)^3$ at every $\eta$. Conversely, we fix the pre-release idle switches as background in the noiseless-idle lower bound. Its open-boundary representatives survive these Paulis on every section. Weighting by success before summation proves the matching lower bound at every $\eta$.

Other rules for when the outputs are delivered also change the answer. In a circuit with all phases detached, two CNOT layers decode the data before the helper flags are read. Releasing six outputs then holding the seventh through the readout gives $12418/3375$ at $\eta=1/2$. Packing a helper decoder gate and its readout into one charged slot removes the final data wait and gives $12313/3375$ in this example. A free terminal $S$ can rotate the heavy bit axis on three sites of a Fano line and reaches $4597/1125$ with CNOT decoders at $\eta=1/2$. These values are attained under the respective modified rules for delivery.

\FloatBarrier
\section{Beyond commuting axes}\label{sec:beyond}
\st{Order and acceptance}
At $q=0$ the least gate counts for orders one, two and three are respectively $(1,14,15)$ in $\mathfrak C$, $(1,10,15)$ for fixed order and unit clean acceptance with all native Cliffords, and $(1,9,15)$ with positive clean acceptance and postselection. The last quadratic upper bound already has fixed order. The lower bounds use the short-input classifications and, for deterministic circuits at nine gates, the signed projector and causal subgroup test of Sec.~\ref{sec:gate-input}. Here and below every failed injection or verification phase on the same history counts towards the budget.

\begin{table}[htbp]
\caption{Attained cubic coefficients in the independent circuit-noise model. The first two rows use CNOT, CZ, $H$, $T^{\pm1}$ and $X/Z$ preparations and readouts, and accept every clean run. The remaining rows allow postselection and other native Cliffords, including $S$ and controlled-$Y$. A dash denotes an unreported setting. Each entry bounds its class optimum from above.}\label{tab:beyond}
\begin{ruledtabular}
\begin{tabular}{lcccc}
Circuit & $T$ gates & $q=0$ & $q=p/2$ & $q=p$\\ \hline
Symmetric source, two outputs & 19 & $19801/6750$ & $3437/900$ & $539/125$\\
Symmetric source, one output & 20--22 & $9827/3375$ & $50869/13500$ & $28763/6750$\\ \hline
Joint postselected filter & 19 & $19801/6750$ & --- & ---\\
Single-output filter & 19 & $737/250$ & --- & $130634/30375$\\
Single-output filter & 20--21 & $26539/6750-64\sqrt2/75$ & --- & $3626/675-3136\sqrt2/3375$\\
Single-output filter & 22 & $19879/6750-4\sqrt2/25$ & --- & $14504/3375-196\sqrt2/1125$
\end{tabular}
\end{ruledtabular}
\end{table}

\st{How a symmetric source changes the line count}
In Bell coordinates $(x,y)$ on two raw copies, four signed phase rotations with a flag bit $b$ have total exponent
$$b-(b\oplus x)-(b\oplus y)+(b\oplus x\oplus y)=4bxy-2xy.$$
Preparing and reading the flag in $X$ selects the operator $I-\ket{11}\bra{11}$, so that undoing the Bell change of basis projects the two copies onto their symmetric subspace. Identical ideal inputs therefore pass with certainty, while one sign flip produces orthogonal copies, which pass with probability one half and leave a symmetric superposition of the two sign locations. The raw copies and flag consume six phases. Keeping two source outputs replaces two of the original fifteen positions and gives nineteen gates, and keeping one replaces a single position and gives twenty.

Write $S=\sum_j z_j$ for the seven endpoint sign weights in units $p/15$. We use external Reed--Muller points $a,b$ and write $z=z_{a+b}$ at the common line's third point. With one source output the sign contribution on each line through its substituted point is halved, changing the cubic numerator by $-49S/2$ in units of $(p/15)^3$. With two source outputs the twelve lines through just one replaced point are halved. Pairs of source faults with both signs wrong give four times the original shared-line contribution. Together the change is $49(4z-S)$. In the noiseless-idle witness $(S,z)=(45,6)$, while the half- and equal-idle witnesses use $(49,7)$. All other cubic line terms retain their original weights. Extra gates for larger budgets can act on an independent prepared spectator with unrestricted readout.

\st{Physical circuits and independent evaluations}
One calculation opens each signed rotation on a separate reference, propagates the physical Pauli alternatives through the Clifford skeleton and sums the stabilizer moments. A second deterministic-circuit calculation transports the rotation axes to the input, evaluates ordered rotations on computational words with exact eighth-root amplitudes, and enforces distinct native locations. Both reproduce the 15-gate result and agree on the harmful elementary triples. At $q=0$ the 19- and 20-gate witnesses use 21 and 17 qubits and have 779 and 587 operations. Adding only $H$ to the gate set of $\mathfrak C$ gives the same coefficients with 907 and 615 operations at those widths. These widths are attained by the witnesses we found, so they bound the least width only from above. The positive-idle entries use separate schedules that charge every live wait through delivery.

For the postselected filters, we contract the native gate sequence and its checks on each supported record. The outer decoder removes bad amplitudes confined to at most two outer ports. A joint source can affect both of its ports with two internal faults, so its shared-line contribution must be retained as above. A second enumeration of physical locations on the compact circuits agrees with the contraction. The clean acceptances for the adaptive postselected rows in table order are $1/4$, $9/64$, $(10+\sqrt2)/256$ and $(10-\sqrt2)/256$. In the fully fixed versions they are respectively $2^{-26}$, $9/(64\cdot2^{22})$, $(10+\sqrt2)/(256\cdot2^{22})$ and $(10-\sqrt2)/(256\cdot2^{23})$. Fixing the record can change its probability while preserving the conditional coefficient.

\begin{center}
\begin{tabular}{crrcc}
$T$ gates & Physical qubits & Native operations & Clean acceptance & $B$ at $q=0$\\ \hline
19 & 16 & 1167 & $9/512$ & $21179/6750$\\
19 & 17 & 755 & $9/512$ & $737/250$\\
19 & 24 & 1824 & $1/256$ & $19801/6750$\\
20 & 15 & 1237 & $(10+\sqrt2)/2048$ & $1663/375-64\sqrt2/75$\\
20 & 16 & 1191 & $(10+\sqrt2)/2048$ & $3091/750-64\sqrt2/75$
\end{tabular}
\end{center}
These fixed compact circuits include native controlled-$Y$ operations. We also provide CNOT/CZ variants and the deterministic record equations. The compact 20-gate rows have their own coefficients and acceptances. The lower 20--22 postselection entries in Table~\ref{tab:beyond} belong to the larger protected constructions. These constructions and the deterministic schedules for $q>0$ in Table~\ref{tab:beyond} are in the companion archive \path{witness-schedules.zip}. A direct evaluation of the compact gate lists reproduces two known coefficients and recomputes the clean acceptance and the contributions of up to three physical faults on each compact circuit.

\FloatBarrier
\bibliography{refs}